\documentclass{JFM-FLM_Au}

\usepackage{pdflscape}
\usepackage{adjustbox}
\usepackage{makecell}
\usepackage{arydshln}
\usepackage{float}
\usepackage{subcaption}
\usepackage{multirow}
\usepackage{upgreek}
\usepackage{comment}

\lefttitle{M.Liu, Z.Liu, C.Kato, and Y.Hasegawa}
\righttitle{Journal of Fluid Mechanics}

\title{Discriminator-based inner-layer forcing model for wall turbulence}

\author{Ming Liu\aff{1}, Zhuchen Liu\aff{1}, Chisachi Kato \aff{2} \and Yosuke Hasegawa\aff{1}}

\affiliation{\aff{1}Center for Research on Innovative Simulation Software, Institute of Industrial Science, The University of Tokyo, 4-6-1 Komaba, Meguro-ku, Tokyo, 153-8505, Japan
\aff{2}College of Science and Technology, Nihon University, 1-8-14 Kanda-Surugadai, Chiyoda-ku, Tokyo 101-8308, Japan}

\corresau{Yosuke Hasegawa, \email{ysk@iis.u-tokyo.ac.jp}}

\begin{document}
\maketitle

\begin{abstract}
High-fidelity numerical simulations of wall-bounded turbulent flows are limited by the prohibitive computational cost of resolving fine-scale dynamics in the near-wall region. To overcome this limitation, we propose a novel discriminator-based inner-layer forcing model that accurately reproduces near-wall turbulence on coarse grids. A neural-network discriminator is first trained to distinguish instantaneous fluctuating velocity fields at a certain wall-parallel plane obtained from fine and coarse direct numerical simulations. The discriminator is used to construct a target fluctuation field, from which an artificial body forcing is determined and imposed in \textit{a posteriori} simulations on coarse grids. The model is applied to fully developed turbulent channel flows over $Re_b = 4600$--$40000$ ($Re_\tau = 150$--$1000$). Although the forcing is applied only to the fluctuating velocity component at the single wall-parallel plane near each wall, it substantially improves the mean and fluctuating velocities throughout the channel. The optimal forcing location is found to be $y^+ = 20$, where the mean relative error in the skin-friction coefficient is reduced from 29.53\% to 7.19\% when averaged over cases with different Reynolds numbers and discrimination-region sizes. The model remains effective at higher Reynolds numbers, and a discriminator trained at low $Re_\tau$ can also be transferred to high-$Re_\tau$ flows. 
Furthermore, accurate predictions are successfully achieved even when utilizing a local discrimination region of $l_x^+\times l_z^+ = 300\times150$, opening up the possibility of developing a localized forcing model suitable for large-scale LES of wall-bounded flows.
\end{abstract}



\section{Introduction}\label{sec:introduction}
In recent years, computational fluid dynamics has increasingly become a powerful tool in the design and optimization of a wide range of engineering systems \citep{ManiDorgan2023, HuEtAl2025, Bauerheim2026}.
Different simulation approaches have been developed to meet the requirements of accuracy and computational cost \citep{KimLeonard2024}, i.e., direct numerical simulation (DNS) \citep{MoinMahesh1998}, large-eddy simulation (LES) \citep{BosePark2018}, and Reynolds-averaged Navier--Stokes (RANS) simulation \citep{Alfonsi2009}.
Among these methods, direct numerical simulations \citep{MoinMahesh1998} aim to resolve all the essential spatio-temporal scales of eddies and provide high-fidelity predictions \citep{KimMoinMoser1987, LeeMoser2015, YamamotoTsuji2018}, while their computational cost becomes prohibitively expensive for practical high Reynolds number flows \citep{SmitsMcKeonMarusic2011}.

In LES, momentum transfer due to eddies smaller than the grid size is modeled by subgrid-scale (SGS) models \citep{ClarkFerzigerReynolds1979, LeslieQuarini1979} to reduce the computational cost, while still resolving dominant unsteady eddy motions. LES is commonly applied in various engineering fields \citep{Hutton2009}, including ship hydrodynamics \citep{LiefvendahlFureby2017}, automobile aerodynamics \citep{TsubokuraEtAl2010}, and turbomachinery \citep{HoarauCinnellaGloerfelt2020}, to capture dominant turbulent structures.
Most existing SGS models are built under the framework of eddy viscosity such as the Smagorinsky model \citep{Smagorinsky1963}, the dynamic Smagorinsky model \citep{Lilly1992}, and the Wall-Adapting Local Eddy-Viscosity (WALE) model \citep{NicoudDucros1999}. Alternatively, the scale similarity model, typified by the Bardina model \citep{Bardina1983}, is developed by assuming that the subgrid scales resemble the smallest resolved scales \citep{MeneveauKatz2000}.
However, all these SGS models usually cannot reproduce near-wall turbulence accurately due to the breakdown of isotropy or scale similarity in the near-wall regions \citep{Meneveau1994, CabotMoin1999}, particularly on coarse grids. This limitation hinders the precise prediction of small-scale structures within the inner layer, leading to a log-layer mismatch in the mean velocity profile \citep{DeVannaEtAl2021}. Although the existing SGS models may perform better for equilibrium flows by tuning the location of the first grid point from the wall, a fundamental challenge remains regarding their universality and generalizability to complex and non-equilibrium flows.

In recent years, advances in machine learning (ML) techniques have emerged as a powerful alternative framework to enhance turbulence modeling \citep{Duraisamy2021, BruntonNoackKoumoutsakos2020}. ML-based SGS models are typically constructed by learning mappings between input flow features and SGS stress components from filtered DNS data in a supervised framework \citep{NikolaouVervisch2018, MaulikEtAl2019a, MaulikEtAl2019b, XieWangE2020, MacArtSirignanoFreund2021, ParkChoi2021, PrakashJansenEvans2022, KangJeonYou2023}. Despite their improved predictive capability, these models still face several fundamental challenges.
Firstly, superior \textit{a priori} predictive performance does not guarantee success in \textit{a posteriori} tests \citep{NikolaouVervisch2018, DuraisamyIaccarinoXiao2019, ChoiChoKimPark2025}. In most cases, ML-based SGS models are trained using filtered DNS data. However, there is no guarantee that under-resolved LES using such models will statistically converge to the ground truth due to the inherent mismatch between the flow fields of \textit{a priori} and \textit{a posteriori} tests \citep{MaejimaKawai2025, DuraisamyIaccarinoXiao2019, ChoiChoKimPark2025}.
Secondly, the application of ML-based SGS models remains susceptible to numerical instability issues caused by non-physical output values from the network \citep{ChoiChoKimPark2025}. Consequently, it is common to introduce extra constraints, e.g., ad hoc clipping of upper and lower bounds, so as to improve their robustness \citep{MaejimaKawai2025}.
Thirdly, incorporating flow quantities from a wide spatial stencil substantially increases network complexity, which can also deteriorate numerical stability due to the inclusion of non-local interactions and the amplification of unresolved fluctuations \citep{WollbaldDavidson2008}. Therefore, ML-based SGS models are often built within a purely local framework, thereby omitting non-local spatial interactions \citep{ChoiChoKimPark2025}.

As the wall is approached, turbulent structures scale down significantly, causing unresolved scales to dominate the turbulent kinetic energy and making their resolution computationally prohibitive \citep{HwangEtAl2016, ChenEtAl2012, TangAkhavan2016}. To bypass this bottleneck, conventional inner-layer models mainly focus on representing mean-flow dynamics, typically via equilibrium laws or zonal RANS–LES approaches \citep{MizunoJimenez2013, PiomelliBalaras2002}.
In equilibrium-law-based models, mean flow quantities in the inner layer are represented by a prescribed velocity profile \citep{Spalding1961, YangEtAl2015, CaiSagaut2021} or an ordinary differential equation \citep{WangMoin2002}. Generally, flow information from the outer layer is sampled to estimate the wall shear stress, which is then fed back to the outer region in the form of the momentum flux. However, LES with equilibrium-law models often suffers from log-layer mismatch (LLM) \citep{KawaiLarsson2012}, and its predictive accuracy deteriorates further when applied to complex and non-equilibrium flows.
On the other hand, zonal approaches solve RANS equations in the inner layer as typified by detached eddy simulation (DES) \citep{Spalart2009} and hybrid RANS--LES methods \citep{NikitinEtAl2000, MansourKimMoin2012}, where RANS is applied in the near-wall region, and LES is used in the outer layer. Although their predictive performance for non-equilibrium flows can be improved, achieving a smooth transition and maintaining turbulence consistency across the RANS--LES interface remain non-trivial. Furthermore, LLM has also been observed in simulations using zonal approaches \citep{Hamba2009}.

In summary, despite extensive studies conducted so far, building a universal, accurate and robust inner-layer model remains a major challenge, and the application of ML techniques to enhance its performance is still in its infancy. Recently, it has been demonstrated that the superposition of fluctuating flow quantities in an inner-layer model helps reduce LLM \citep{YangParkMoin2017}. This highlights the crucial role of fluctuating flow information in inner-layer modeling. Nevertheless, inner-layer models that systematically incorporate these fluctuating velocity components are not yet well established.

To address these challenges, this study focuses on the modeling of small-scale near-wall structures, which play a fundamental role in sustaining wall-bounded turbulence \citep{JimenezMoin1991, JimenezPinelli1999, Jimenez2013, HamiltonKimWaleffe1995, SchoppaHussain2002}. 
To reproduce such key dynamics, the present study proposes a novel inner-layer forcing model. Unlike conventional approaches that employ wall-shear-stress models or solve RANS equations in the near-wall region, the present approach performs coarse DNS down to the wall and modifies the obtained velocity field by introducing an additional body forcing. This body forcing acts only on the fluctuating velocity components, and its spatial distribution is determined such that the resulting fluctuating velocity field becomes statistically indistinguishable from that of a fine DNS. Through the work done by the body force, the model naturally represents the inter-scale energy transfer from unresolved to resolved motions. 
To achieve this, a deep-neural-network discriminator is trained to differentiate between the velocity fields obtained from coarse and fine DNS. This discriminator is subsequently integrated into the coarse DNS solver as an adversarial inner-layer forcing model. The key advantage of the proposed approach is its ability to significantly improve near-wall statistics and the prediction of skin friction, while maintaining model transferability across different Reynolds numbers and applicability to local modeling.
The remainder of this paper is organized as follows: In \S\ref{sec:dataset_generation}, the numerical methods used to generate flow fields from the fine and coarse DNS are presented and verified. The discriminator-based forcing model is formulated and developed in \S\ref{sec:inner_layer_forcing_model}. The simulation results on coarse grids with the forcing model based on full-plane and local information are evaluated in \S\ref{sec:full_plane} and \S\ref{sec:local_plane}, respectively. Finally, conclusions are summarized in \S\ref{sec:conclusion}.

\section{Dataset generation}\label{sec:dataset_generation}

\subsection{Problem setups}
\begin{figure*}[htbp]
  \centerline{\includegraphics[width=4in]{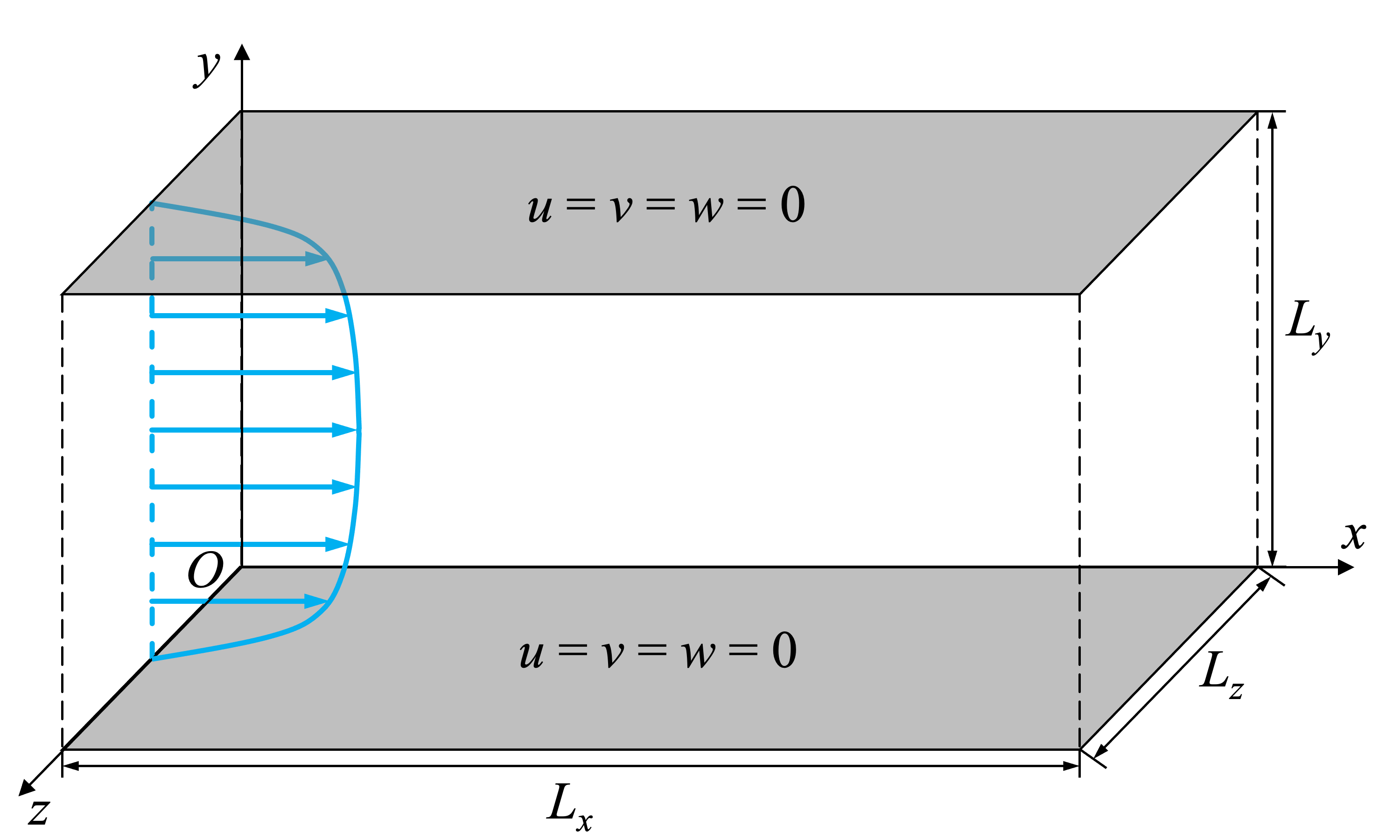}}%
  \caption{Flow configuration of the present study.}
\label{fig1}
\end{figure*}

We consider an incompressible fully developed turbulent channel flow as shown in Fig.~\ref{fig1}. The streamwise, wall-normal, and spanwise directions are denoted as $x$, $y$, and $z$, respectively. The governing equations are written as

\begin{equation}
\frac{\partial u_i}{\partial x_i} = 0,
\label{continuity_equation}
\end{equation}
\begin{equation}
\frac{\partial u_i}{\partial t}
+ u_j \frac{\partial u_i}{\partial x_j}
=
-\frac{\partial p}{\partial x_i}
+ \frac{2}{Re_b}
\frac{\partial^2 u_i}{\partial x_j \partial x_j},
\label{NS_equation}
\end{equation}
where the flow quantities are normalized by the bulk mean velocity $U_b^*$ and the channel half-height $\delta^*$. A variable with a superscript * represents a dimensional quantity, while a variable without a superscript indicates a dimensionless quantity. In the present study, all computations with fine and coarse grids are run under a constant flow rate condition. Accordingly, the bulk Reynolds number is defined as $Re_b = U_b^* 2\delta^* / \nu^*$, where $\nu^*$ denotes fluid kinematic viscosity. The corresponding friction Reynolds number $Re_\tau$ is defined as $u_\tau^*\delta^* / \nu^*$, where $u_\tau^*$ is the friction velocity. Periodic boundary conditions are applied in both streamwise and spanwise directions, while no-slip conditions are imposed on the top and bottom walls.

\subsection{DNS settings}\label{subsec::DNS_settings}
DNSs are performed using the open-source code \texttt{OpenFOAM} (version 8) at four Reynolds numbers, namely $Re_b = 4600$, 10000, 24000, and 40000, corresponding to $Re_\tau = 150$, 300, 642, and 1000, respectively, in fine DNSs. The computational details are summarized in Table~\ref{tab1}.

The governing equations are advanced in time using the second-order backward differentiation formula (BDF2). The advection and diffusion terms are discretized using fourth-order and second-order central-difference schemes, respectively \citep{KomenEtAl2014}. Pressure–velocity coupling is handled using an iterative pressure-correction method.
The direct numerical simulations (DNSs) on fine ($N_x^F \times N_y^F \times N_z^F$) and coarse ($N_x^C \times N_y^C \times N_z^C$) grids are performed, where $N_x$, $N_y$ and $N_z$ denote the number of grids in the streamwise, wall-normal, and spanwise directions, and the superscripts of $F$ and $C$ represent fine and coarse grids, respectively. The DNSs performed on fine and coarse grids are referred to as fine DNS and coarse DNS, respectively, throughout the paper. In the present study, the coarse grid is four times coarser than the fine grid in the streamwise and spanwise directions, and eight times coarser in the wall-normal direction. Consequently, the number of grid points on the coarse grid is reduced by a factor of 128 compared with that on the fine grid. In the following analysis, the turbulent statistics are obtained after the flow reaches a fully developed state over a period of $\Updelta T^+ = 3200$. The quantity with a superscript + indicates the value in wall units.

\begin{table}
\centering

\rotatebox{90}{%
\begin{minipage}{0.93\textheight}
\centering

\caption{Computational parameters and predicted friction quantities for channel-flow simulations. Reference values are taken from \citet{IwamotoSuzukiKasagi2002} and \citet{GrahamEtAl2015}.}
\label{tab1}

\begin{adjustbox}{max width=\linewidth}
\begin{tabular}{lcccccccc}
\boldmath{$Re_b$}
& \multicolumn{2}{c}{\textbf{4600}}
& \multicolumn{2}{c}{\textbf{10000}}
& \multicolumn{2}{c}{\textbf{24000}}
& \multicolumn{2}{c}{\textbf{40000}} \\
\cmidrule(lr){2-3}
\cmidrule(lr){4-5}
\cmidrule(lr){6-7}
\cmidrule(lr){8-9}

&
Coarse & Fine
& Coarse & Fine
& Coarse & Fine
& Coarse & Fine \\
\midrule

$L_x\times L_y\times L_z$
& \multicolumn{2}{c}{$8\times2\times4$}
& \multicolumn{2}{c}{$4\times2\times2$}
& \multicolumn{2}{c}{$1.87\times2\times0.93$}
& \multicolumn{2}{c}{$1.2\times2\times0.6$} \\

$N_x\times N_y\times N_z$
& $32\times17\times32$
& $128\times129\times128$
& $32\times33\times32$
& $128\times257\times128$
& $32\times65\times32$
& $128\times513\times128$
& $32\times129\times32$
& $128\times1025\times128$ \\

$\Updelta x^+$
& 37.5 & 9.375
& 37.5 & 9.375
& 37.5 & 9.375
& 37.5 & 9.375 \\

$\Updelta y^+$
& 2.26--56.73 & 0.31--7.77
& 2.26--56.73 & 0.31--7.77
& 2.26--56.73 & 0.31--7.77
& 2.26--56.73 & 0.31--7.77 \\

$\Updelta z^+$
& 18.75 & 4.68
& 18.75 & 4.68
& 18.75 & 4.68
& 18.75 & 4.68 \\

\midrule

Reference $Re_\tau$
& \multicolumn{2}{c}{150}
& \multicolumn{2}{c}{300}
& \multicolumn{2}{c}{642}
& \multicolumn{2}{c}{1000} \\

Predicted $Re_\tau$
& 126.1 & 152.1
& 243.0 & 296.2
& 535.3 & 627.7
& 797.6 & 935.0 \\

Reference $C_f$
& \multicolumn{2}{c}{0.008578}
& \multicolumn{2}{c}{0.007032}
& \multicolumn{2}{c}{0.005598}
& \multicolumn{2}{c}{0.004970} \\

Predicted $C_f$
& 0.005848 & 0.008505
& 0.004680 & 0.006957
& 0.003897 & 0.005351
& 0.003198 & 0.004379 \\

\bottomrule
\end{tabular}
\end{adjustbox}

\end{minipage}%
}

\end{table}

\subsection{Verification}
Table~\ref{tab1} summarizes the predicted $Re_\tau$ and the skin-friction coefficient $C_f$ that is defined as

\begin{equation}
C_f = \frac{\tau_w}{\frac{1}{2} U_b^2},
\label{Cf_def}
\end{equation}
where $\tau_w$ is the wall shear stress in the present DNSs using coarse and fine grids. The present fine DNS results are consistent with those reported in the existing database obtained by a pseudo-spectral method \citep{IwamotoSuzukiKasagi2002} under low to moderate $Re_b$. Note that we keep the same domain size in wall units in the streamwise and spanwise directions across different $Re_b$, which yields a smaller computational domain relative to the channel height as $Re_b$ increases. This domain restriction could affect the large-scale flow structures \citep{GattiQuadrio2016}, leading to the slight underestimation of $C_f$ at higher $Re_\tau$ (642 and 1000) as shown in Table~\ref{tab1}. Although expanding the domain size results in even better agreement with the reference data (see Appendix~\ref{appA}), the relatively small domain is adopted in this study to focus on the proof-of-concept evaluation of the proposed inner-layer forcing model, which also reduces the computational cost and allows simple implementation.

\begin{figure*}[htbp]
\centering

\makebox[\linewidth]{(a)}

\vspace{0.3em}

\begin{minipage}{0.45\linewidth}
    \centering
    \includegraphics[width=\linewidth]{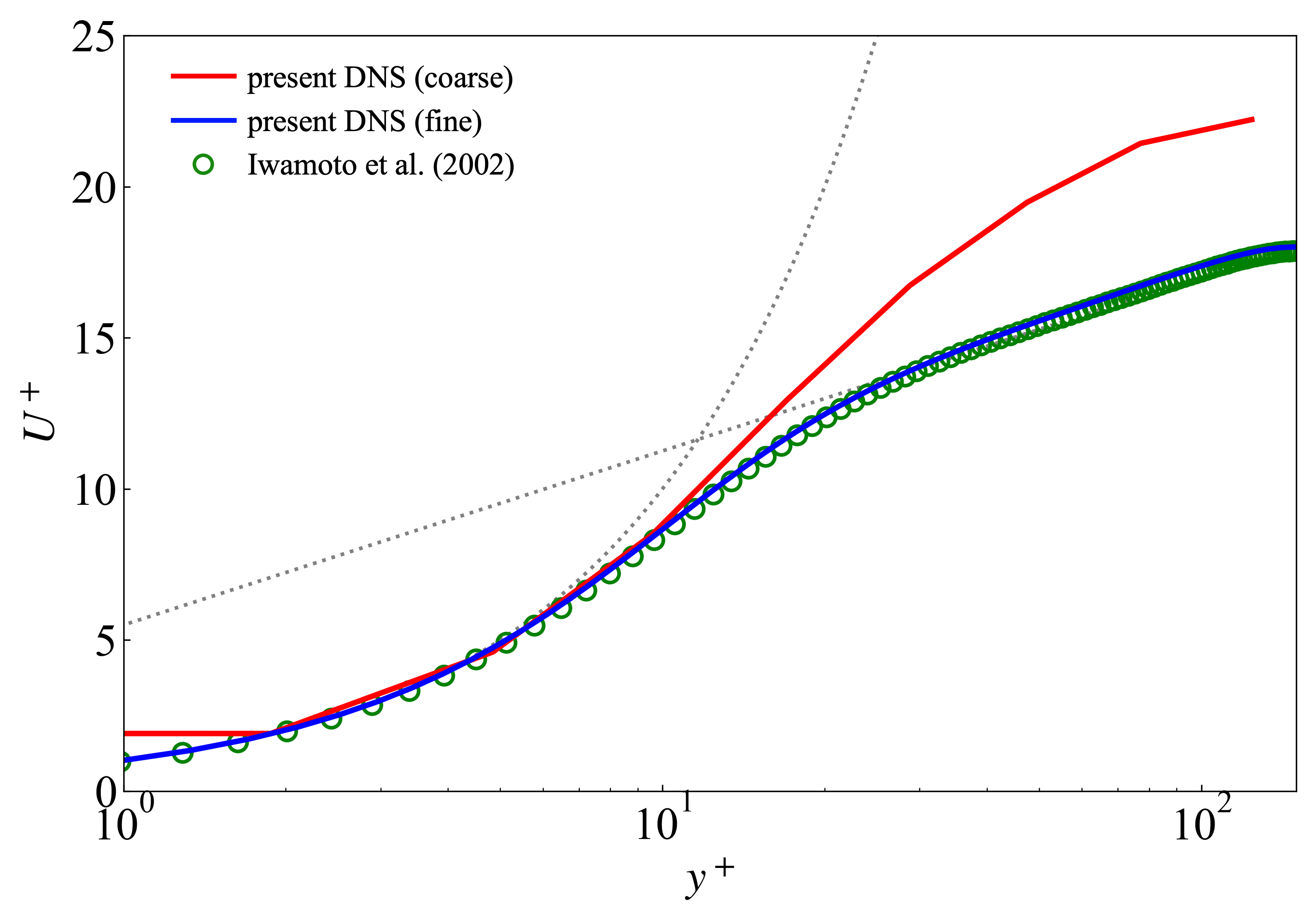}
\end{minipage}
\hfill
\begin{minipage}{0.45\linewidth}
    \centering
    \includegraphics[width=\linewidth]{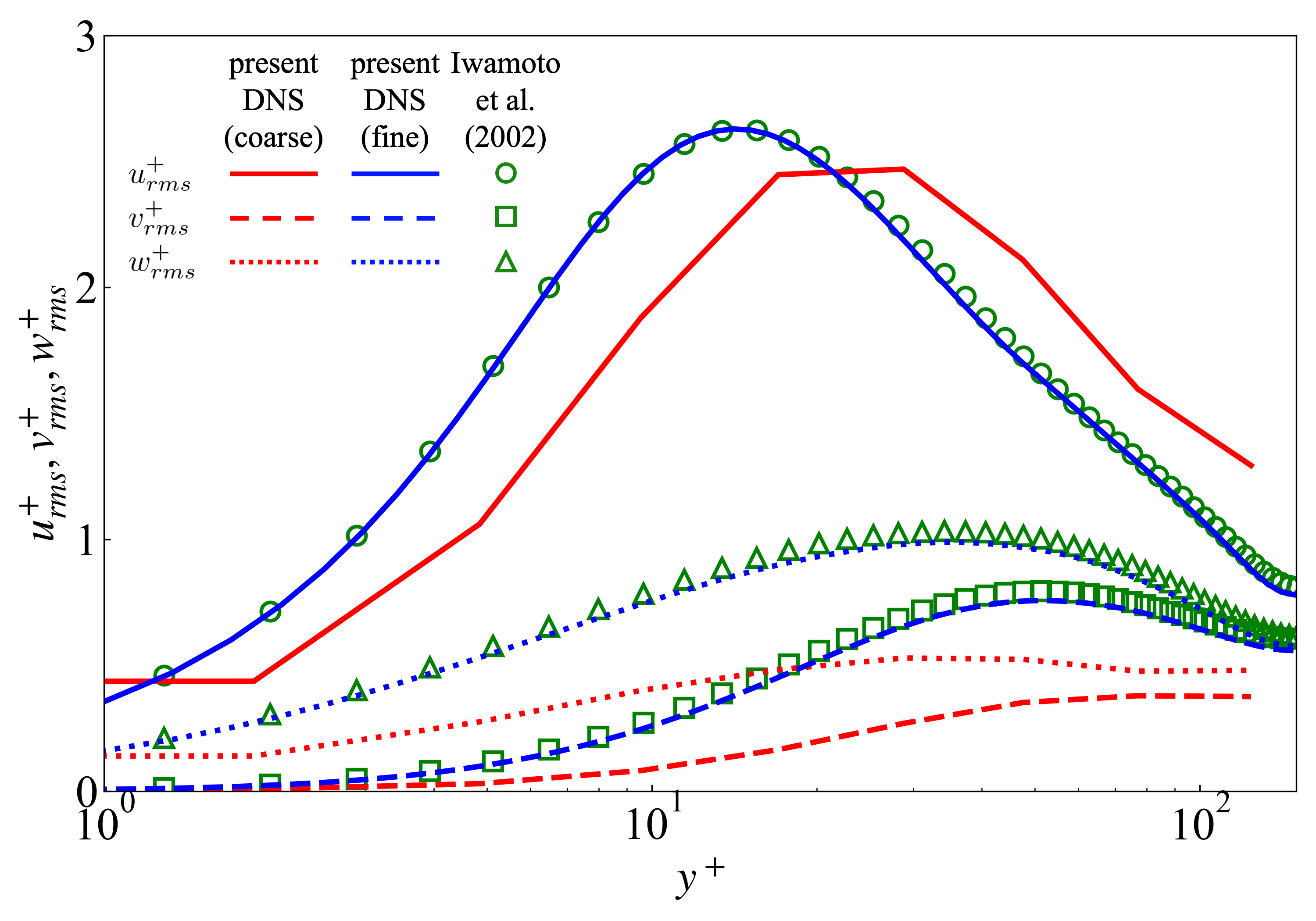}
\end{minipage}

\vspace{1em}

\makebox[\linewidth]{(b)}

\vspace{0.3em}

\begin{minipage}{0.45\linewidth}
    \centering
    \includegraphics[width=\linewidth]{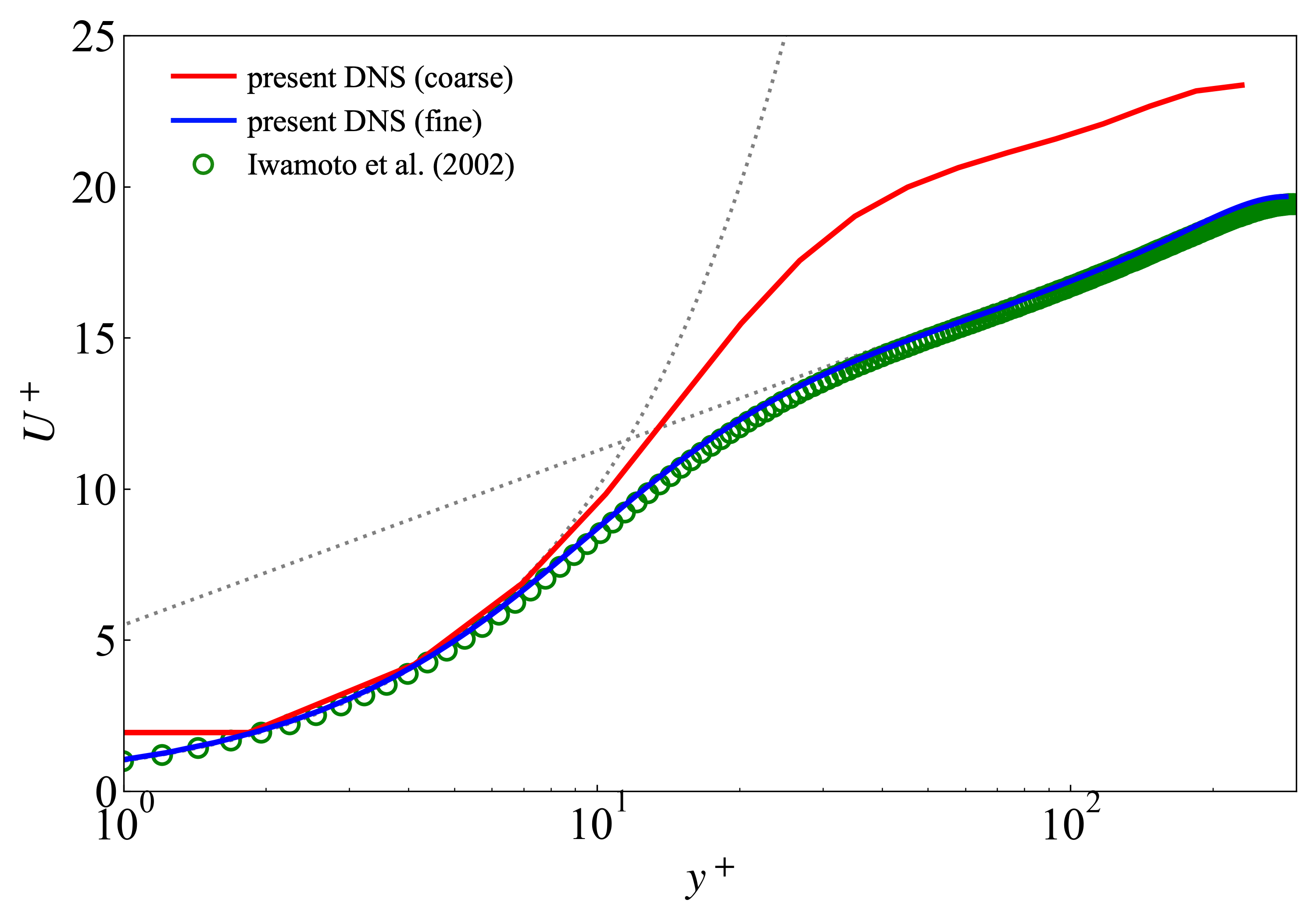}
\end{minipage}
\hfill
\begin{minipage}{0.45\linewidth}
    \centering
    \includegraphics[width=\linewidth]{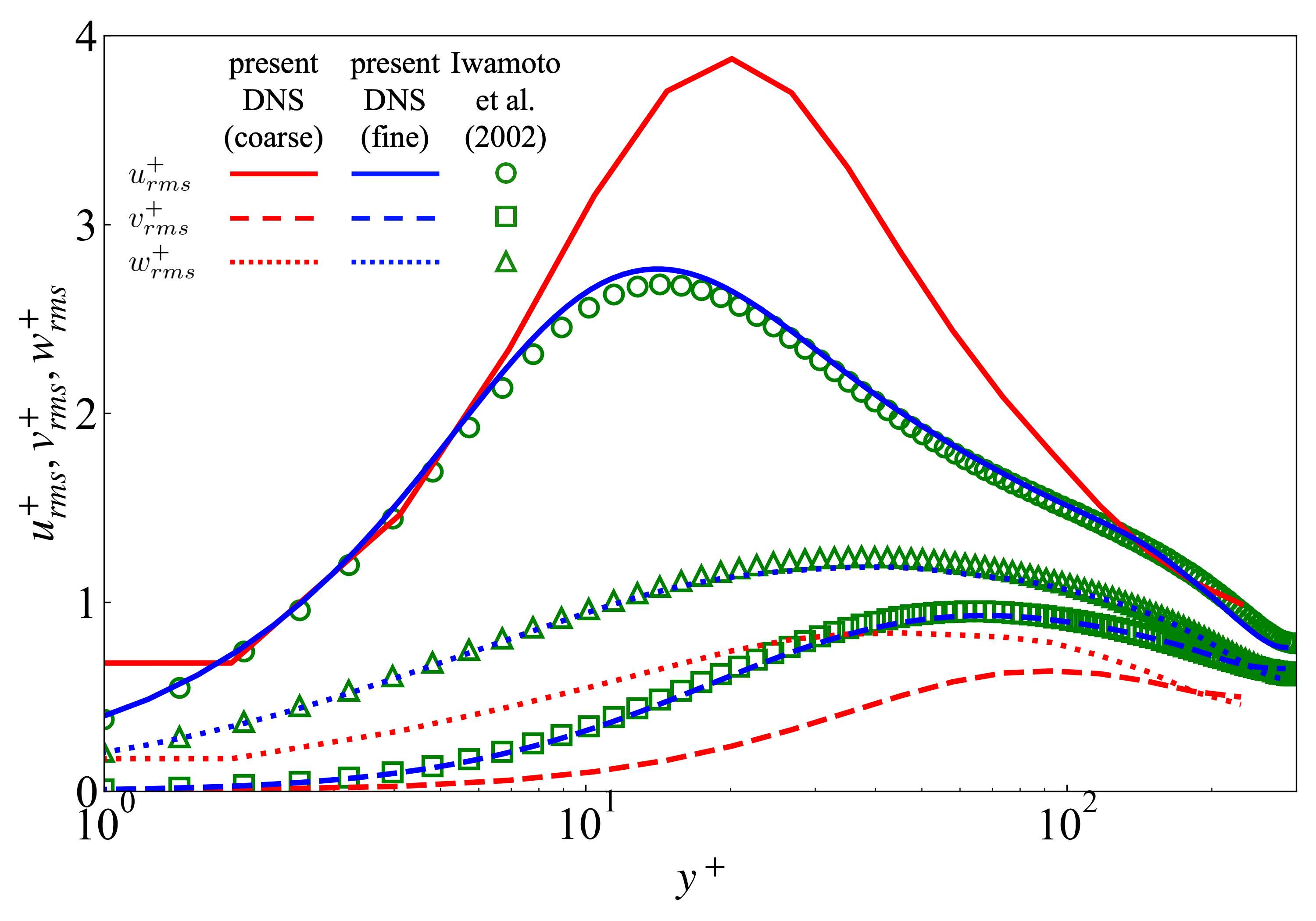}
\end{minipage}

\makebox[\linewidth]{(c)}

\vspace{0.3em}

\begin{minipage}{0.45\linewidth}
    \centering
    \includegraphics[width=\linewidth]{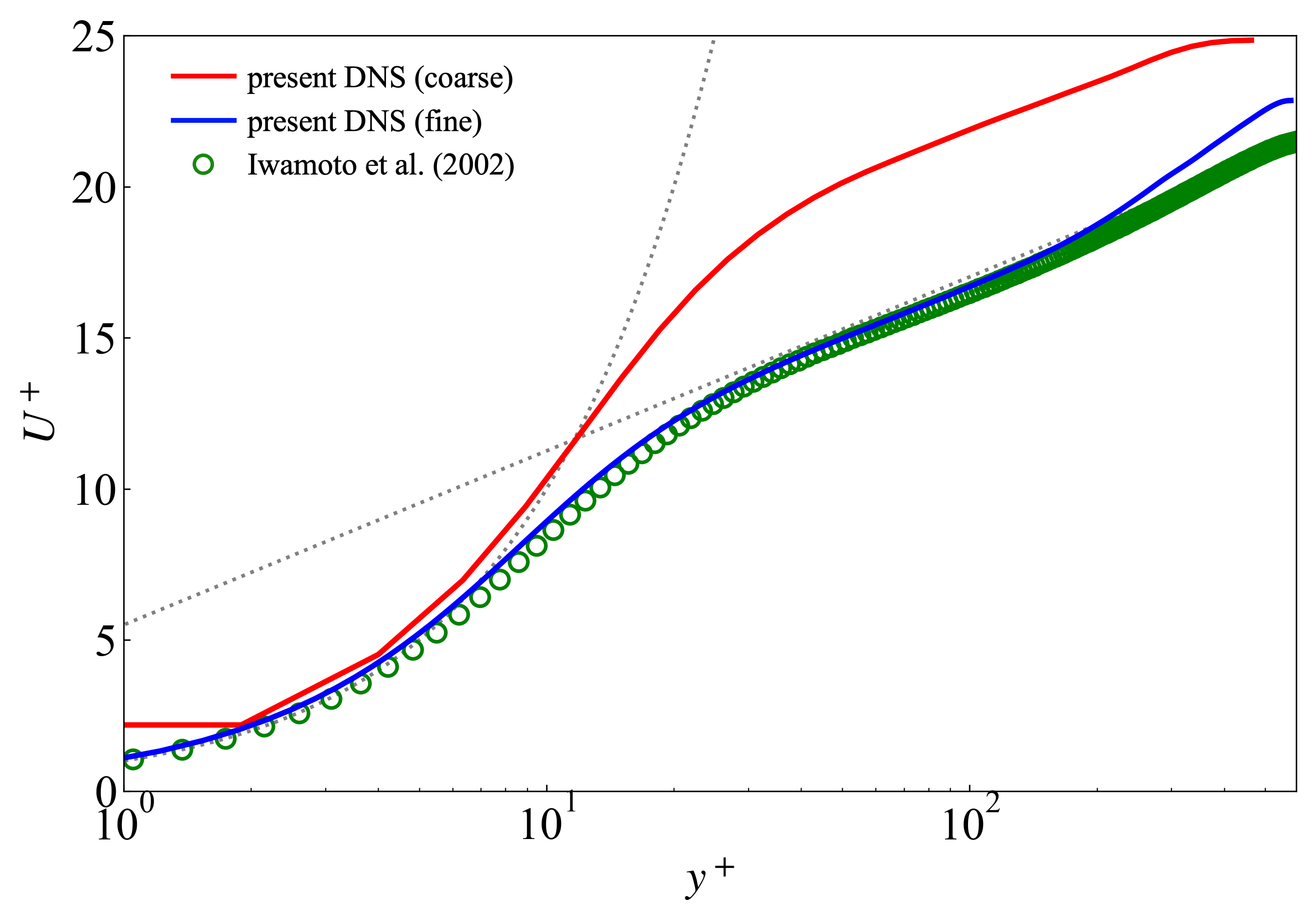}
\end{minipage}
\hfill
\begin{minipage}{0.45\linewidth}
    \centering
    \includegraphics[width=\linewidth]{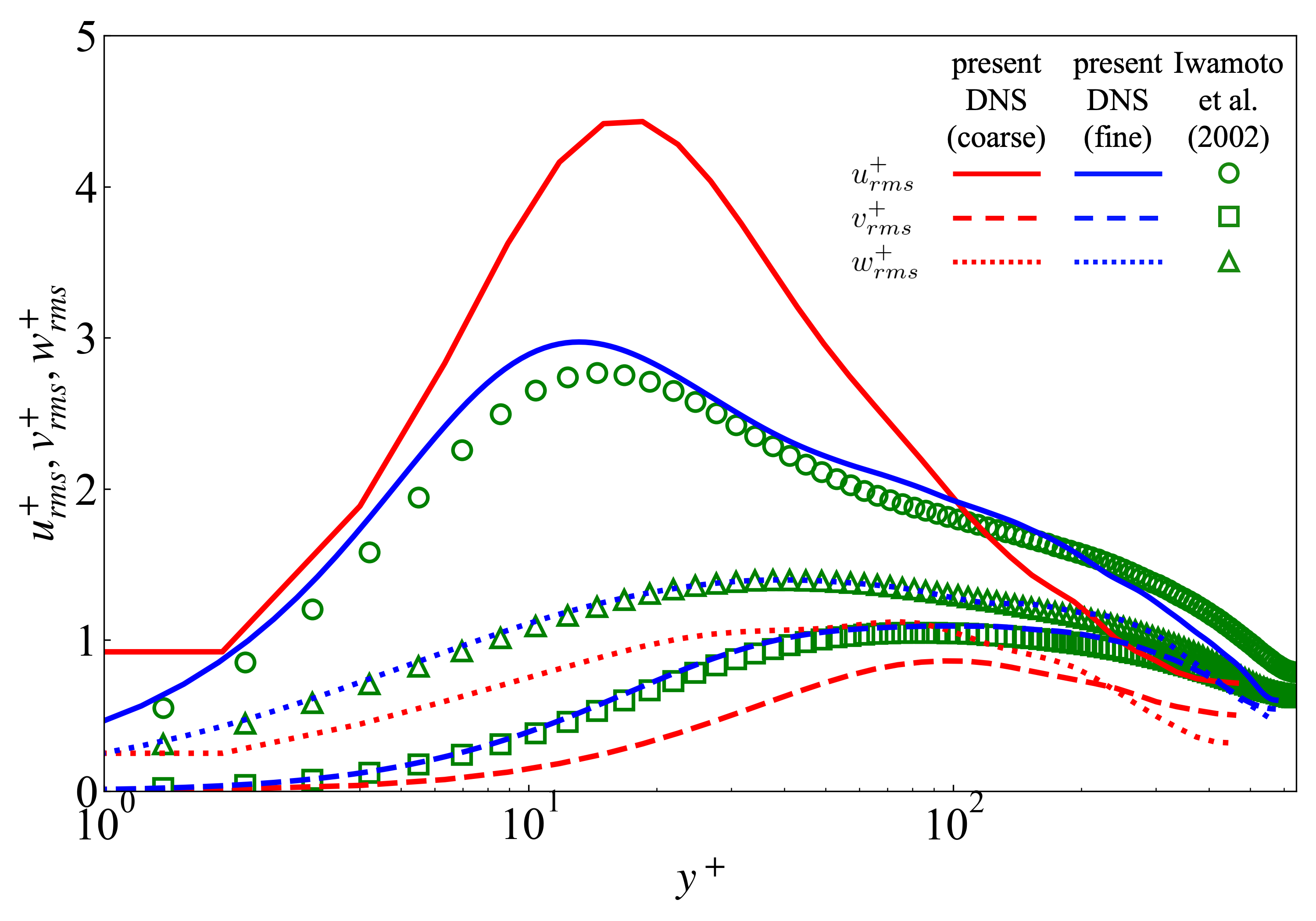}
\end{minipage}

\makebox[\linewidth]{(d)}

\vspace{0.3em}

\begin{minipage}{0.45\linewidth}
    \centering
    \includegraphics[width=\linewidth]{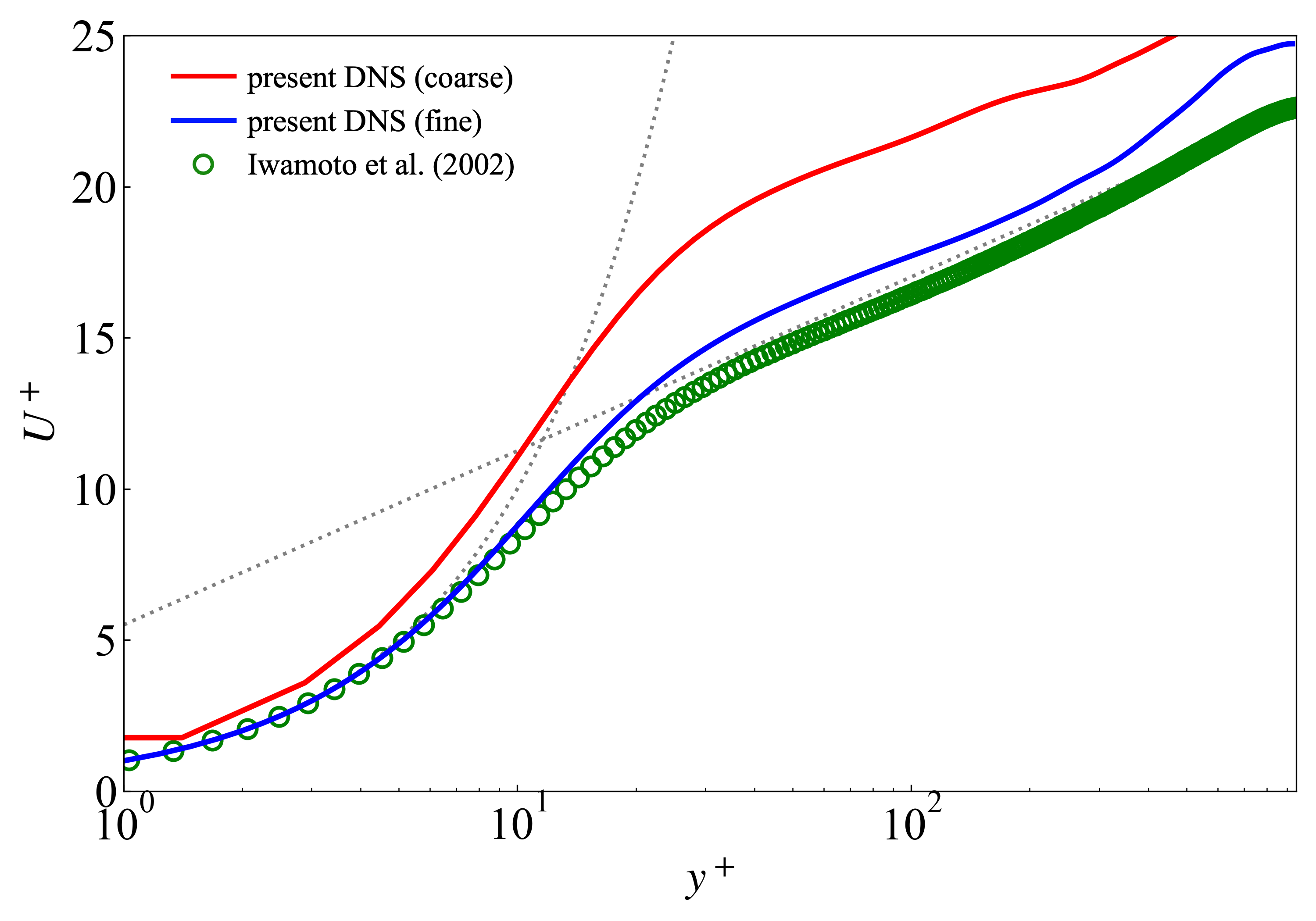}
\end{minipage}
\hfill
\begin{minipage}{0.45\linewidth}
    \centering
    \includegraphics[width=\linewidth]{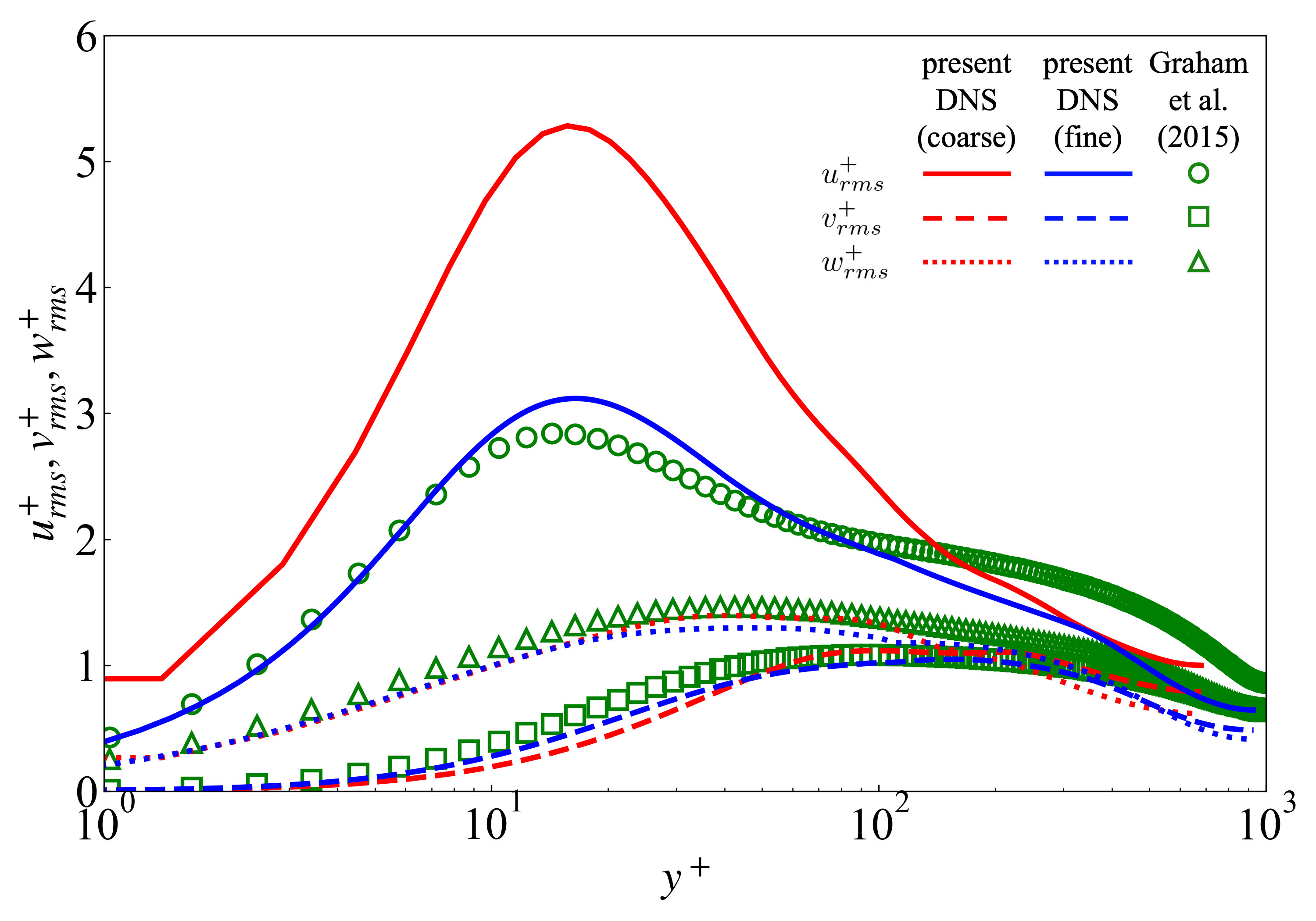}
\end{minipage}

\caption{Mean velocity profiles (left) and RMS velocity fluctuation profiles (right) after the flow reaches a fully developed state for $Re_\tau$ = (a) 150, (b) 300, (c) 642, and (d) 1000. Here, the red and blue curves represent DNS results on coarse and fine grids, respectively. The solid, dashed, and dotted lines for RMS velocity represent the streamwise, wall-normal, and spanwise components, respectively.}
\label{fig2}

\end{figure*}

The profiles of the mean velocity and the root-mean-square (RMS) values of the velocity fluctuations are also compared with those in the turbulent databases \citep{IwamotoSuzukiKasagi2002, GrahamEtAl2015} in Fig.~\ref{fig2}. Throughout the present study, the wall unit is defined based on the actual friction velocity predicted by the corresponding DNS.
The present fine DNS results generally show good agreement with those in the turbulent databases \citep{IwamotoSuzukiKasagi2002, GrahamEtAl2015} for both mean velocity and RMS profiles.
In contrast, the present coarse DNS underestimates the wall shear stress (see $C_f$ in Table~\ref{tab1}), resulting in the overestimation of the mean velocity in the logarithmic layer (see the left column of Fig.~\ref{fig2}). Furthermore, the peak location of the RMS of the streamwise velocity fluctuations shifts away from the wall, and the RMS values of the wall-normal and spanwise velocity fluctuations are significantly underestimated over the entire domain. The purpose of the present study is to reduce these discrepancies by introducing an inner-layer forcing model into the coarse DNS.

\section{Inner-layer forcing model}\label{sec:inner_layer_forcing_model}

\subsection{Framework}
\begin{figure*}[htbp]
  \centerline{\includegraphics[width=5in]{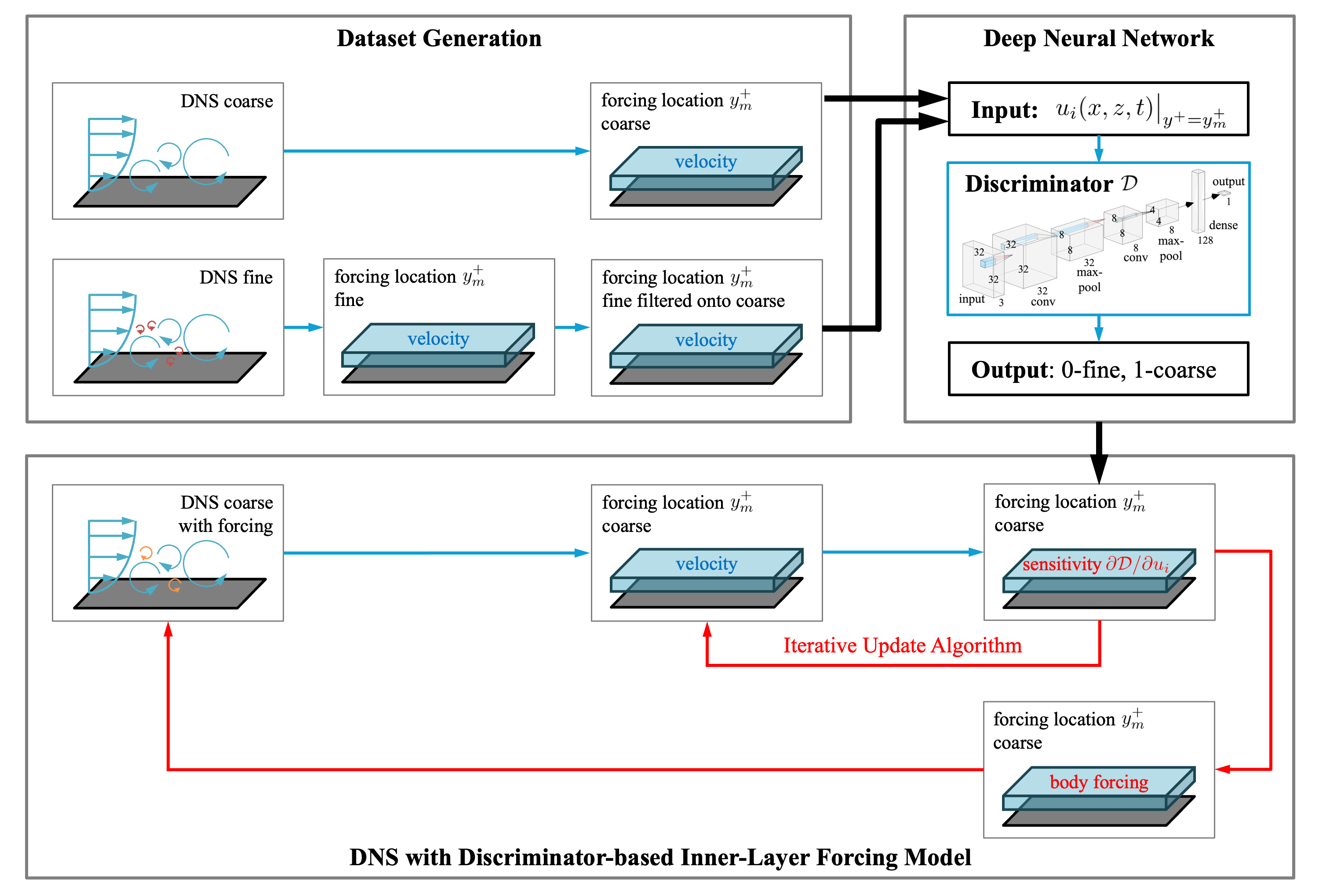}}%
  \caption{Framework of discriminator-based inner-layer forcing model.}
\label{fig3}
\end{figure*}

The framework of the discriminator-based inner-layer forcing model is illustrated in Fig.~\ref{fig3}. It consists of three stages: dataset preparation, training of the neural network, and integration of the trained discriminator into the coarse DNS. First, instantaneous flow fields are extracted on specific wall-parallel planes from both fine and coarse DNSs. Then, a deep neural network is trained to distinguish instantaneous fluctuating flow fields obtained by the fine and coarse DNSs. The detailed network architecture and training procedure are described in the following subsections. Finally, the trained discriminator is integrated as an inner-layer forcing model in the coarse DNS. Using backward propagation, an artificial body force is determined at each step to modify the fluctuating velocity field, making it indistinguishable from that of the fine DNS. We mainly focus on a single forcing location, which is sufficiently effective in correcting the entire flow field, as will be shown in the following sections. The application of the model to multiple forcing locations is also straightforward, and will be evaluated for comparison.

\subsection{Discriminator}\label{subsec::discriminator}
\begin{figure*}[htbp]
  \centering

  \begin{subfigure}{\linewidth}
    \centering
    \caption{}
    \includegraphics[width=0.95\linewidth]{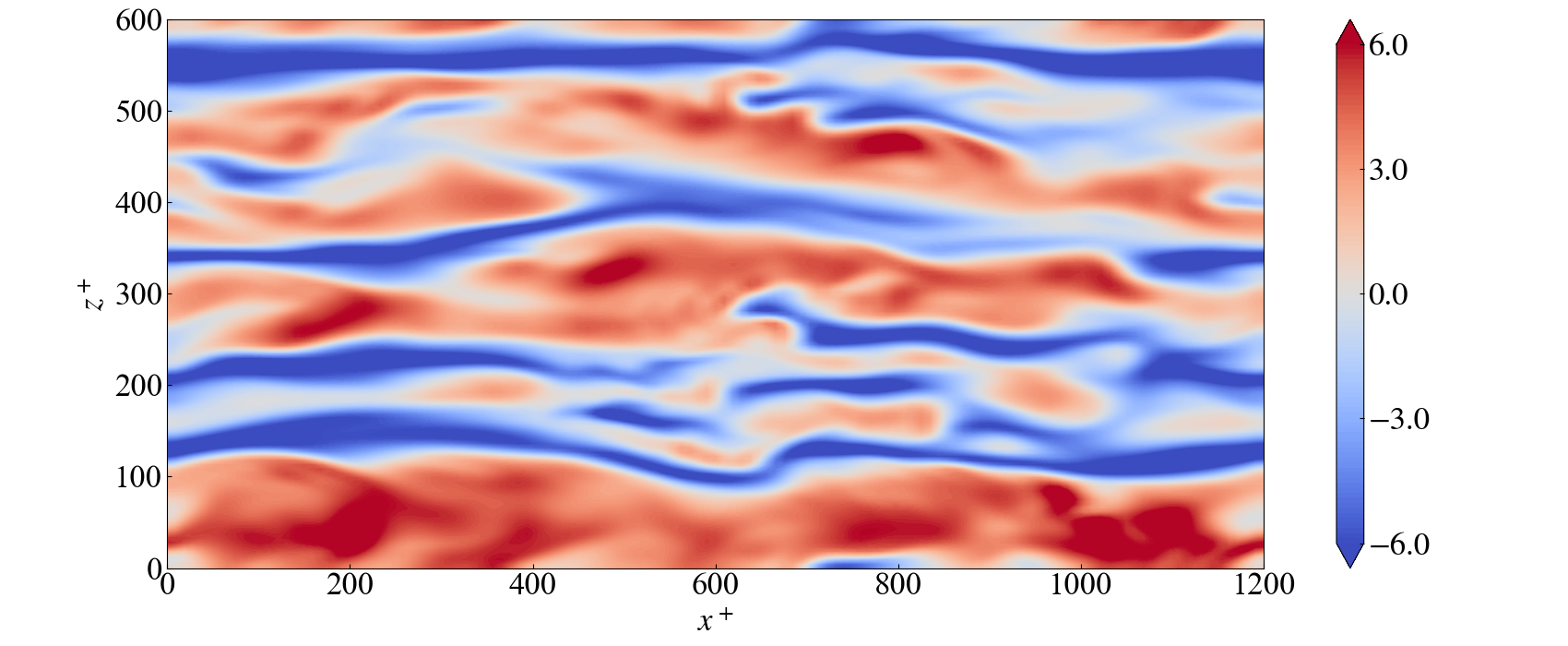}
  \end{subfigure}\par\medskip

  \begin{subfigure}{\linewidth}
    \centering
    \caption{}
    \includegraphics[width=0.95\linewidth]{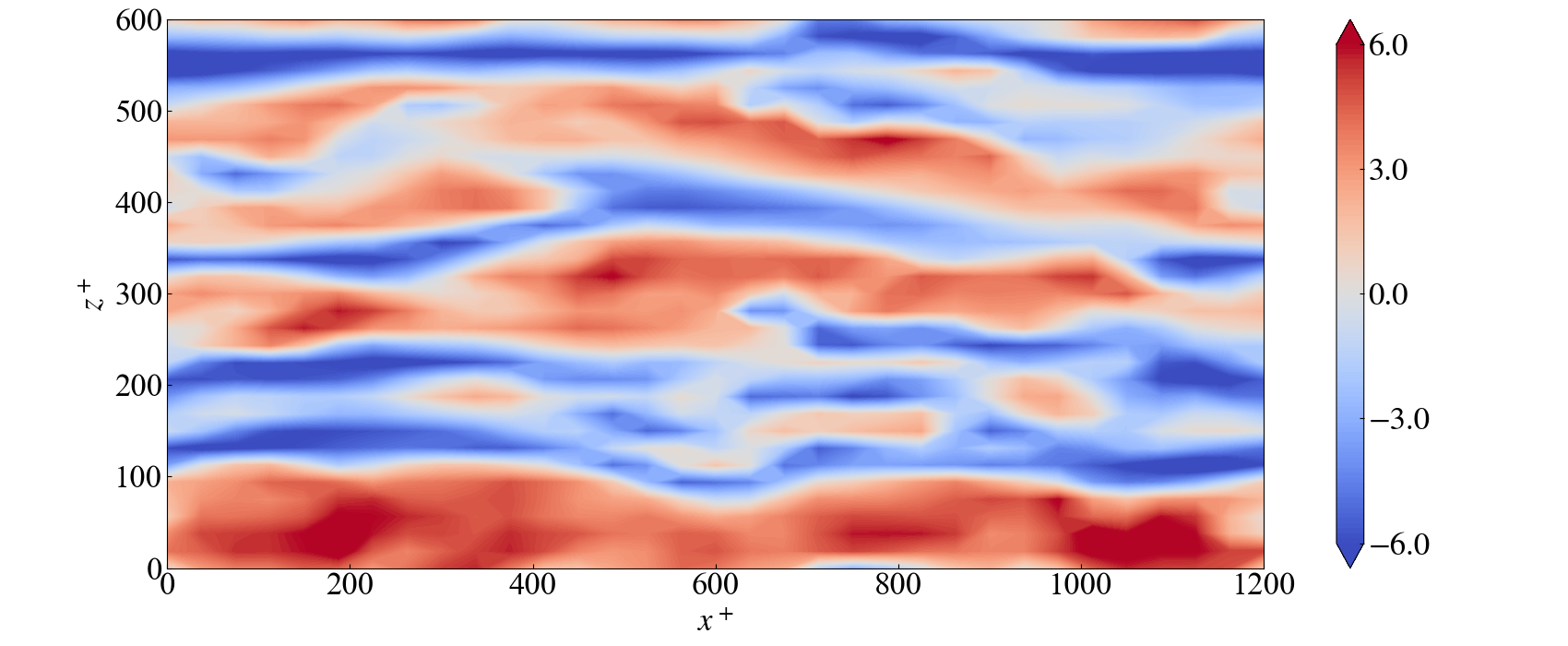}
  \end{subfigure}\par\medskip

  \begin{subfigure}{\linewidth}
    \centering
    \caption{}
    \includegraphics[width=0.95\linewidth]{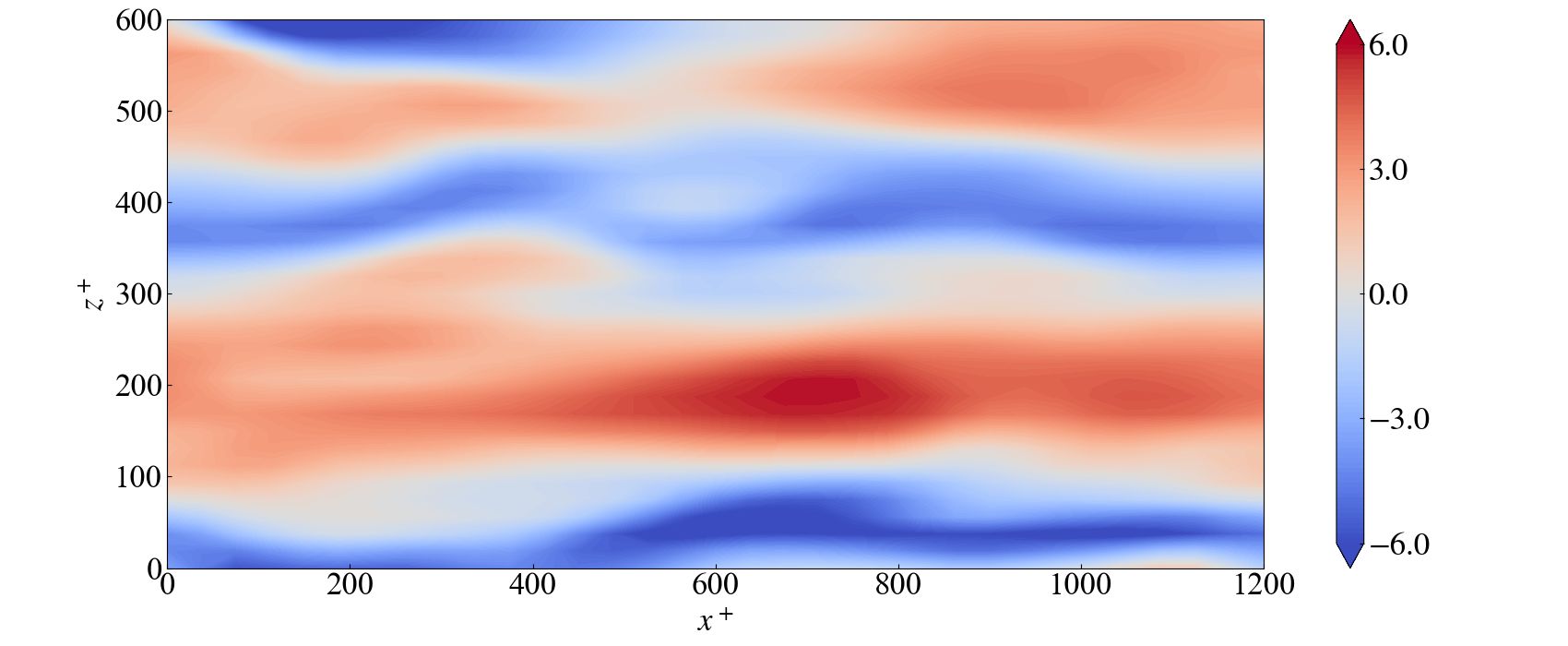}
  \end{subfigure}\par\medskip

  \caption{Instantaneous streamwise velocity fluctuations on the wall-parallel plane $y^+ = 20$ under $Re_\tau = 150$ for (a) DNS on fine grids, (b) its filtered field projected onto the coarse grid, and (c) DNS on coarse grids. Here, the same absolute wall-normal distance is considered, and it is normalized by $u_\tau$ from the fine DNS.}
  \label{fig4}
\end{figure*}

Instantaneous velocity fields of a fully developed turbulent channel flow obtained by the fine and coarse DNSs on a prescribed wall-parallel plane at a certain distance from the wall, $y^+_m$, are extracted and stored as training data. It should be noted that the velocity fields from the fine DNS are projected onto the mesh used in the coarse DNS. Consequently, both datasets have the same dimensions of $N_x^c \times N_z^c \times 3$, where the last dimension corresponds to the three velocity components. An instantaneous streamwise velocity fluctuation field at $y^+_m = 20$ obtained by the fine DNS is shown in Fig.~\ref{fig4}(a), while the same flow field projected onto the coarse mesh is presented in Fig.~\ref{fig4}(b). As observed, fine-scale structural features are well preserved even after downsampling. In contrast, the flow field obtained by the coarse DNS shown in Fig.~\ref{fig4}(c) is dominated by excessively smooth and large-scale flow patterns.

\begin{figure*}[htbp]
  \centerline{\includegraphics[width=5in]{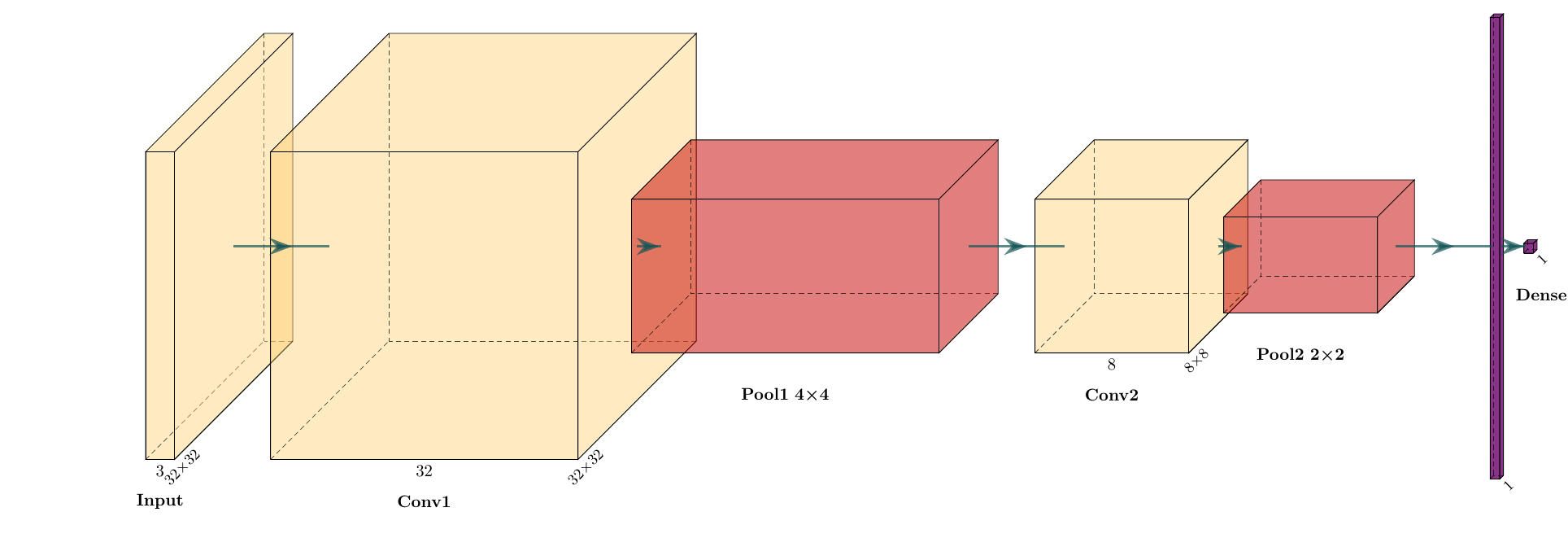}}%
  \caption{Schematic of the discriminator network.}
\label{fig5}
\end{figure*}

Figure~\ref{fig5} illustrates the discriminator network that consists of two convolutional-pooling blocks and one dense layer. The ReLU activation function is employed in the hidden layers to efficiently extract discriminative flow features with robust gradient propagation, while the sigmoid activation function in the output layer provides a binary label: one for the results from the coarse DNS and zero for those from the fine DNS, in accordance with the binary classification formulation \citep{NairHinton2010}. The Adam algorithm is adopted as the optimizer. The training is performed until the loss for the validation dataset falls below $10^{-2}$.

The extracted velocity fields at $y^+_m$ are normalized by subtracting their mean values and then dividing them by their standard deviation as

\begin{equation}
u_i^{\dagger}
=
\frac{u_i - \bar{u}_i}{\sigma_i}.
\label{velocity_normalization}
\end{equation}
The normalized velocity is then used as the input of the discriminator. In this way, the input of the discriminator is only the fluctuating pattern of the velocity fields.
The label is set as 0 for the high-fidelity data from the fine DNS, while it is set as 1 for the low-fidelity data from the coarse DNS. This is adopted as the discriminator output. The loss function is defined based on the cross-entropy as

\begin{equation}
L
=
-\psi \log \hat{\psi}
-
(1-\psi)\log(1-\hat{\psi}),
\label{cross-entropy}
\end{equation}
where $\psi$ is the binary true label (0 or 1), and $\hat{\psi}$ is the network output from 0 to 1. By training the discriminator to minimize the loss function given by Eq.~(\ref{cross-entropy}), we expect its output to predict the correct label.
A total of 80 snapshots of fully developed turbulent flow fields are employed as the dataset. The velocity fields at $y^+_m$ from the bottom wall are used as the training dataset, while the velocity fields at $y^+_m$ from the top wall are used as the validation dataset. Since the interaction between the flow fields near the top and bottom walls is relatively weak \citep{JimenezMoin1991, JimenezPinelli1999}, they are regarded as independent samples in the dataset.

\subsection{Implementation of inner-layer forcing model}\label{subsec::implementation_model}
\begin{figure*}[htbp]
  \centerline{\includegraphics[width=5in]{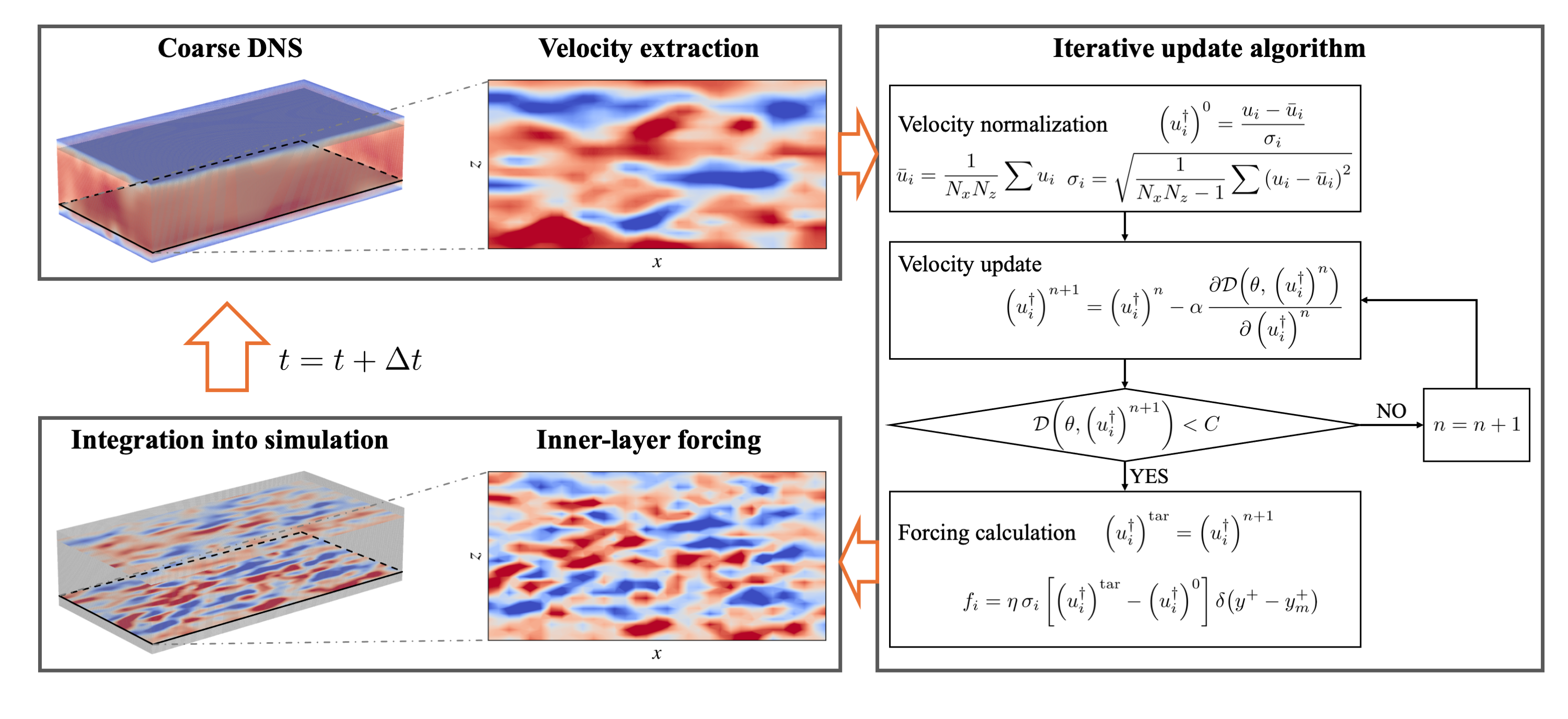}}%
  \caption{Schematic of the integration of the present inner-layer forcing model into the coarse DNS.}
\label{fig6}
\end{figure*}

After a discriminator is trained to distinguish the fluctuating flow fields obtained by the fine and coarse DNSs, it is incorporated into the coarse DNS as the inner-layer forcing model. Figure~\ref{fig6} illustrates the schematic of the integration of the present inner-layer forcing model into the coarse DNS. 
In the present model, a body force is applied to drive the instantaneous velocity field of the coarse DNS toward a desired target velocity field. 
To construct the target velocity field, we utilize backpropagation to iteratively update the instantaneous flow field obtained from the coarse DNS as

\begin{equation}
\left( u_i^{\dagger} \right)^{n+1}
=
\left( u_i^{\dagger} \right)^n
-
\alpha
\frac{
\partial \mathcal{D}\left( \theta, \left( u_i^{\dagger} \right)^n \right)
}{
\partial \left( u_i^{\dagger} \right)^n
},
\label{velocity_update}
\end{equation}
where $\theta$ denotes the frozen parameters of the discriminator $\mathcal{D}$, $\alpha$ is the update step size, and the superscript $n$ is the iteration index. The initial state $\left( u_i^{\dagger} \right)^0$ corresponds to the normalized instantaneous fluctuating velocity fields extracted from the coarse DNS. The iterative update is performed until the discriminator output becomes less than a predefined threshold $C$, which is set to be 0.1 in the present study. Once convergence is reached, the resulting updated velocity field is set as a target velocity field $\left( u_i^{\dagger} \right)^{\mathrm{tar}}$, and the inner-layer forcing is determined by

\begin{equation}
f_i^k
=
\eta \sigma_i^k
\left[
\left( u_i^{\dagger} \right)^{\mathrm{tar},k}
-
\left( u_i^{\dagger} \right)^{0,k}
\right],
\label{forcing_cal}
\end{equation}
where the superscript $k$ denotes the index for the forcing plane, and $\eta$ is the amplification factor, which is set as the inverse of the computational time step. In this way, the inner-layer forcing dynamically drives the velocity field obtained by the coarse DNS toward the target velocity field that is statistically indistinguishable from the fine-DNS velocity fields projected onto the coarse grid, as judged by the well-trained discriminator.

The inner-layer forcing is then integrated into the coarse DNS as

\begin{equation}
\frac{\partial u_i}{\partial t}
+
u_j \frac{\partial u_i}{\partial x_j}
=
-\frac{\partial p}{\partial x_i}
+
\frac{2}{Re_b}
\frac{\partial^2 u_i}{\partial x_j \partial x_j}
+
f_i,
\label{NS_w_forcing}
\end{equation}
where the inner-layer forcing $f_i$ is applied at prescribed wall-parallel planes at different wall-normal locations, $y_m^{+k}$ ($k = 1, \ldots, K$) according to

\begin{equation}
f_i
=
\sum_{k=1}^{K}
f_i^k(x,z,t)
\delta\left( \left| y^+ - y_m^{+k} \right| \right),
\label{forcing_cal_plane}
\end{equation}
where $K$ is the total number of wall-parallel forcing planes near each wall. We note that the same inner-layer forcing model is applied to the top and bottom walls, considering the symmetry of the flow fields.

The above framework is built using \texttt{Python} with the libraries \texttt{TensorFlow} and \texttt{PyFoam}. A DNS solver with the inner-layer forcing is developed based on \texttt{OpenFOAM}. The solver is executed through \texttt{PyFoam} in the \texttt{Python} framework, where the inner-layer forcing is calculated using \texttt{TensorFlow}.

\section{Inner-layer forcing model based on full-plane information}\label{sec:full_plane}

\subsection{Case setup}
The inner-layer forcing model developed in \S\ref{sec:inner_layer_forcing_model} is applied to the channel flow simulations described in \S\ref{sec:dataset_generation}. Table~\ref{tab2} summarizes the flow conditions and the locations of the discrimination planes which are also the same as the forcing planes in the present model as explained in \S\ref{subsec::implementation_model}. We recall that all simulations are conducted under a constant flow rate, and the bulk Reynolds number $Re_b$ is prescribed and changed systematically, such that the resulting friction Reynolds numbers $Re_\tau$ are approximately equal to 150, 300, 642, and 1000. These values are consistent with those in the reference database \citep{IwamotoSuzukiKasagi2002, GrahamEtAl2015}.
In the case naming convention, the number following ``Re'' represents the target value of $Re_\tau$ under which a simulation is conducted. The number following ``D'' refers to the value of $Re_\tau$ for which the discriminator is trained. As will be shown later, the Reynolds numbers for discriminator training and model evaluation can differ. In addition, the number following ``Y'' denotes the wall-normal distance in the wall unit from which velocity fields are extracted to train the discriminator. The notation ``YM'' represents cases utilizing multiple discrimination (and therefore, forcing) locations.

\begin{table}
\centering

\caption{Case setup and \textit{a posteriori} results for DNSs with the
present inner-layer forcing model based on full-plane information.}
\label{tab2}

\begin{adjustbox}{max width=\textwidth}
\begin{tabular}{lcccccc}

\multirow{2}{*}{\textbf{Case}}
& \multicolumn{2}{c}{\textbf{Training condition}}
& \multicolumn{4}{c}{\textbf{\textit{A posteriori} test}} \\

&
\makecell{\boldmath$Re_\tau$\\\textbf{(training)}}
& \makecell{\textbf{Discrimination}\\\textbf{plane }$\boldsymbol{y_m^+}$}
& \makecell{\boldmath$Re_\tau$\\\textbf{(target)}}
& \makecell{\boldmath$Re_\tau$\\\textbf{(fine)}}
& \makecell{\boldmath$Re_\tau$\\\textbf{(coarse)}}
& \makecell{\boldmath$Re_\tau$\\\textbf{(coarse with the present model)}} \\

Re150D150Y12
& 150 & 12 & 150 & 152.1 & 126.1 & 133.9 \\
Re150D150Y20
& 150 & 20 & 150 & 152.1 & 126.1 & 163.9 \\
Re150D150Y35
& 150 & 35 & 150 & 152.1 & 126.1 & 154.1 \\
Re150D150Y58
& 150 & 58 & 150 & 152.1 & 126.1 & 162.0 \\
Re150D150YM
& 150 & 10, 20, 35, 58 & 150 & 152.1 & 126.1 & 146.6 \\
Re300D300Y20
& 300 & 20 & 300 & 296.2 & 243.0 & 294.5 \\
Re642D642Y20
& 642 & 20 & 642 & 627.7 & 535.3 & 633.8 \\
Re1000D1000Y20
& 1000 & 20 & 1000 & 935.0 & 797.6 & 848.2 \\
Re300D150Y20
& 150 & 20 & 300 & 296.2 & 243.0 & 273.4 \\
Re642D150Y20
& 150 & 20 & 642 & 627.7 & 535.3 & 579.6 \\
Re1000D150Y20
& 150 & 20 & 1000 & 935.0 & 797.6 & 837.6 \\

\end{tabular}
\end{adjustbox}

\end{table}

\subsection{Training and \textit{a priori} test of discriminator}\label{subsec::training}
\begin{figure*}[htbp]
\centering

\makebox[\linewidth]{(a)}
\vspace{0.3em}
\begin{minipage}{0.48\linewidth}
    \centering
    \includegraphics[width=\linewidth]{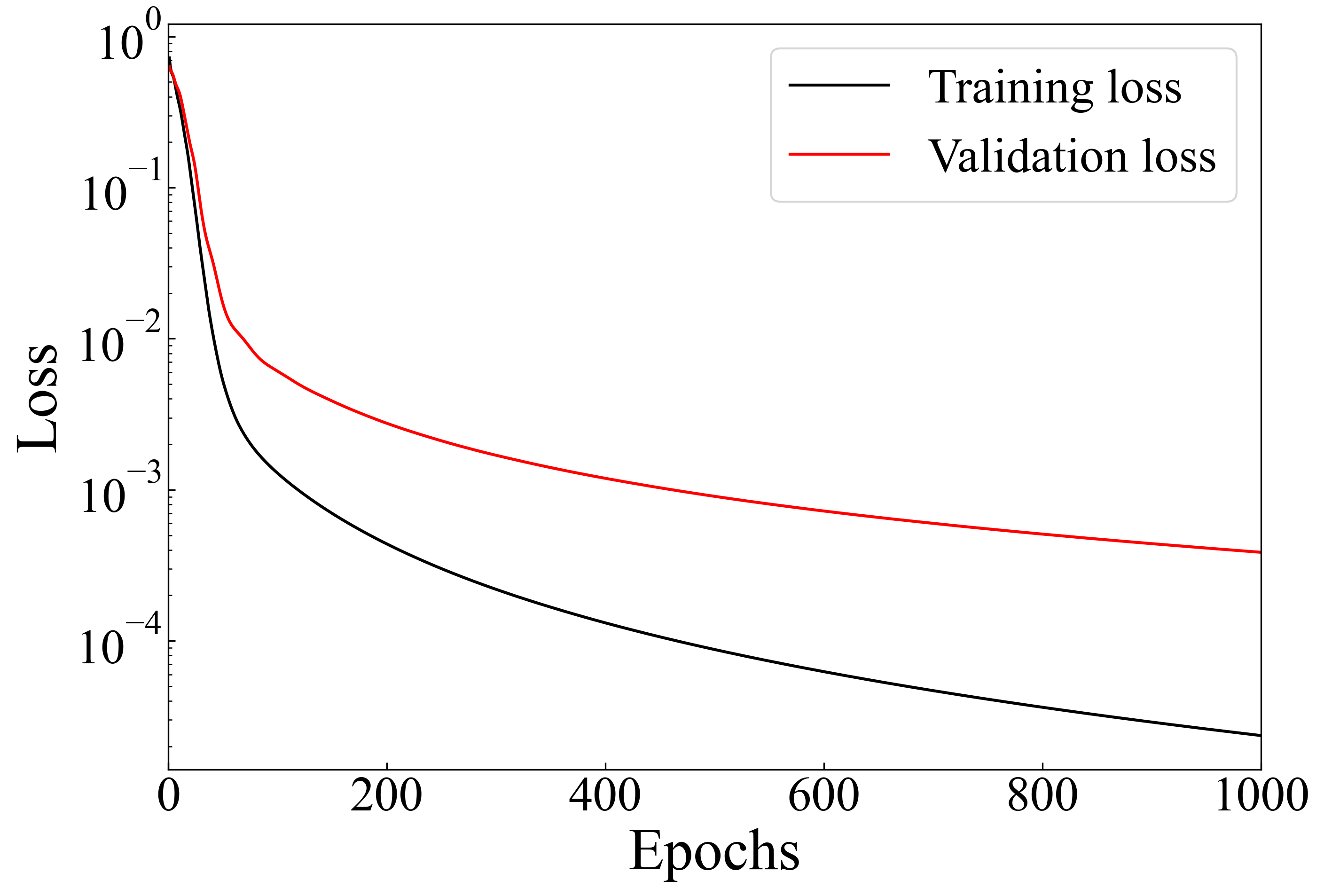}
\end{minipage}
\vspace{1.0em}

\vspace{0.3em}
\begin{minipage}{0.48\linewidth}
    \centering
    \makebox[\linewidth]{(b)}
    \includegraphics[width=\linewidth]{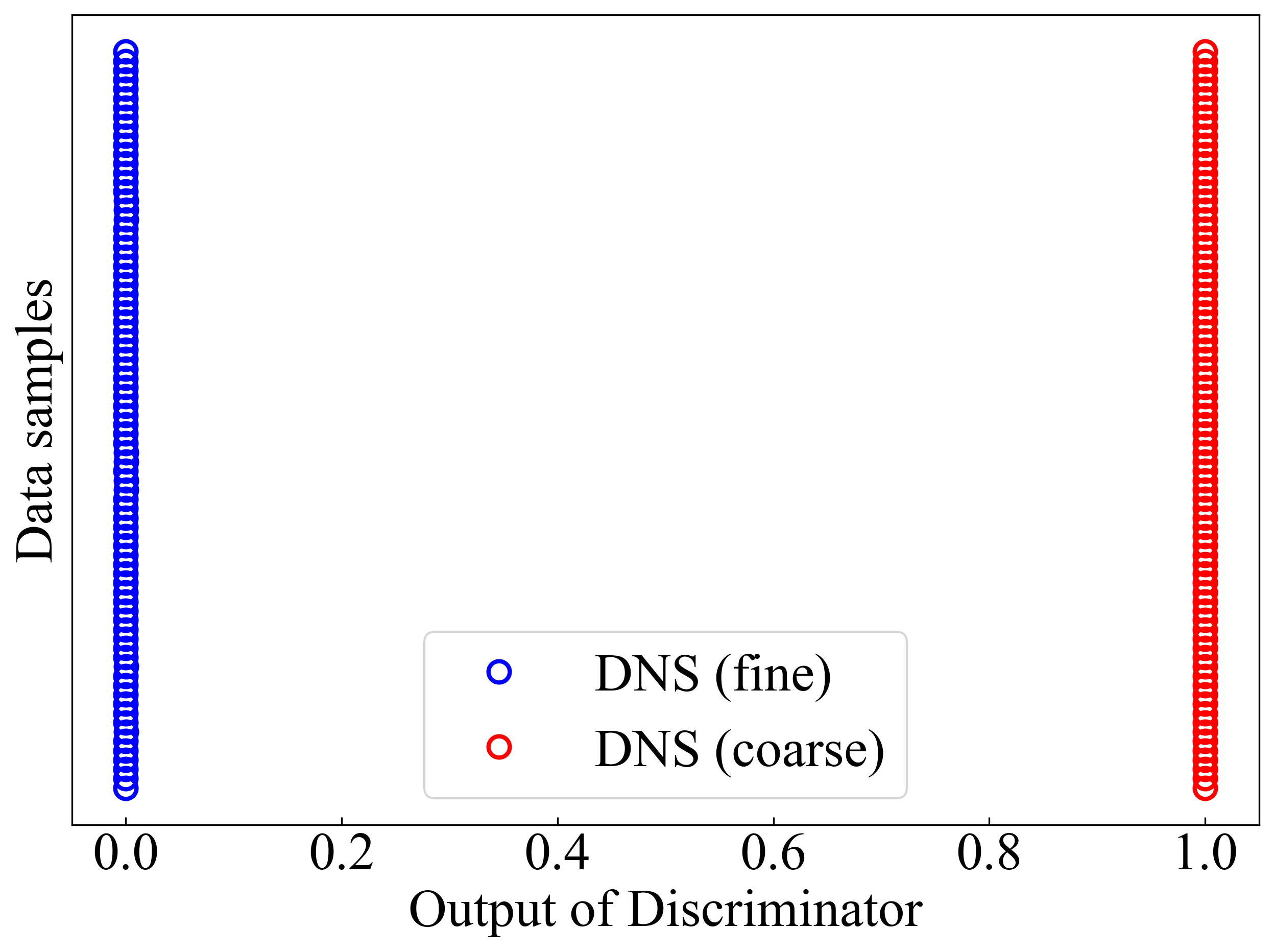}
\end{minipage}
\hfill
\begin{minipage}{0.48\linewidth}
    \centering
    \makebox[\linewidth]{(c)}
    \includegraphics[width=\linewidth]{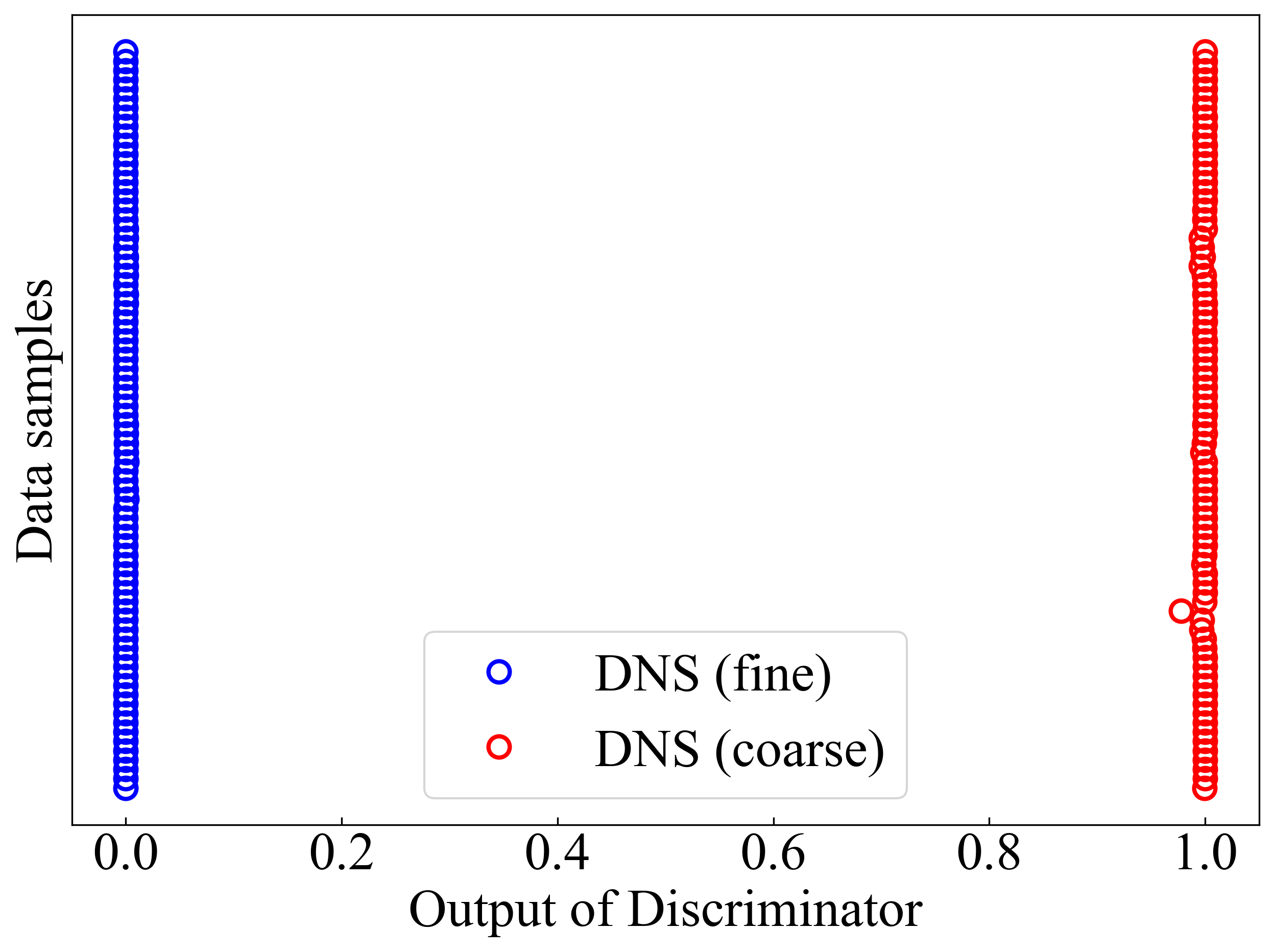}
\end{minipage}

\caption{(a) Loss evolution during training and the performance of the discriminator for (b) training and (c) validation datasets for the full-plane discriminator under $Re_\tau = 150$.}
\label{fig7}

\end{figure*}

We first start from the training of the discriminator for distinguishing simulation results from coarse and fine DNSs, which is a key component of the present inner-layer forcing model. To show the typical training process, the evolution of the training and validation losses as a function of the number of training epochs for Case Re150D150Y20 is plotted in Fig.~\ref{fig7}(a). We recall that the discrimination plane is located at $y^+ = 20$ for $Re_\tau = 150$ in this configuration, as listed in Table~\ref{tab2}. The training loss decreases rapidly during the initial epochs and continues to decay monotonically. The validation loss exhibits a similar decreasing trend, albeit remaining slightly higher than the training loss. The absence of saturation or an increasing trend in the validation loss indicates stable convergence without overfitting throughout the training process.
The outputs of the corresponding well-trained discriminator for the training and validation datasets are plotted in Figs.~\ref{fig7}(b) and (c), respectively. Here, the vertical axis corresponds to individual snapshot samples obtained from the fine (blue) and coarse (red) DNSs, while the horizontal axis denotes the discriminator output. As explained in \S\ref{subsec::discriminator}, the discriminator is trained to output $0$ for velocity fields from the fine DNS, and $1.0$ for those from the coarse DNS. When the classification threshold is set to $0.5$, the classification accuracy for both training and validation datasets reaches 100\%, demonstrating that the discriminator has successfully learned to distinguish between the flow fields obtained from the coarse and fine DNSs.

\subsection{Effects of a forcing location}\label{subsec::forcing_location}
\begin{figure*}[htbp]
\centering
\begin{subfigure}{0.48\linewidth}
    \caption{}
    \includegraphics[width=\linewidth]{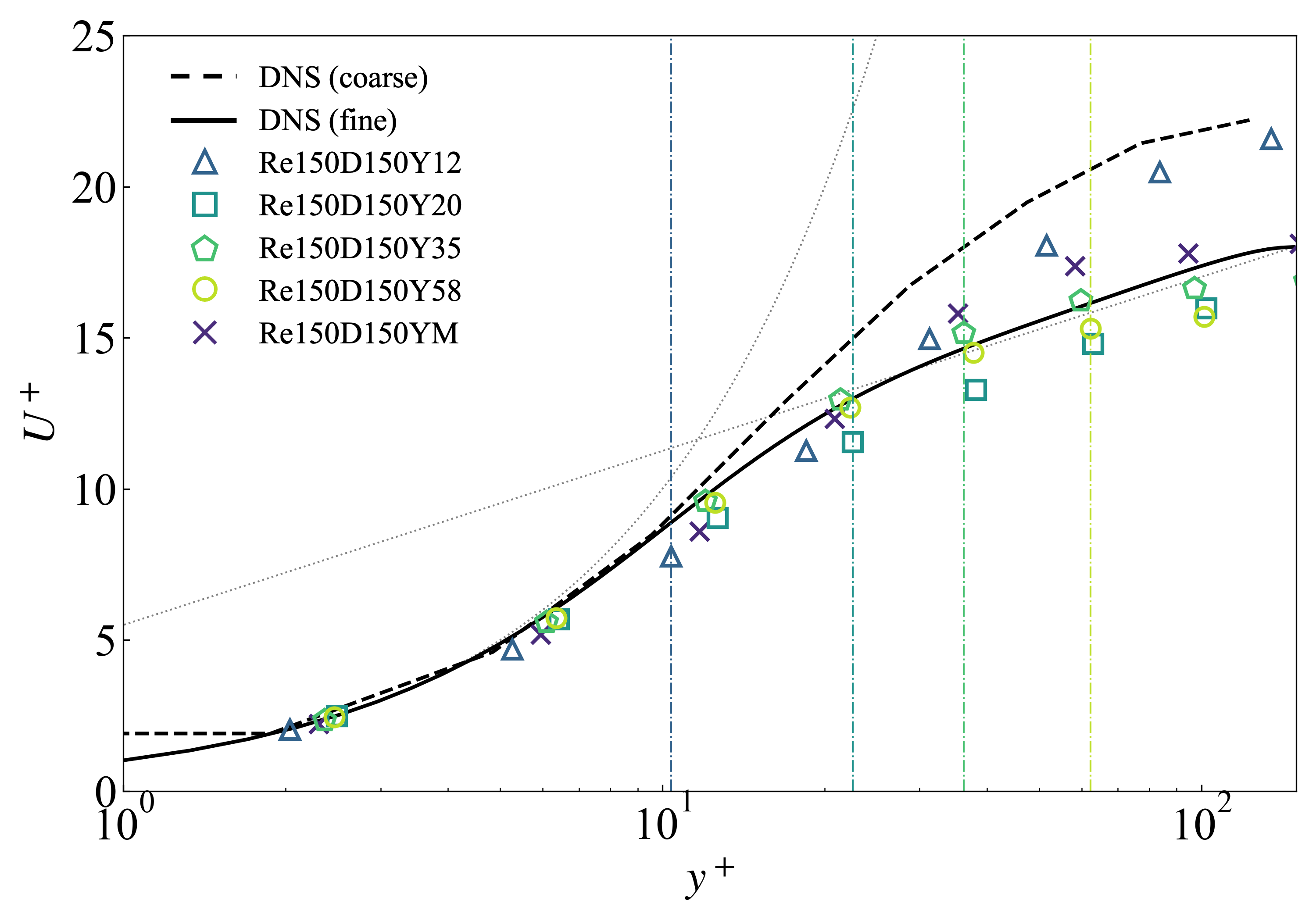}
    \centering
\end{subfigure}
\hfill
\begin{subfigure}{0.48\linewidth}
    \caption{}
    \includegraphics[width=\linewidth]{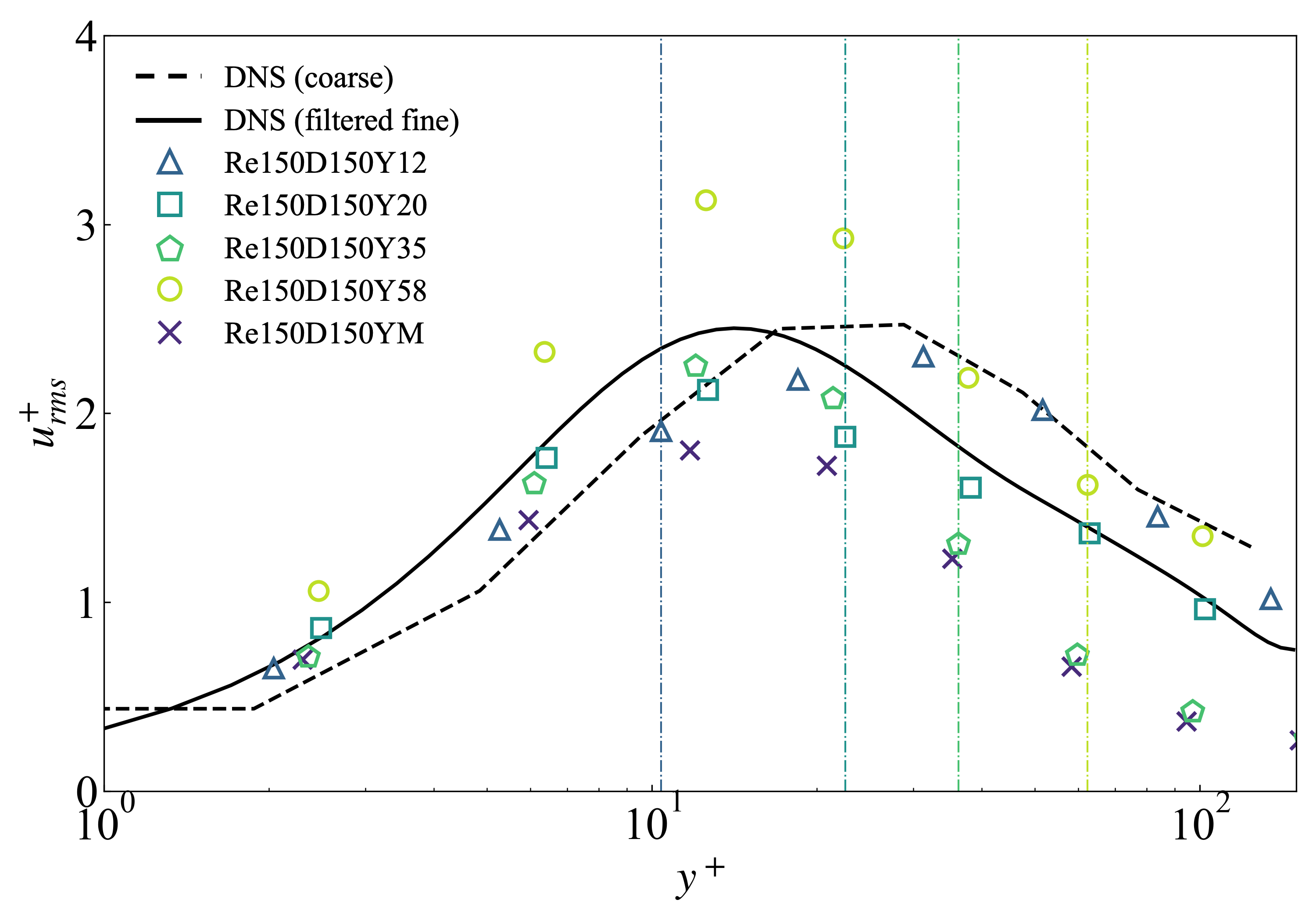}
    \centering
\end{subfigure}
\begin{subfigure}{0.48\linewidth}
    \caption{}
    \includegraphics[width=\linewidth]{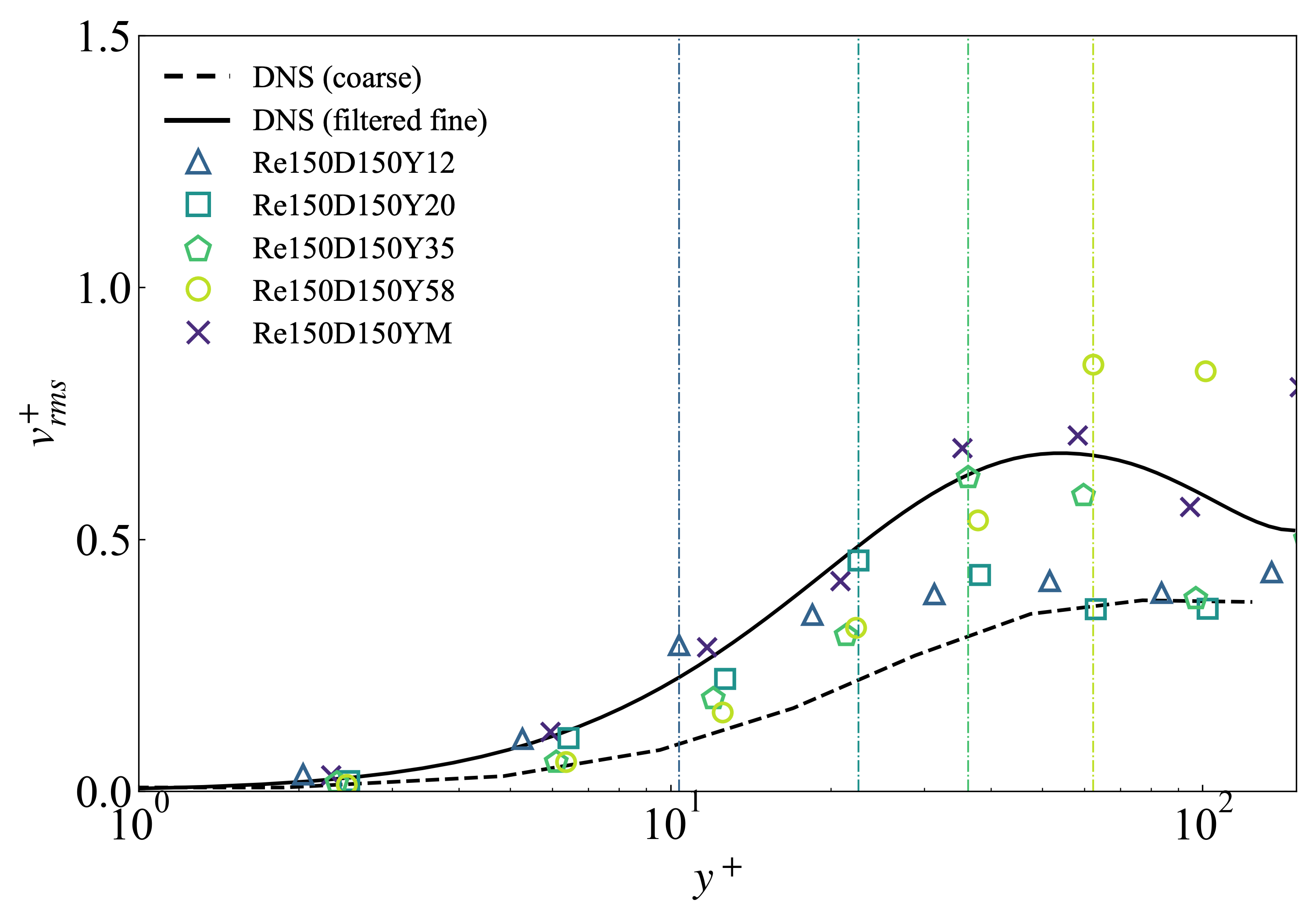}
    \centering
\end{subfigure}
\hfill
\begin{subfigure}{0.48\linewidth}
    \caption{}
    \includegraphics[width=\linewidth]{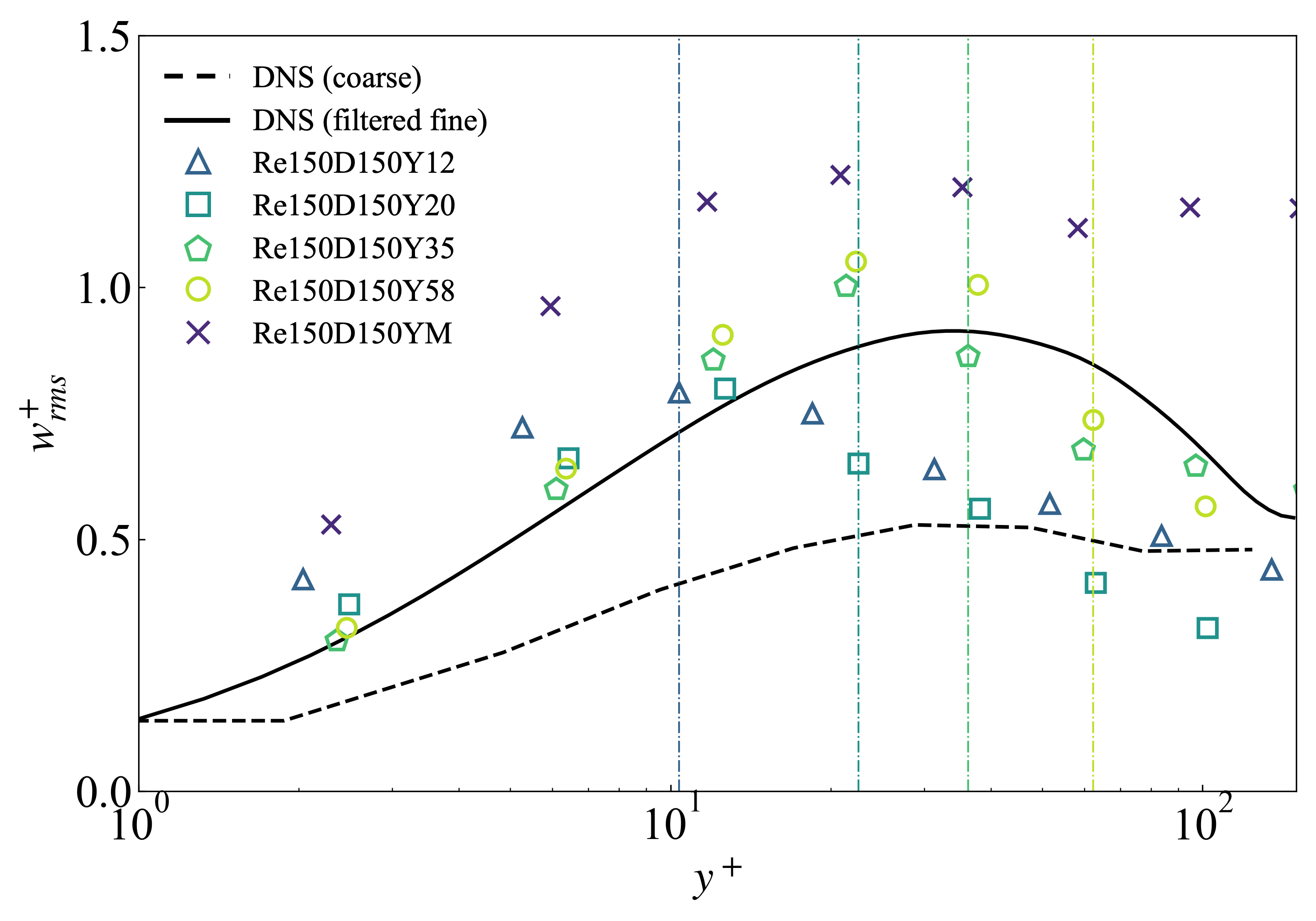}
    \centering
\end{subfigure}

\caption{Prediction results of the present model for (a) mean velocity and velocity fluctuation profiles in (b) streamwise, (c) wall-normal, and (d) spanwise directions for cases Re150D150Y12, Re150D150Y20, Re150D150Y35, Re150D150Y58, and Re150D150YM. Here, the red and blue curves represent the coarse and fine DNS results, respectively. The vertical dashed line corresponds to the forcing location in each case.}
\label{fig8}
\end{figure*}

After being trained, the discriminator is integrated as an inner-layer forcing model into the coarse DNS as presented in \S\ref{subsec::implementation_model}. First, we focus on the influence of the forcing location on the \textit{a posteriori} performance of the present inner-layer forcing model through Cases Re150D150Y12, Re150D150Y20, Re150D150Y35, Re150D150Y58, and Re150D150YM, where multiple forcing planes are employed.
When the present model is applied, the relative error in the predicted $Re_\tau$ compared to the target value is significantly reduced from 16.12\% (the coarse DNS without the forcing) to around 5\% across most cases. Among all the cases, Case Re150D150Y12, where the forcing location is the closest to the wall, i.e., $y^+_m = 12$, results in the least accurate prediction. Furthermore, increasing the number of forcing planes in Case Re150D150YM does not further enhance the performance compared to Case Re150D150Y35 that provides the best prediction performance among the single-plane forcing configurations. 
Figure~\ref{fig8} shows the mean velocity profiles and the profiles of the RMS velocity fluctuations obtained from the present forcing model for different forcing locations $y^+_m$. Note that, in the plot of the RMS values, the reference fine DNS data are spatially filtered onto the corresponding coarse grids for a direct comparison.

For the mean velocity profiles in Fig.~\ref{fig8}(a), Cases Re150\allowbreak D150\allowbreak Y20 and Re150\allowbreak D150\allowbreak Y35 successfully eliminate the log-layer mismatch and show good agreement with the fine DNS results across the entire channel. In contrast, when the forcing is imposed too close to the wall, i.e., at $y^+_m = 12$, the mean velocity in the logarithmic region remains overpredicted (see Case Re150D150Y12 in Fig.~\ref{fig8}(a)), behaving similarly to the unforced coarse DNS. Moving the forcing further into the buffer layer progressively improves the profile, whereas applying the forcing at multiple wall-normal locations does not yield further improvement. These results suggest that forcing at a single location in the buffer layer ($y^+_m = 20$ or 35) is sufficient to accurately reconstruct the mean velocity profile. This is also consistent with the trend of the predicted $Re_\tau$ listed in Table~\ref{tab2}.

Regarding the RMS profiles of the velocity fluctuations shown in Figs.~\ref{fig8}(b)-(d), when the forcing location is nearest to the wall, i.e., $y^+_m = 12$, the profile of $u^{+}_{rms}$ is almost unchanged from that obtained by the coarse DNS without the model. As the forcing location moves further into the buffer layer ($y^+_m = 20$ and $35$), the peak location of $u^{+}_{rms}$ approaches the wall, agreeing well with the fine DNS data. However, in Case Re150D150Y35, $u^{+}_{rms}$ is slightly underestimated around $y_m^+ = 35$, whereas moving the forcing location further away from the wall to $y^+_m = 58$ leads to overestimation. 
As shown in Figs.~\ref{fig8}(c) and (d), $v^{+}_{rms}$ and $w^{+}_{rms}$ generally increase as the forcing location is moved away from the wall, with Cases Re150D150Y20 and Re150D150Y35 exhibiting the best agreement with the fine DNS. Consistent with the findings for the mean velocity profile, applying forcing at multiple planes (Case Re150D150YM) yields no noticeable improvement across all three velocity components. 

In summary, accurate predictions are achieved when the forcing location is set to approximately $y^+_m = 20$, which is consistent with the results of the mean velocity profiles shown in Fig.~\ref{fig8}(a). Accordingly, we focus on the forcing location at $y^+_m = 20$ in the remainder of this study. It is worth emphasizing that the present model takes as input and corrects only the fluctuating velocity components at a single discrimination plane. Nevertheless, this localized correction of near-wall velocity fluctuations propagates throughout the entire domain, and leads to a substantially improved prediction of the overall mean velocity field. 
Finally, it is of interest to assess the robustness of the present inner-layer model when implemented in other solvers based on different spatiotemporal discretization schemes. For this, we implemented the present inner-layer model in the high-order finite-difference solver \texttt{Incompact3D} \citep{LaizetLamballais2009}, yielding an improvement of the prediction accuracy similar to that obtained in \texttt{OpenFOAM} (see Appendix~\ref{appB} for details). We emphasize that the discriminator used in the inner-layer model for \texttt{Incompact3D} was trained on the datasets obtained by \texttt{OpenFOAM}. This confirms the transferability of the present model across different solvers. 

\subsection{Application to higher Reynolds numbers}
In this subsection, we focus on the applications of the present model to higher Reynolds numbers. Specifically, we consider Cases Re300\allowbreak D300\allowbreak Y20, Re642\allowbreak D642\allowbreak Y20, and Re1000\allowbreak D1000\allowbreak Y20, where the training of the discriminator is carried out at the same Reynolds number as that where the \textit{a posteriori} test is conducted. As shown in Table~\ref{tab2}, the predicted $Re_\tau$ generally agrees well with the fine DNS results up to $Re_\tau = 642$, whereas slight underestimation can be confirmed at $Re_\tau = 1000$. 
This can be attributed to the relatively small computational domain used in the present study. As shown in Appendix~\ref{appA}, these discrepancies are indeed mitigated when the computational domain is enlarged. We have also confirmed that the improvement of the prediction performance of the present model is obtained similarly when the larger domain is adopted. Since the essential conclusions are not affected by the domain size, we focus on the results obtained in the small domain below.

\begin{figure*}[htbp]
  \centering

  \begin{subfigure}{\linewidth}
    \centering
    \caption{}
    \includegraphics[width=0.85\linewidth]{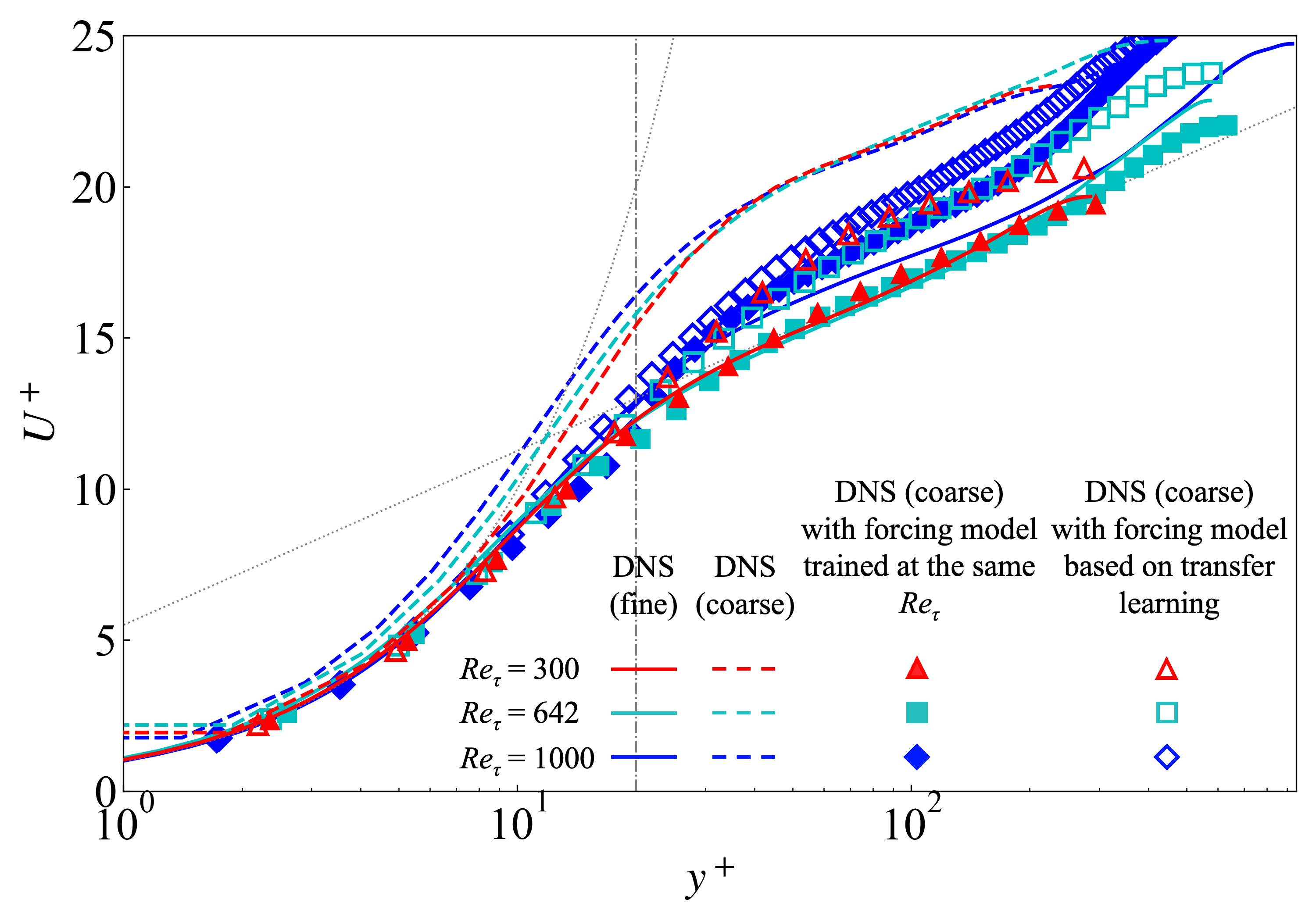}
  \end{subfigure}\par\medskip

  \begin{subfigure}{\linewidth}
    \centering
    \caption{}
    \includegraphics[width=0.85\linewidth]{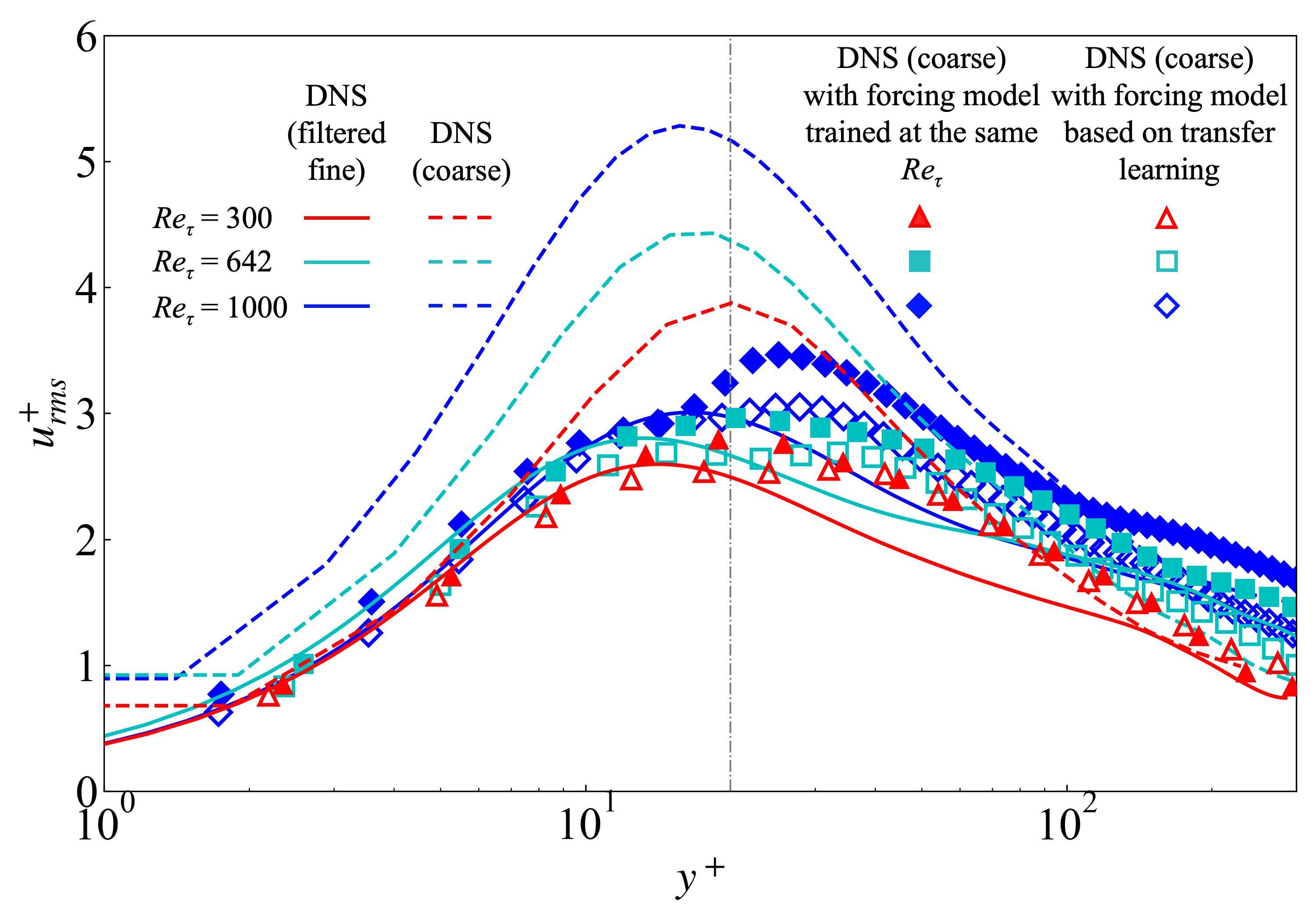}
  \end{subfigure}\par\medskip

  \caption{Prediction results of the present model at different Reynolds numbers for (a) mean velocity and (b) streamwise velocity fluctuation profiles. The cases trained at the same $Re_\tau$ are Re300D300Y20, Re642D642Y20, and Re1000D1000Y20, while the transfer-learning cases trained at low $Re_\tau$ are Re300D150Y20, Re642D150Y20, and Re1000D150Y20. The solid and open symbols represent the results obtained by DNS with the present forcing model trained at the same $Re_\tau$ and at low $Re_\tau$, respectively. The vertical dashed-dotted line indicates the forcing location, i.e., $y^+_m = 20$.}
  \label{fig9}
\end{figure*}

Figures~\ref{fig9}(a) and (b) plot the profiles of the mean velocity and the streamwise velocity fluctuation obtained by DNS with the present forcing model under different $Re_\tau$ with solid symbols. As the present forcing is introduced, both the mean velocity and the streamwise velocity fluctuation approach the fine DNS results, demonstrating the effectiveness of the present model in high-$Re_\tau$ flows.
At the highest $Re_\tau$ of 1000, while the prediction is still improved by the present model, the discrepancies in the mean velocity and streamwise velocity fluctuation profiles from those of the fine DNS become more apparent. At high Reynolds numbers, the outer region expands relatively in the wall unit. Since the present forcing model is designed to correct only the near-wall dynamics, the lack of model correction in the under-resolved outer layer could be a reason for the deterioration in predictive performance. This lack of the outer-layer resolution can be compensated by incorporating a conventional subgrid-scale (SGS) model as demonstrated in Appendix~\ref{appC}. Although the integration of the present inner-layer model into LES is straightforward and promising for extending its applicability, it is outside the scope of this study and will be addressed in future research.

The effectiveness of the forcing applied at $y_m^+=20$ across different Reynolds numbers can be attributed to the approximate similarity of near-wall turbulent motions in wall units. However, with increasing $Re_\tau$, the growing influence of outer-layer motions on near-wall turbulence introduces Reynolds-number-dependent effects that may not be fully captured by forcing applied at a single wall-normal location, potentially explaining the diminished improvement observed at $Re_\tau=1000$.

\subsection{Transfer learning}
In the previous subsection, we focused on the baseline setup where the forcing is determined by the discriminator trained at the same $Re_\tau$. Here, we consider transferability across Reynolds numbers, where the discriminator trained at a low $Re_\tau$ is applied to the inner-layer forcing model for higher-$Re_\tau$ cases.
As listed in Table~\ref{tab2}, when the discriminator trained at the low Reynolds number of $Re_\tau = 150$ is employed to determine the inner-layer forcing for cases $Re_\tau = 300$, 642, and 1000, which correspond to Cases Re300D150Y20, Re642D150Y20, and Re1000D150Y20, the predictions are consistently improved, although the wall shear stress is slightly underestimated compared to that predicted by the discriminator trained at the same Reynolds number.
Figure~\ref{fig9} shows the mean velocity and streamwise velocity fluctuation profiles obtained from the coarse DNS with the present forcing model based on this transferability test. Overall, both the mean velocity and streamwise velocity fluctuation are significantly improved relative to the results of the coarse DNS without the model.
We recall that, in the present transfer learning, the grid resolutions of the fine and coarse DNSs in wall units are kept identical across the different Reynolds numbers. This successful transferability strongly supports the hypothesis that the near-wall turbulence dynamics scaled by wall units are universal across different Reynolds numbers \citep{FischerJovanovicDurst2001, HoyasJimenez2006}.

As shown in Fig.~\ref{fig9}(a), although the predicted mean velocity profiles obtained by the transfer model are significantly improved compared to the coarse DNS without the model, the predictions are slightly inferior to those obtained by the present forcing model trained at the same $Re_\tau$. This trend can also be confirmed in the predictions of the wall shear stress as listed in Table~\ref{tab2}.
As for the streamwise velocity fluctuation shown in Fig.~\ref{fig9}(b), the prediction obtained by the transfer model is also improved compared to the coarse DNS without the model, whereas the peak in $u^{+}_{rms}$ is suppressed compared to that obtained from the present forcing model trained at the same $Re_\tau$.
The slight deterioration of the predictive performance when applying the transfer model for different Reynolds numbers shown in Fig.~\ref{fig9} could be attributed to the Reynolds number dependence of the dynamics of near-wall turbulence. As $Re_\tau$ increases, large-scale structures in the outer region become increasingly significant \citep{FischerJovanovicDurst2001, HoyasJimenez2006}, modulating the inner-layer structures through inner-outer interactions \citep{MathisHutchinsMarusic2011}. 
These Reynolds-number-dependent features may be inherently captured when the discriminator is trained at the same Reynolds number, whereas they might not be fully accounted for when transferring a lower-Reynolds-number model. Addressing such Reynolds-number effects on inner-layer modulations remains a subject for future research.

\begin{figure*}[htbp]
  \centerline{\includegraphics[width=5in]{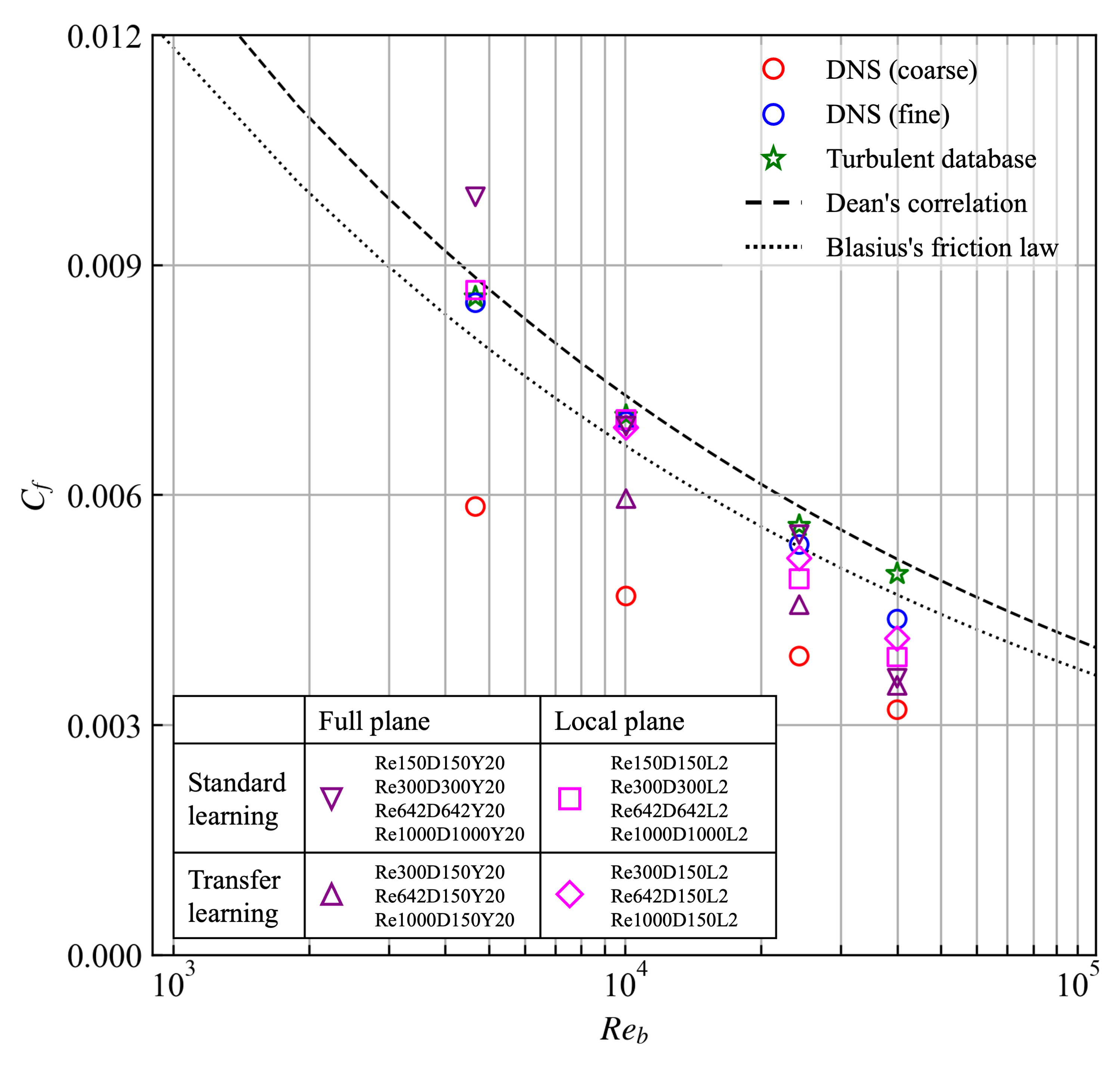}}%
  \caption{Skin friction coefficient $C_f$ versus bulk Reynolds number $Re_b$ using the full-plane discriminator.}
\label{fig10}
\end{figure*}

Figure~\ref{fig10} summarizes the predicted skin friction coefficient $C_f$ versus the bulk Reynolds number $Re_b$. As indicated by the upward and inverted triangles in Fig.~\ref{fig10} for the baseline and transfer models, respectively, the predicted $C_f$ by the coarse DNS with the present forcing model is significantly improved relative to that obtained from the coarse DNS without the model. When the discriminator is trained at the same $Re_\tau$, the relative error in $C_f$ is reduced from 29.53\% to 9.28\% on average, whereas this value slightly increases to 16.28\% when the transfer model is applied.

\subsection{Mechanisms of energy injection and redistribution in the inner-layer forcing model}\label{subsec::spectra_analysis}
To elucidate the mechanism by which the inner-layer forcing corrects the under-resolved flow field, we consider the following budget equation for the turbulent kinetic energy $e = \frac{1}{2}\overline{u'_i u'_i}$:
\begin{equation}
\begin{aligned}
0 = \frac{De}{Dt}
={}&
\underbrace{
-\overline{u'v'}
\frac{\partial \overline{u}}{\partial y}
}_{\text{$\mathcal{P}$: production}}
\;\;
\underbrace{
-
\frac{\partial}{\partial y}
\left(
\frac{1}{2}
\overline{u_i'u'_iv'}
\right)
}_{\text{$\mathcal{T}$: turbulent transport}}
\;\;
\underbrace{
-
\frac{\partial}
{\partial y}
\left(
\overline{v'p'}
\right)
}_{\text{$\mathcal{\Pi}$: pressure diffusion}}
\;\;
\underbrace{
+\frac{2}{Re_b}
\frac{\partial^2 e}
{\partial y^2}
}_{\text{$D$: viscous diffusion}}
\\[6pt]
&
\underbrace{
-
\frac{1}{Re_b}
\left(
\overline{
\frac{\partial u'_i}{\partial x_j}
\frac{\partial u'_i}{\partial x_j}
}
\right)
}_{\text{$\epsilon$: viscous dissipation}}
\;\;+ 
\underbrace{\overline{f'_iu'_i}}_{ \text{$\mathcal{F}$: forcing power input}}
\;\;+ 
\underbrace{\mathcal{R}}_{\text{residual}}.
\end{aligned}
\label{energy_budget_phy}
\end{equation}
Here, we take into account the power input $\mathcal{F}$ due to the model forcing, which is present only in the forced coarse DNS, and vanishes for the fine DNS and unforced coarse DNS.

\begin{figure*}[htbp]
\centering
\begin{subfigure}{0.48\linewidth}
    \caption{}
    \includegraphics[width=\linewidth]{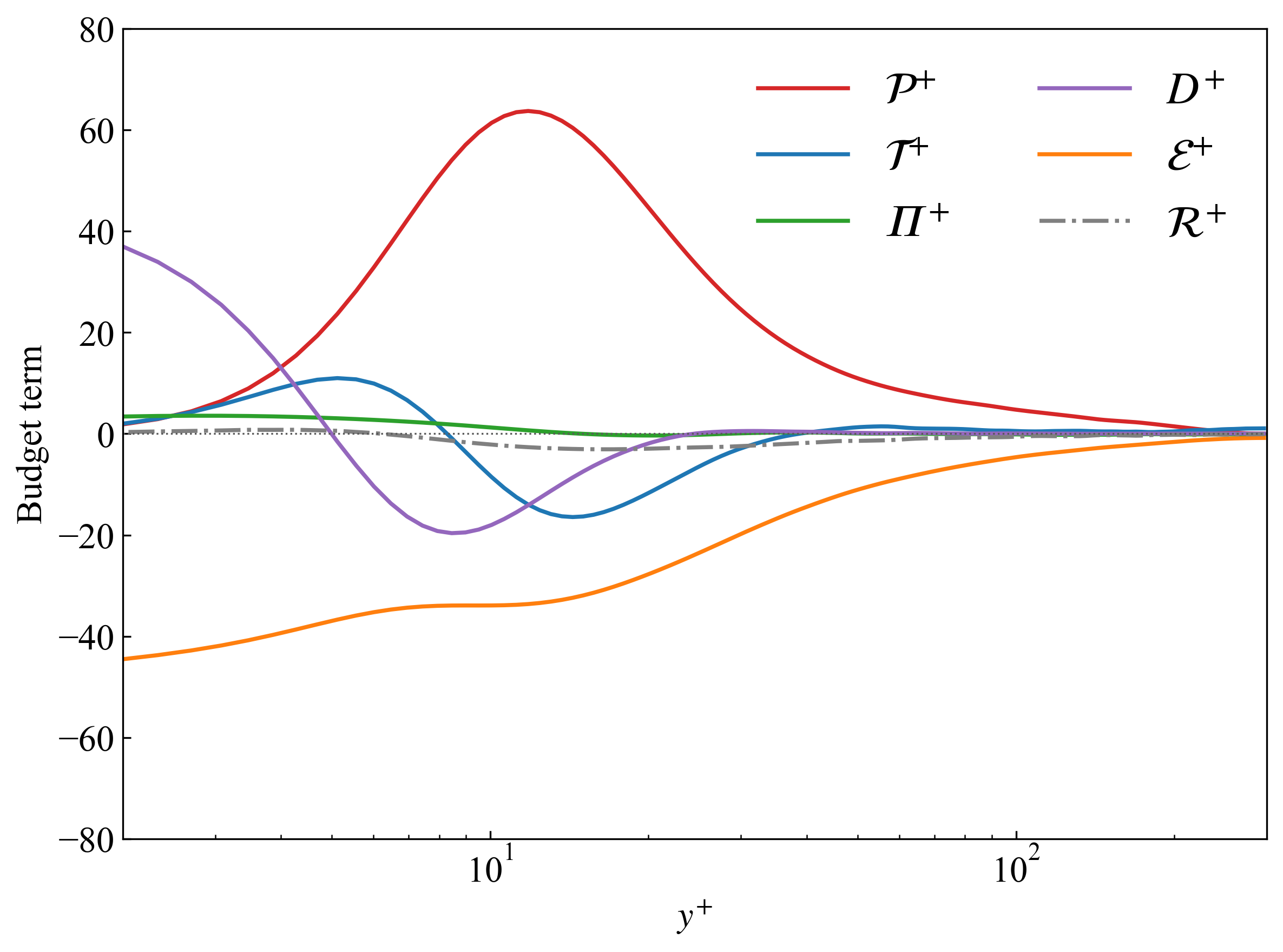}
    \centering
\end{subfigure}
\hfill
\begin{subfigure}{0.48\linewidth}
    \caption{}
    \includegraphics[width=\linewidth]{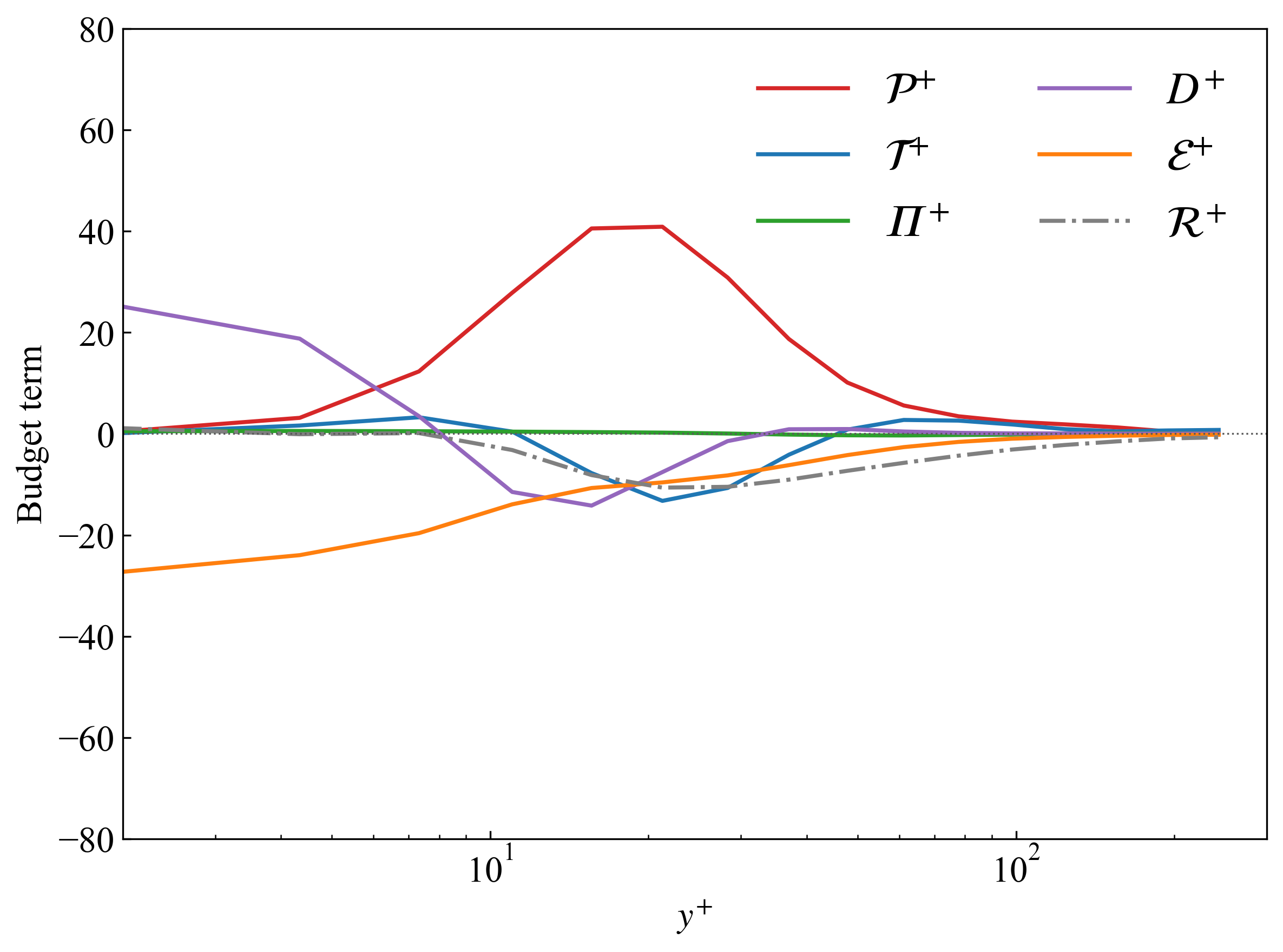}
    \centering
\end{subfigure}
\hfill
\begin{subfigure}{0.48\linewidth}
    \caption{}
    \includegraphics[width=\linewidth]{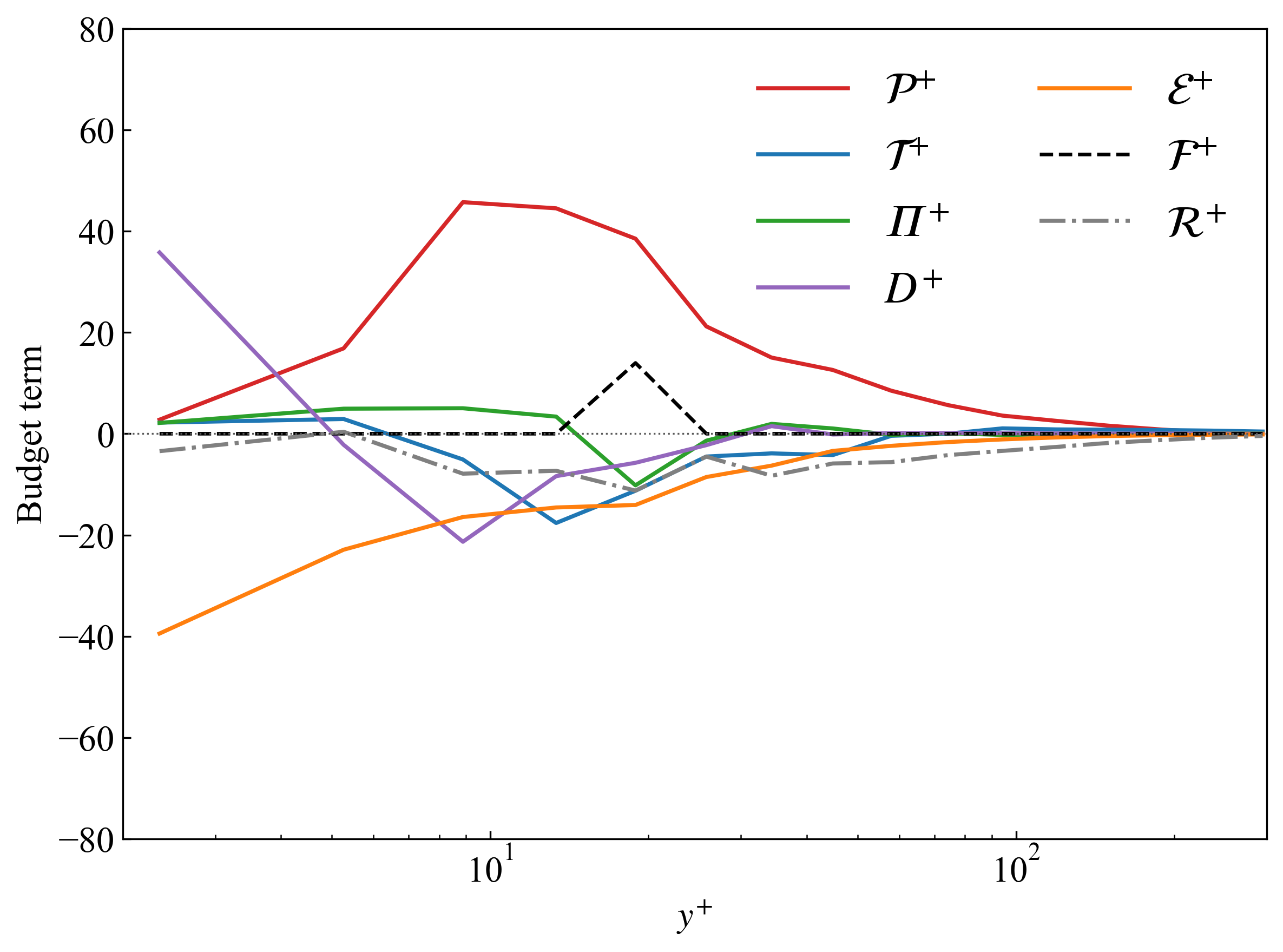}
    \centering
\end{subfigure}

\caption{Wall-normal distributions of the turbulent kinetic-energy budget terms at $Re_\tau=300$: (a) fine DNS, (b) coarse DNS, and (c) coarse DNS with the present forcing (Case Re300D300Y20).}
\label{fig12}
\end{figure*}

Figures~\ref{fig12} (a), (b) and (c) show the wall-normal distributions of the turbulent kinetic energy budget terms obtained from the fine DNS, coarse DNS, and coarse DNS with the present forcing, respectively. For the fine DNS shown in Fig.~\ref{fig12} (a), the production $\mathcal{P}^+$ is the dominant positive term, while the turbulent transport and viscous diffusion terms $\mathcal{T}^+, \mathcal{D}^+$ are negative around the peak location of $\mathcal{P}^+$ ($y^+ = 15$) and turn positive in the near-wall region and away from the wall, indicating the wall-normal redistribution of turbulent kinetic energy. Further away from the wall, the dissipation $\mathcal{\epsilon}^+$ almost balances $\mathcal{P}^+$. These general trends agree well with previous literature \citep{DomaradzkiLiuHartelKleiser1994, ChoHwangChoi2018}, and remain qualitatively unchanged even for the unforced and forced coarse DNSs shown in Fig.~\ref{fig12} (b) and (c), respectively.

A closer look at the profiles of the unforced coarse DNS shown in Fig.~\ref{fig12} (b), however, reveals that the production term is substantially suppressed especially in the near-wall region. Accordingly, the peak of $\mathcal{P}^+$ is shifted slightly away from the wall. $\mathcal{T}^+$, $D^+$ and $\epsilon$ also become weaker to balance $\mathcal{P}^+$, and the suppression of $\epsilon^+$ is most significant compared to the fine DNS, suggesting that the dissipation length-scale is not well resolved, and the spatial distribution of the velocity fluctuations becomes smoother with larger structural scales, as observed in the flow visualizations (Fig.~\ref{fig4} (c)).

In the forced coarse DNS shown in Fig.~\ref{fig12} (c), a local positive power input due to $\mathcal{F}$ at $y^+ = 20$ can be confirmed. The injected energy is transferred to the near-wall region through viscous, turbulent and pressure diffusion terms. Among them, the pressure diffusion, which makes negligible contributions in the fine and unforced coarse DNSs, is affected most by the forcing. It is interesting to note that the peak of the production located closer to the wall than the forcing location is well reproduced by applying the present forcing. This explains the better prediction of $u^+_{rms}$ as shown in Fig.~\ref{fig9} (b).

We also note that the maximum residual $\mathcal{R}^+$ relative to the sum of the absolute values of the other budget terms reaches around 15\%, which could be attributed primarily to numerical dissipation associated with the under-resolved calculation \citep{Komen2017}.
Nevertheless, despite the presence of such numerical dissipation inherent to grid coarsening, the fundamental mechanisms of energy injection and spatial redistribution described above remain evident without compromising physical consistency.

To investigate how the present forcing model affects the spatial distribution of the velocity fluctuations, we analyze the two-dimensional spectrum of a fluctuating quantity $\phi'$ at a specific $y$ plane by applying the two-dimensional Fourier transform in the streamwise and spanwise directions:

\begin{equation}
\tilde{\phi}(k_x,y,k_z;t)
= \frac{1}{L_x L_z}
\int_{0}^{L_z}
\int_{0}^{L_x}
\phi'(x,y,z;t)
\exp\left[-i(k_x x+k_z z)\right]
\, dx \, dz,
\label{Fourier_transform}
\end{equation}
where $k_x$ and $k_z$ are the corresponding wavenumbers in the streamwise and spanwise directions, and $L_x$ and $L_z$ denote the domain lengths in the $x$ and $z$ directions, respectively. 

\begin{figure*}[htbp]
\centering

\makebox[\linewidth]{(a)}
\vspace{0.3em}
\begin{minipage}{0.48\linewidth}
    \centering
    \includegraphics[width=\linewidth]{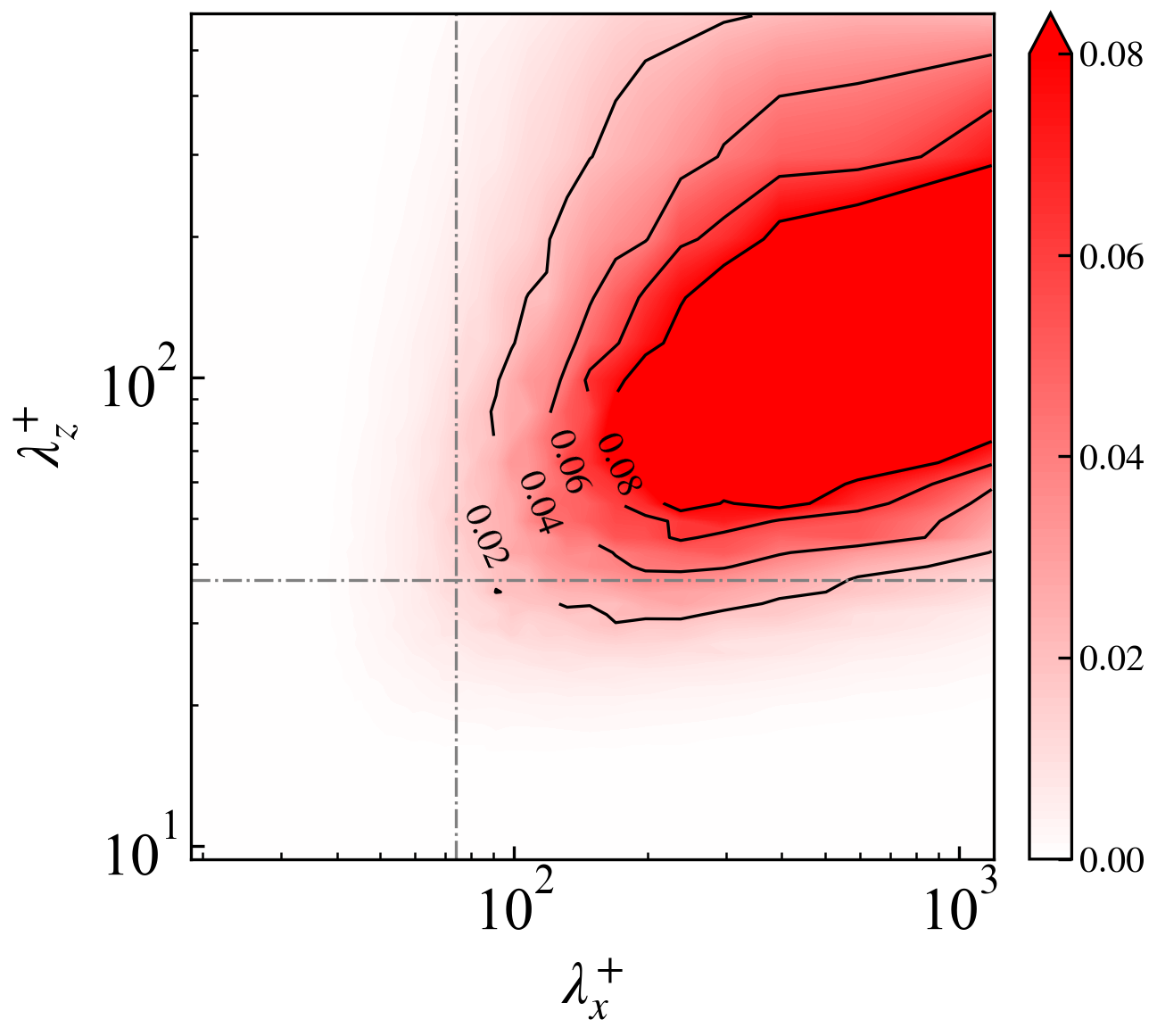}
\end{minipage}
\vspace{1.0em}

\vspace{0.3em}
\begin{minipage}{0.48\linewidth}
    \centering
    \makebox[\linewidth]{(b)}
    \includegraphics[width=\linewidth]{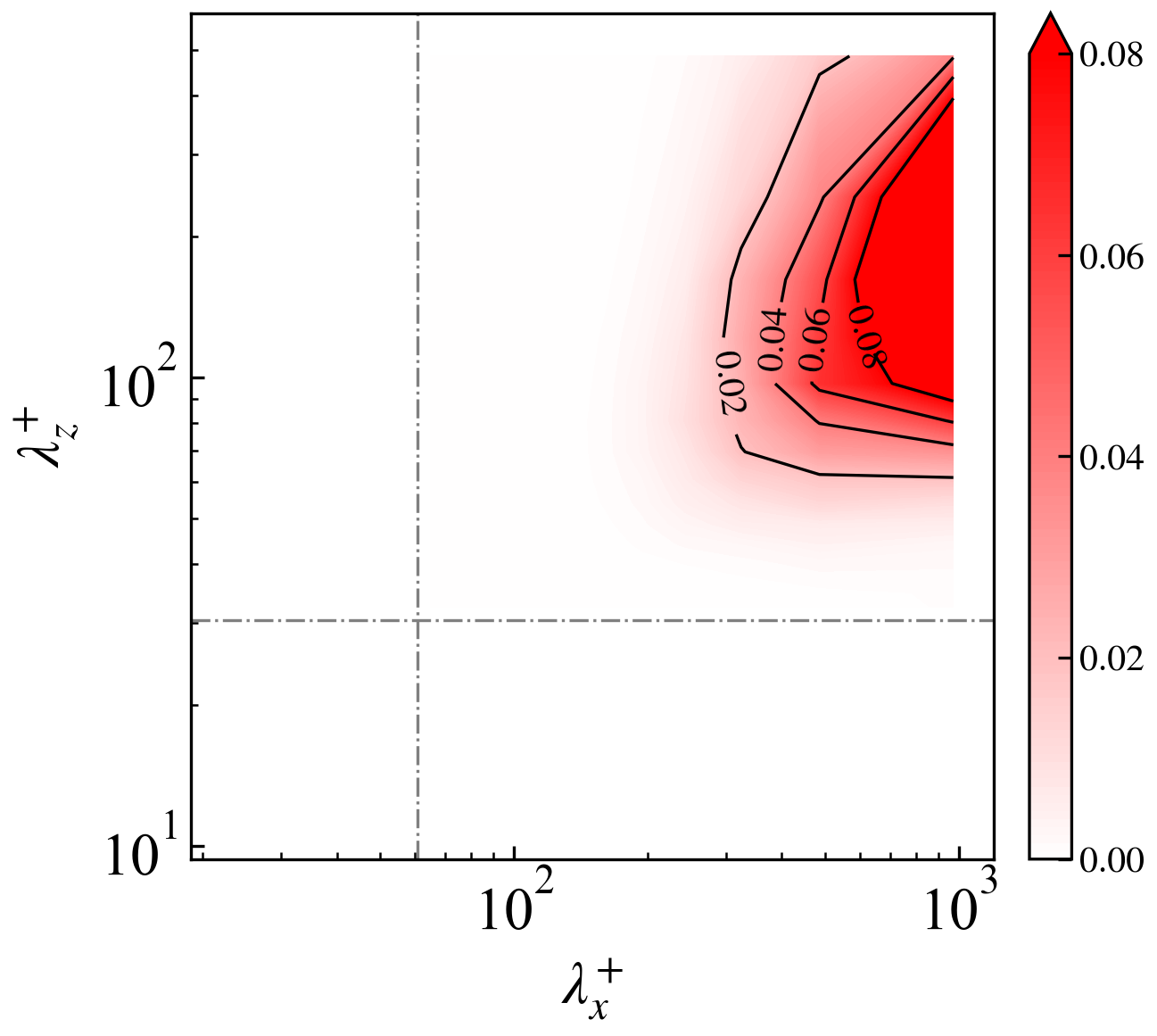}
\end{minipage}
\hfill
\begin{minipage}{0.48\linewidth}
    \centering
    \makebox[\linewidth]{(c)}
    \includegraphics[width=\linewidth]{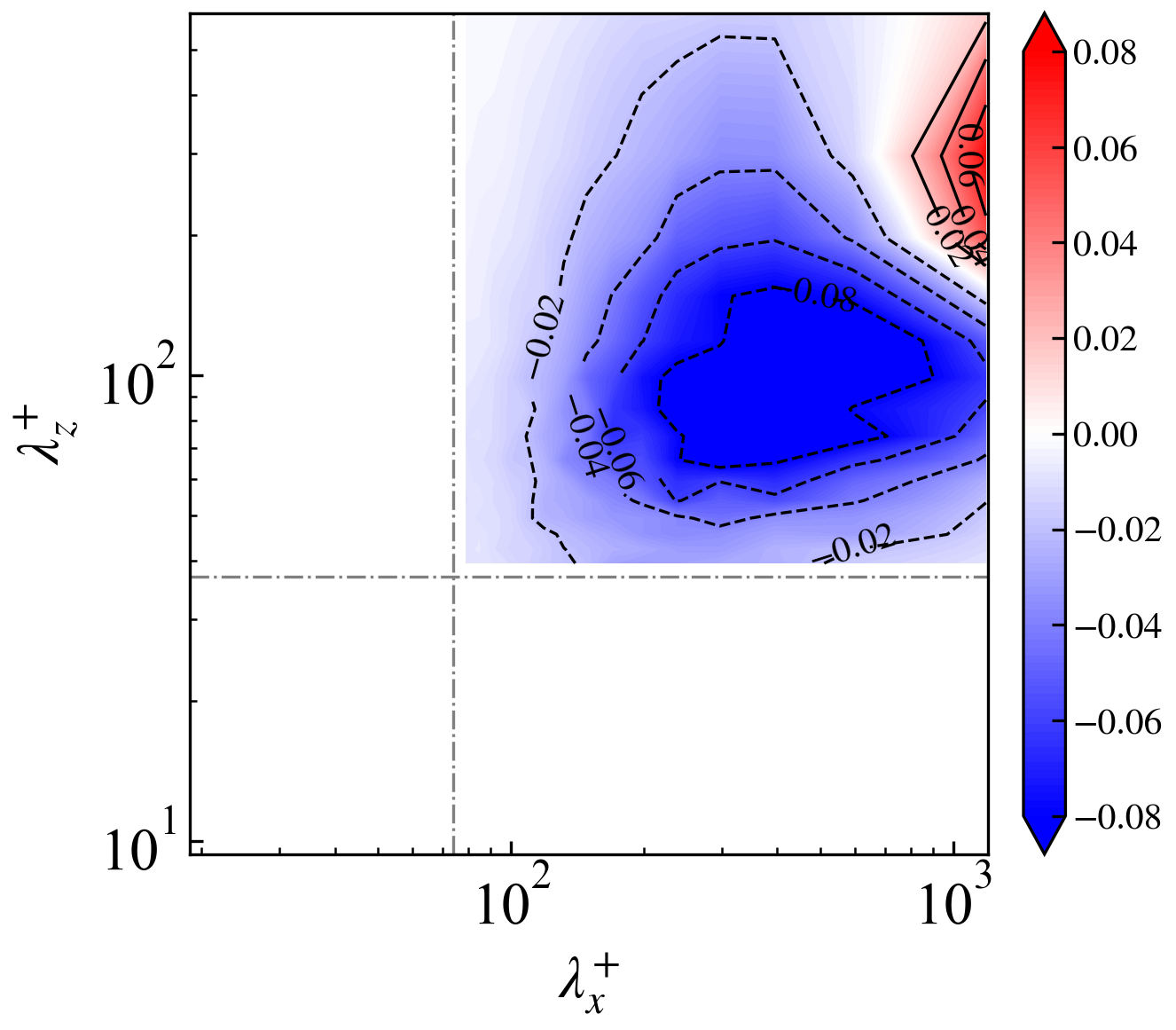}
\end{minipage}

\vspace{0.3em}
\begin{minipage}{0.48\linewidth}
    \centering
    \makebox[\linewidth]{(d)}
    \includegraphics[width=\linewidth]{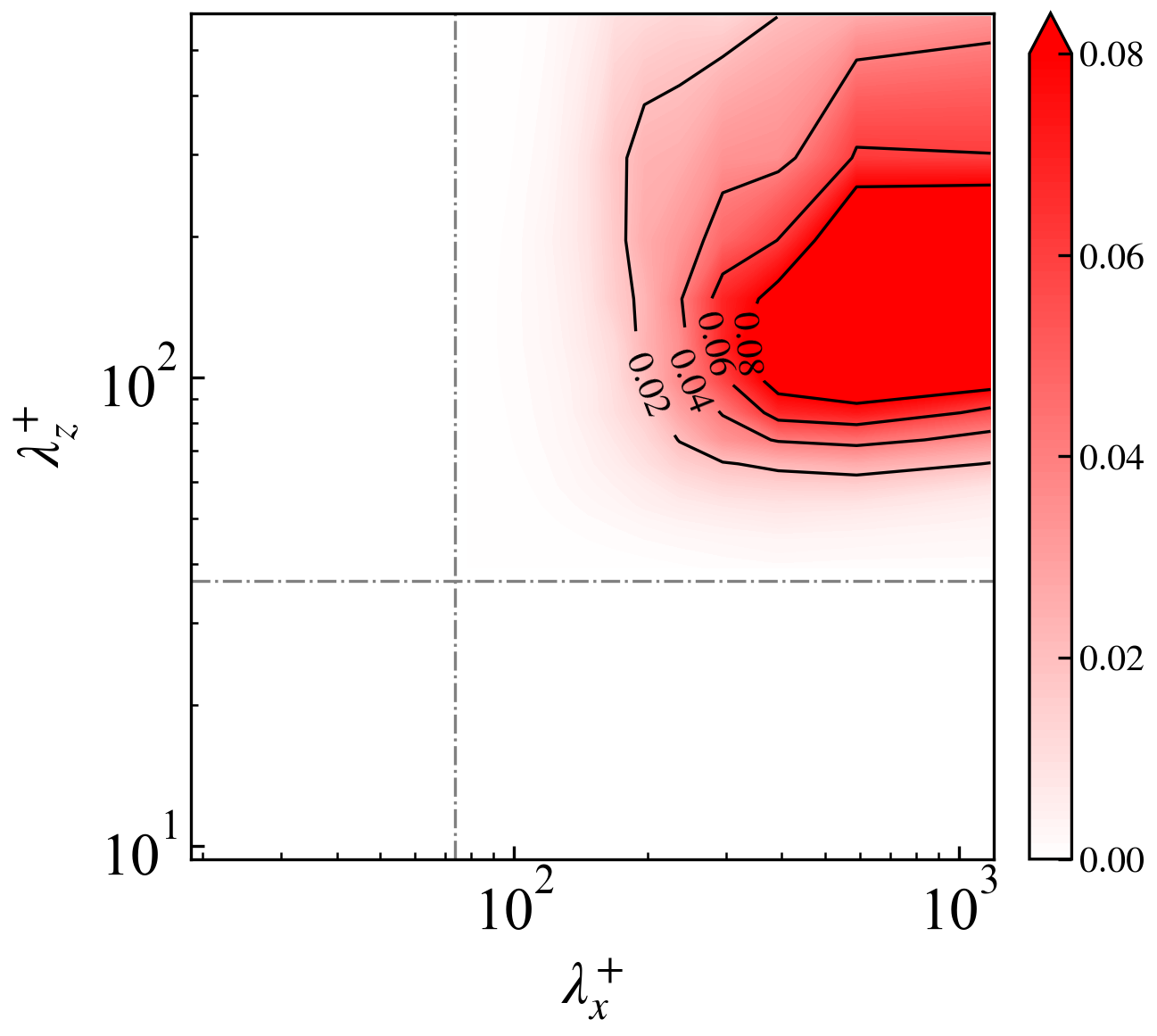}
\end{minipage}
\hfill
\begin{minipage}{0.48\linewidth}
    \centering
    \makebox[\linewidth]{(e)}
    \includegraphics[width=\linewidth]{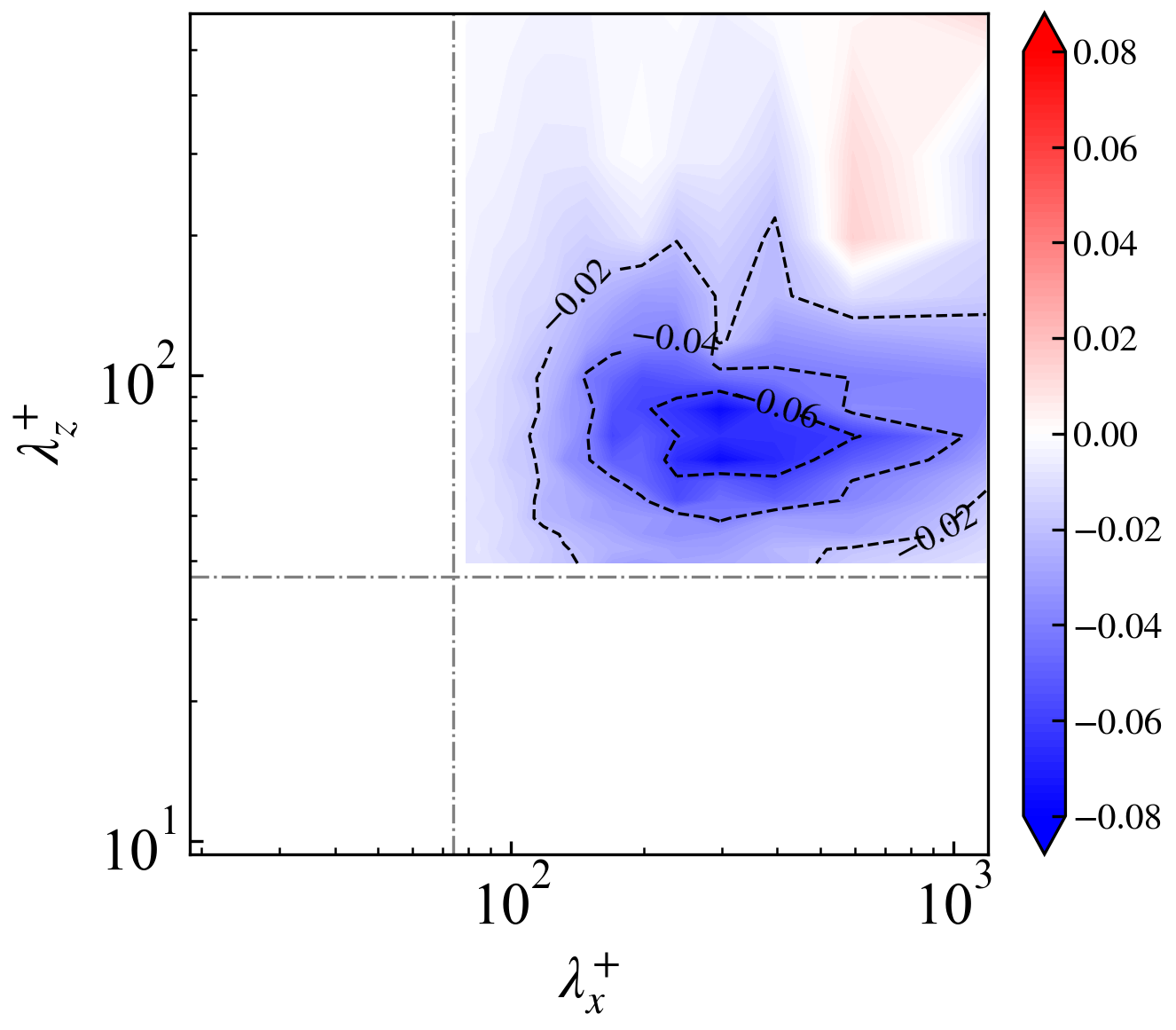}
\end{minipage}

\caption{Premultiplied spectra of the turbulent kinetic energy $\frac{2\pi}{\lambda_x^+} \frac{2\pi}{\lambda_z^+} \tilde{e}^{+}$ at the wall-parallel plane $y^+ = 20$ under $Re_\tau = 300$. Panels show (a) the fine DNS, (b) the coarse DNS, (c) the difference between the coarse DNS and the filtered fine DNS, (d) the coarse DNS with the present model from Case Re300D300Y20, and (e) the difference between the forced coarse DNS and the filtered fine DNS. The horizontal and vertical dashed-dotted lines indicate the cutoff wavelength. The wavelength in wall units is calculated as $\lambda_x^+ = 2\pi Re_\tau/k_x$ and $\lambda_z^+ = 2\pi Re_\tau/k_z$.}
\label{fig11}

\end{figure*}

The premultiplied spectra of the turbulent kinetic energy for the fine DNS, the unforced coarse DNS, and the coarse DNS with the present forcing model (Case Re300D300Y20) are shown in Figs.~\ref{fig11}(a), (b), and (d), respectively. In addition, the differences in the spectra between the filtered fine DNS and the unforced coarse DNS, as well as between the filtered fine DNS and the forced coarse DNS are presented in Figs.~\ref{fig11}(c) and (e), respectively. In these figures, the vertical and horizontal dash-dotted lines correspond to the grid cutoff wavelengths, i.e., the smallest wavelengths resolved by the present coarse grid in the streamwise and spanwise directions, respectively.

Comparison between Figs.~\ref{fig11}(a) and (b) reveals that grid coarsening causes an overall shift of the spectrum toward longer wavelengths. Consequently, as shown in Fig.~\ref{fig11}(c), the energy around $\lambda_z^+ \approx 100$ is significantly underestimated in the unforced coarse DNS due to the insufficient grid resolution.
On the other hand, the spectrum obtained from the coarse DNS with the present forcing model, shown in Fig.~\ref{fig11}(d), is significantly recovered, and consequently the difference in the spectrum relative to the fine DNS is remarkably reduced, as shown in Fig.~\ref{fig11}(e).

\begin{figure*}[htbp]
\centering

\vspace{0.3em}
\begin{minipage}{0.48\linewidth}
    \centering
    \makebox[\linewidth]{(a)}
    \includegraphics[width=\linewidth]{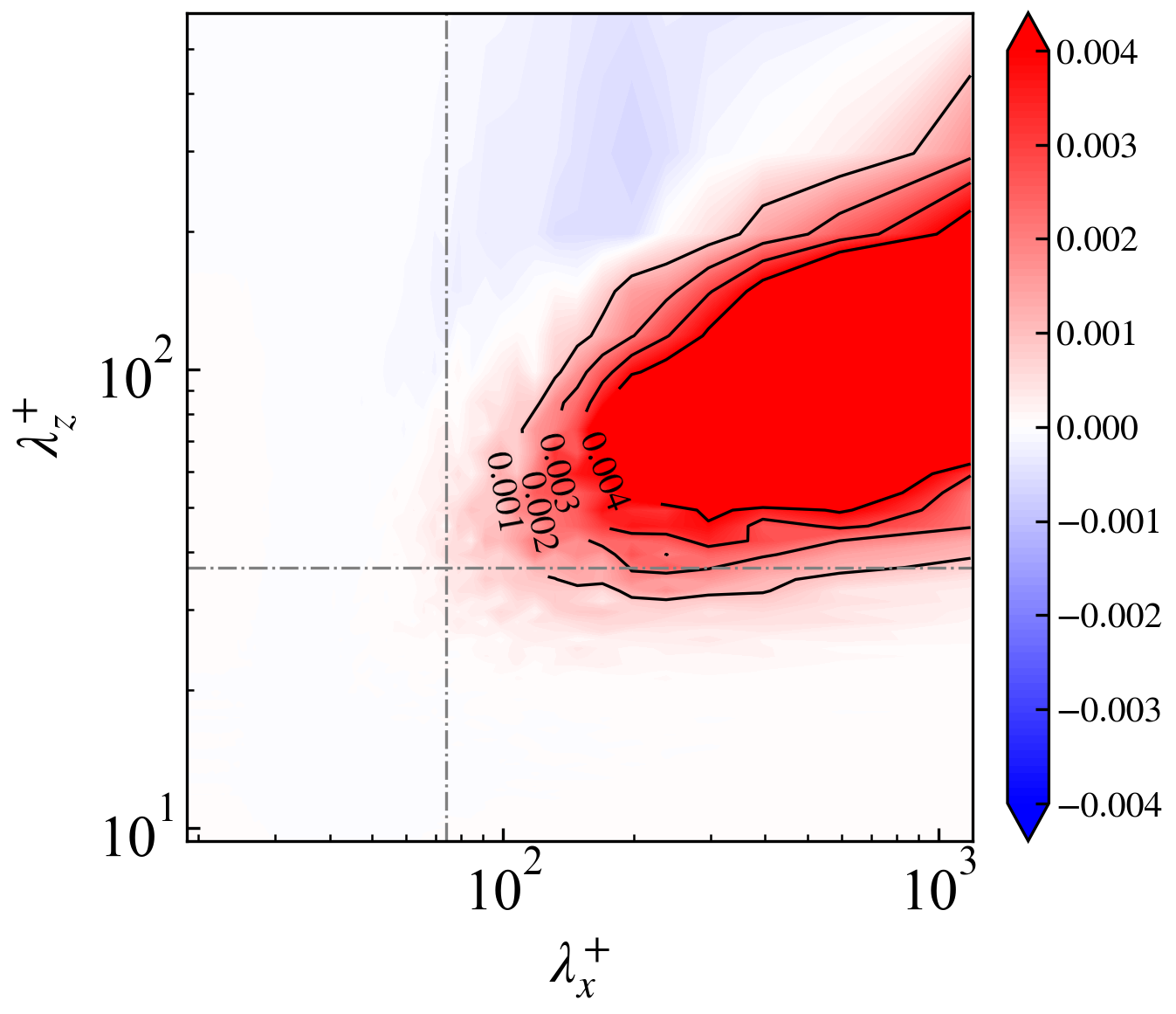}
\end{minipage}
\hfill
\begin{minipage}{0.48\linewidth}
    \centering
    \makebox[\linewidth]{(b)}
    \includegraphics[width=\linewidth]{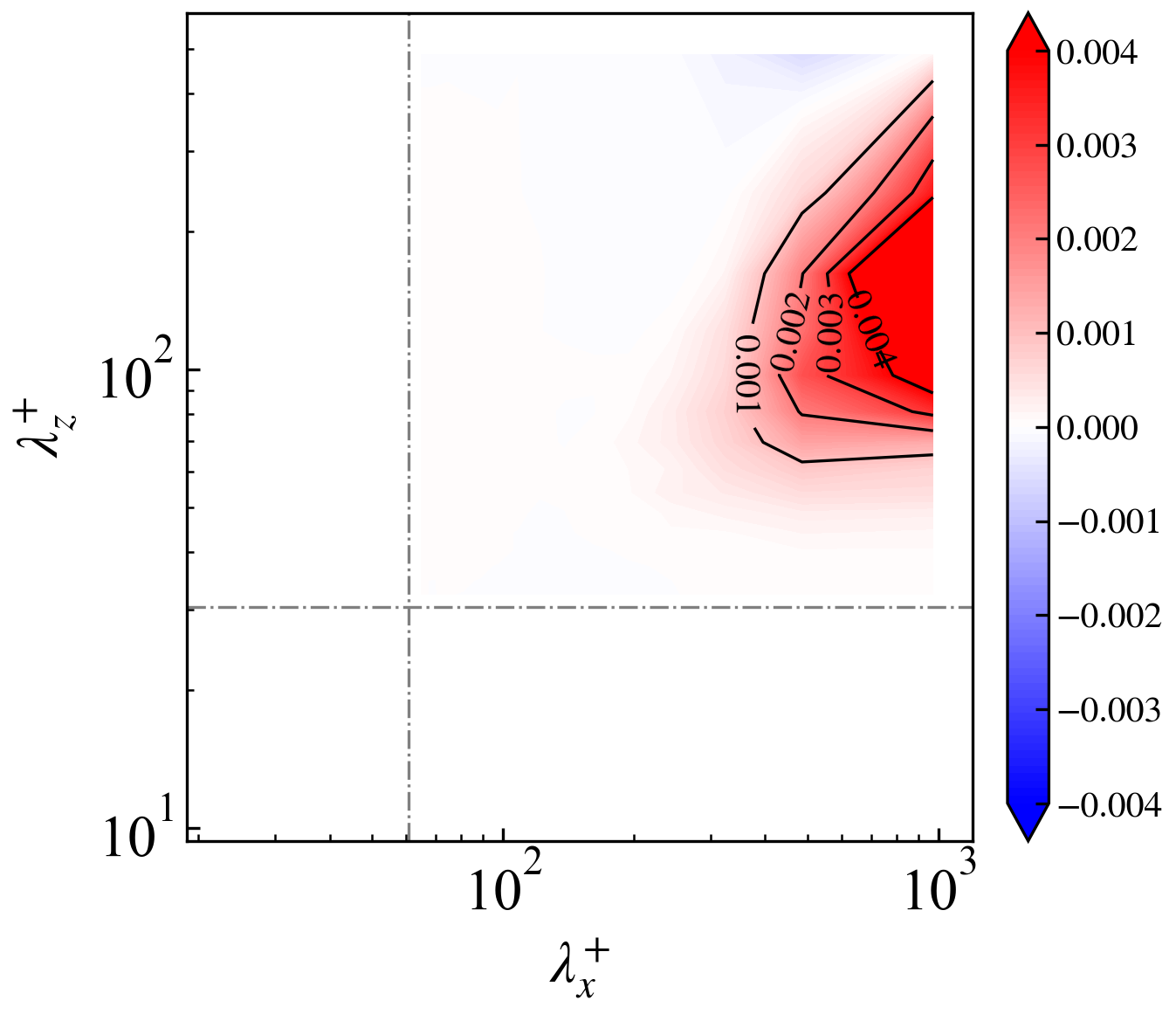}
\end{minipage}

\vspace{0.3em}
\begin{minipage}{0.48\linewidth}
    \centering
    \makebox[\linewidth]{(c)}
    \includegraphics[width=\linewidth]{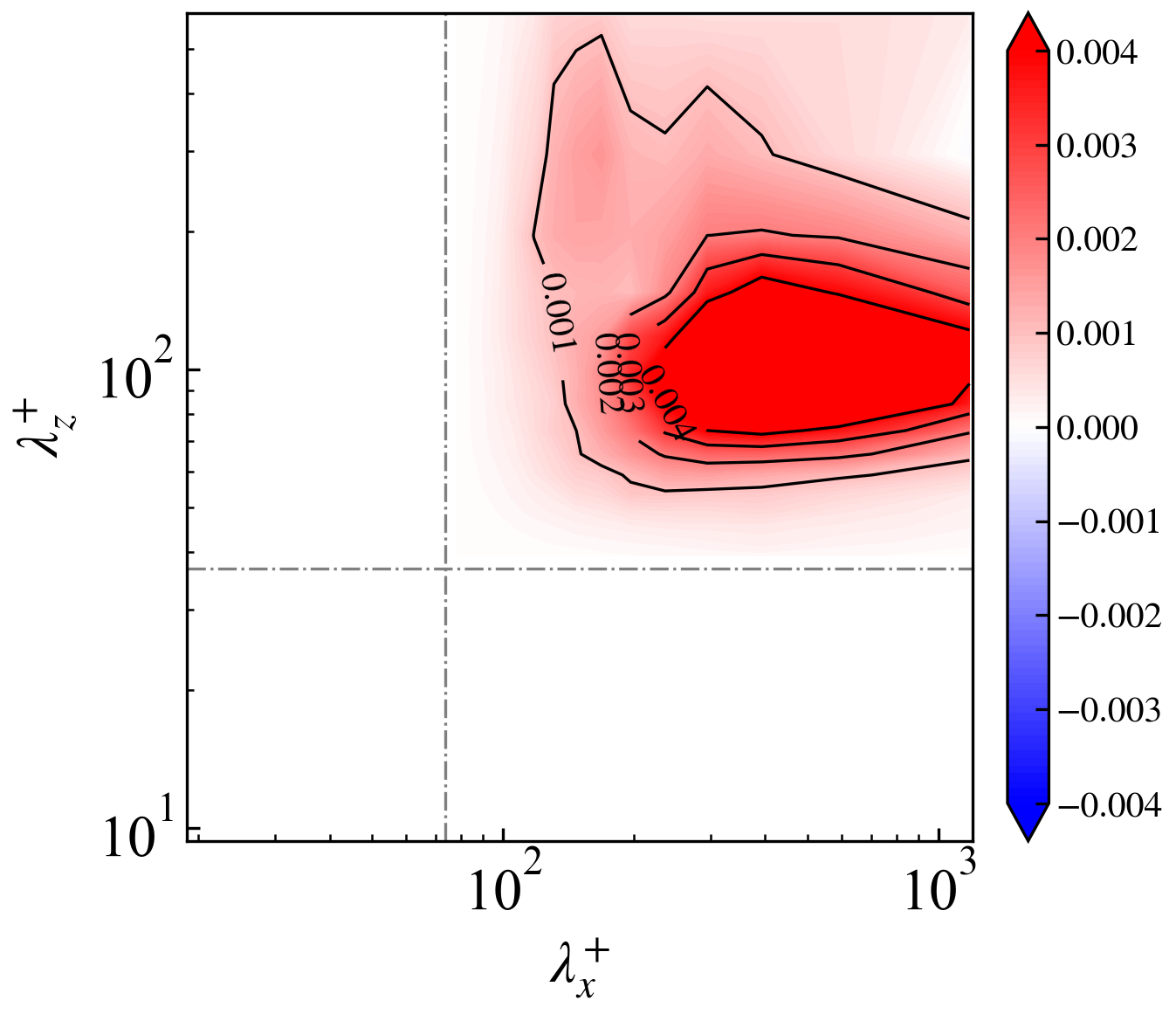}
\end{minipage}
\hfill
\begin{minipage}{0.48\linewidth}
    \centering
    \makebox[\linewidth]{(d)}
    \includegraphics[width=\linewidth]{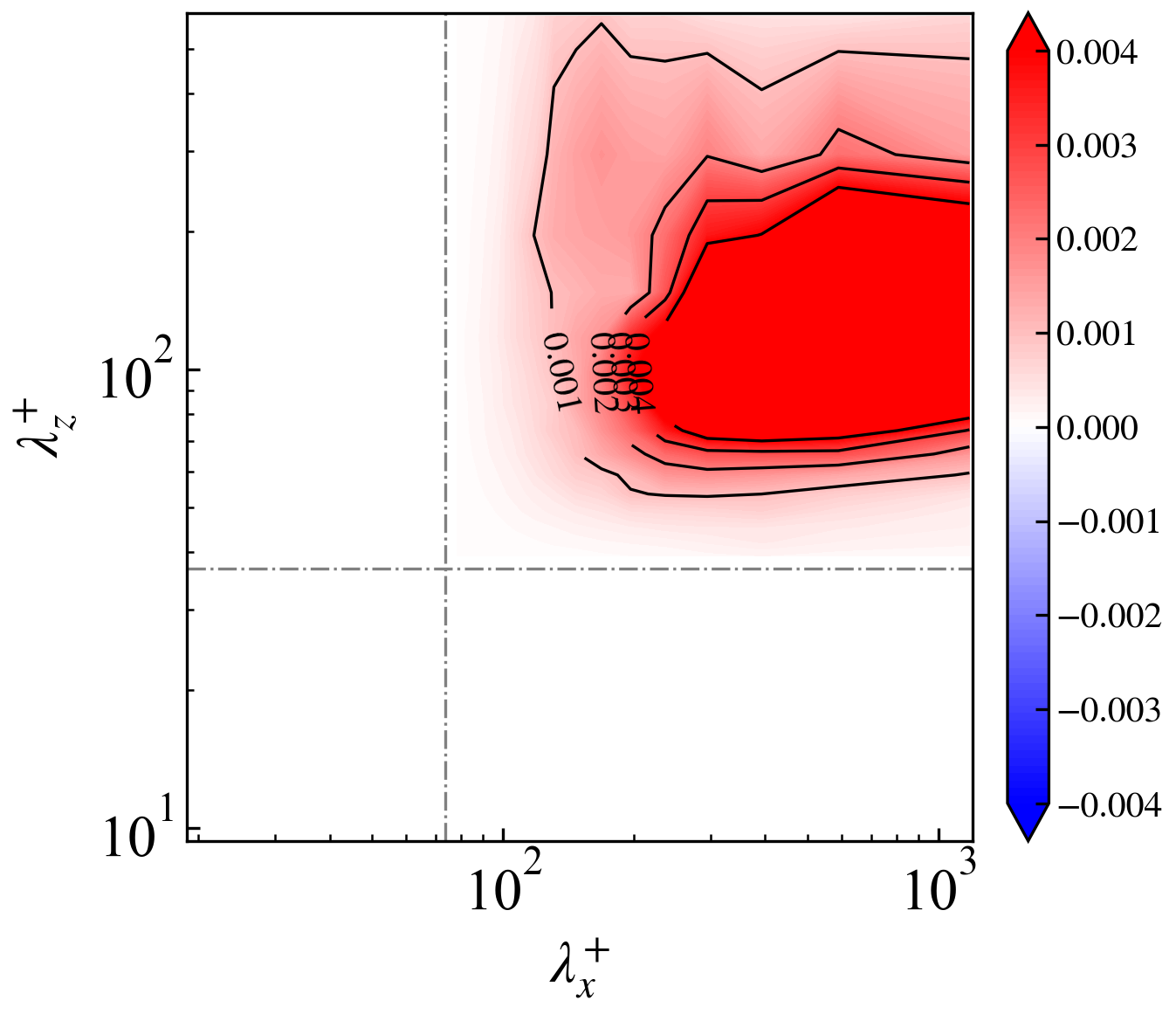}
\end{minipage}

\caption{Premultiplied spectra of the energy budget terms at $y^+=20$ and $Re_\tau=300$: (a) production $\tilde{\mathcal{P}^{+}}^{F}$ in the fine DNS, (b) production $\tilde{\mathcal{P}^{+}}^{C}$ in the coarse DNS, (c) forcing $\tilde{\mathcal{F}^{+}}^{CF}$ and (d) combined production and forcing $\tilde{\mathcal{P}^{+}}^{CF}+\tilde{\mathcal{F}^{+}}^{CF}$ in the coarse DNS with the present forcing (Case Re300D300Y20), where the superscripts $F$, $C$, and $CF$ represent the fine DNS, the coarse DNS without forcing, and the coarse DNS with the present forcing. All spectra are premultiplied by $(2\pi/\lambda_x^+)(2\pi/\lambda_z^+)$.}
\label{fig13}
\end{figure*}

To further analyze the mechanisms of the present forcing model, we consider the production and the forcing power input at each wavenumber, which are given by the following formulas:
\begin{eqnarray}
\tilde{\mathcal{P}} &=& - \Re\left(\tilde{u}^c \tilde{v}\right)
\left(
\frac{\partial \overline{u}}{\partial y}
\right) \\
\tilde{\mathcal{F}} &=& \Re\left(\tilde{f_i}^c \tilde{u_i}\right),
\end{eqnarray}
where $\Re\left(\cdot\right)$ denotes the real part, and the superscript of $c$ represents the complex conjugate.
Figures~\ref{fig13}(a) and (b) show the spectral distributions of the production terms, $\tilde{\mathcal{P}}^F$ and $\tilde{\mathcal{P}}^C$, for the fine and unforced coarse DNSs, respectively. 
Figures~\ref{fig13}(c) and (d) present the forcing power input $\tilde{\mathcal{F}}^{CF}$ and the combined energy supply, $\tilde{\mathcal{F}}^{CF} + \tilde{\mathcal{P}}^{CF}$, for the forced coarse DNS, respectively. Here, the superscripts $F$, $C$, and $CF$ denote the fine DNS, the coarse DNS without forcing, and the coarse DNS with the present forcing.
As observed in Fig.~\ref{fig13}(b), the production in the unforced coarse DNS is considerably weaker than that in the fine DNS, and its spectral distribution is shifted toward longer wavelengths in both the streamwise and spanwise directions. Notably, as confirmed in Fig.~\ref{fig13}(c), the present forcing selectively injects energy around $\lambda^+_z \approx 100$, corresponding to the location of the prominent production peak in the fine DNS.
By compensating for the deficit in turbulent kinetic energy production inherent to coarse-grid simulations with the external power input $\tilde{\mathcal{F}}^{CF}$, the present model successfully reproduces the production distribution of the fine DNS as shown in Fig.~\ref{fig13}(d). In the present forcing model, the energy injection at a proper length-scale sustains the near-wall turbulence even on coarse grids, leading to improved predictions of the mean velocity profile and thereby the resulting skin friction.

\section{Inner-layer forcing model based on local information}\label{sec:local_plane}

\subsection{Effects of the size of the discrimination region}\label{subsec::discrimination_size}
\begin{figure*}[htbp]
  \centerline{\includegraphics[width=5in]{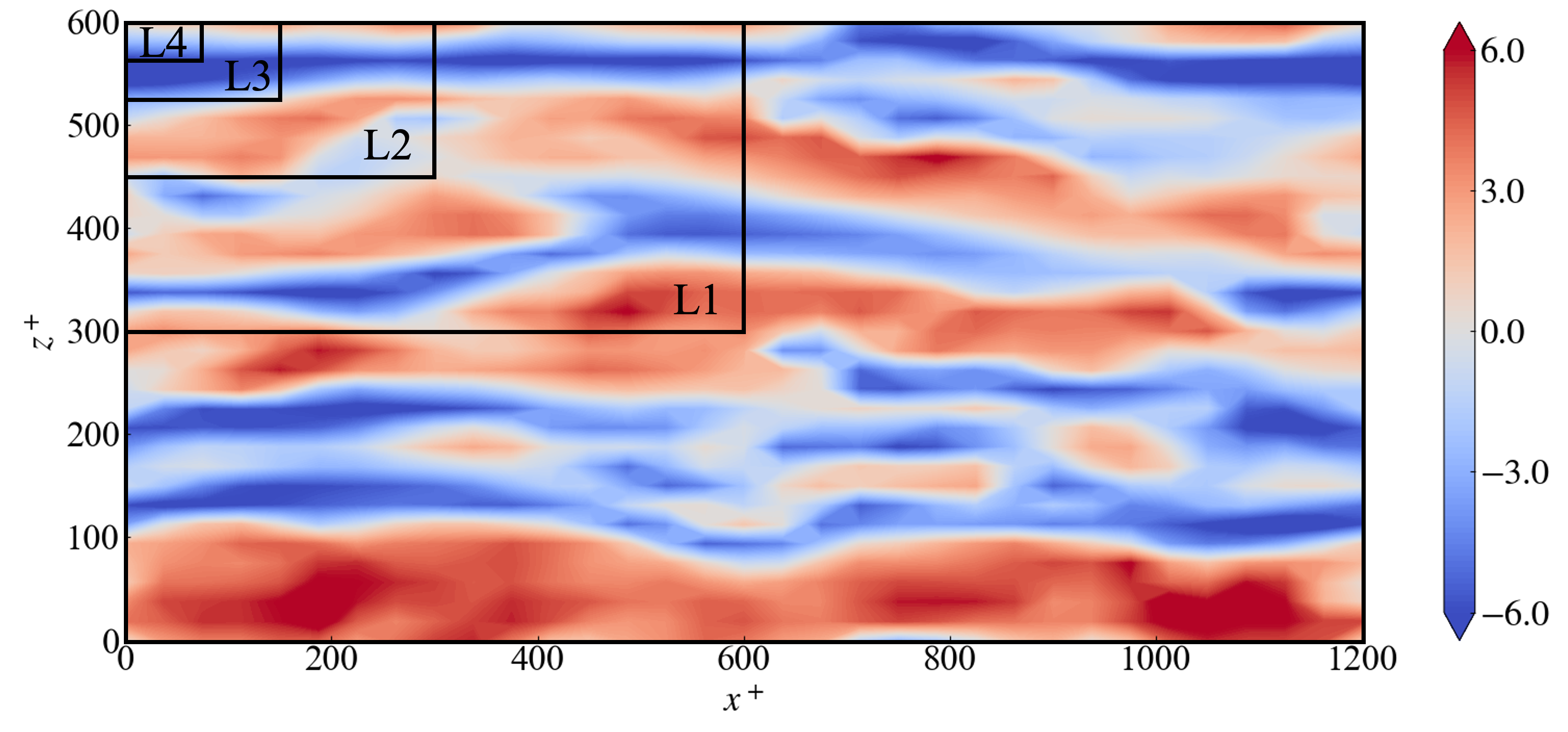}}%
  \caption{Schematic of the local discrimination region in an entire wall-parallel plane. The contour plots the instantaneous streamwise velocity fluctuations on the wall-parallel plane $y^+ = 20$ under $Re_\tau = 150$ obtained by the fine DNS.}
\label{fig14}
\end{figure*}

So far, the velocity fluctuations over the entire wall-parallel plane have been utilized as the input for the discriminator. However, this full-plane approach requires a large network architecture for high-resolution and large-scale computations. Furthermore, especially in parallel computations, reconstruction of the velocity field in a large domain incurs substantial inter-node communication, leading to a significant decrease in parallel efficiency. From a more fundamental viewpoint, it is also of interest to identify the minimal domain size required to discriminate between the fine and coarse DNSs. 
These considerations motivate the development of the present forcing model that relies on local information only. To this end, the wall-parallel plane is divided into several subdomains, and the local velocity field in each subdomain is fed to the discriminator so as to determine the body forcing. Since the dominant near-wall turbulent structures typically have spatial extensions of around $\lambda_x^+ \approx 300$ and $\lambda^+_z \approx 100$ in the streamwise and spanwise directions \citep{JimenezMoin1991, JimenezPinelli1999, Jimenez2013}, the local information of the velocity field within a subdomain of a certain size may be sufficient to capture the essential features needed to distinguish between fine and coarse DNS results.
As shown in Fig.~\ref{fig14}, we first consider cases at a low friction Reynolds number of $Re_\tau = 150$ and systematically reduce the size of the discrimination region from the full domain of $l_x^+ \times l_z^+ = 1200 \times 600$ to smaller local domains of $l_x^+ \times l_z^+ = 600 \times 300, 300 \times 150, 150 \times 75$ and $75 \times 37.5$ denoted by L1, L2, L3, and L4, respectively. Here, the smallest discrimination region (L4) contains only two grid points in both the streamwise and spanwise directions on the coarse grid. Table~\ref{tab3} summarizes the case setup for the DNS with the present inner-layer forcing model for different sizes of the discrimination region. Note that the wall-parallel location is fixed at $y^+ = 20$, which was found to achieve the highest prediction performance as reported in \S\ref{subsec::forcing_location}.

As shown in Table~\ref{tab3}, the classification accuracy of the discriminator for the validation dataset, as defined in \S\ref{subsec::training}, gradually decreases as the discrimination region is reduced. However, almost perfect accuracy (exceeding 99\%) is still maintained even with a domain size as small as $l_x^+ \times l_z^+ = 300 \times 150$ (L2). This is consistent with the characteristic size of near-wall turbulence structures mentioned above. In contrast, even smaller discrimination regions, namely, L3 ($l_x^+ \times l_z^+ = 150 \times 75$) and L4 ($75 \times 37.5$), lack sufficient spatial extent to capture the characteristic streak structures, making their discrimination difficult.
The trained discriminator with different sizes of the discrimination region is integrated into the coarse DNS so as to determine the inner-layer forcing. The resulting wall friction (the friction Reynolds number) is summarized in the last column of Table~\ref{tab3}. Consistent with the classification accuracy, Cases Re150D150L1 and Re150D150L2 predict the wall friction well and their performance is almost identical to that of the full-plane discriminator (Case Re150D150). Meanwhile, further reduction of the discrimination region deteriorates the prediction accuracy, resulting in wall friction approaching that of the unforced coarse DNS.

\begin{figure*}[htbp]
\centering
\begin{subfigure}{0.48\linewidth}
    \caption{}
    \includegraphics[width=\linewidth]{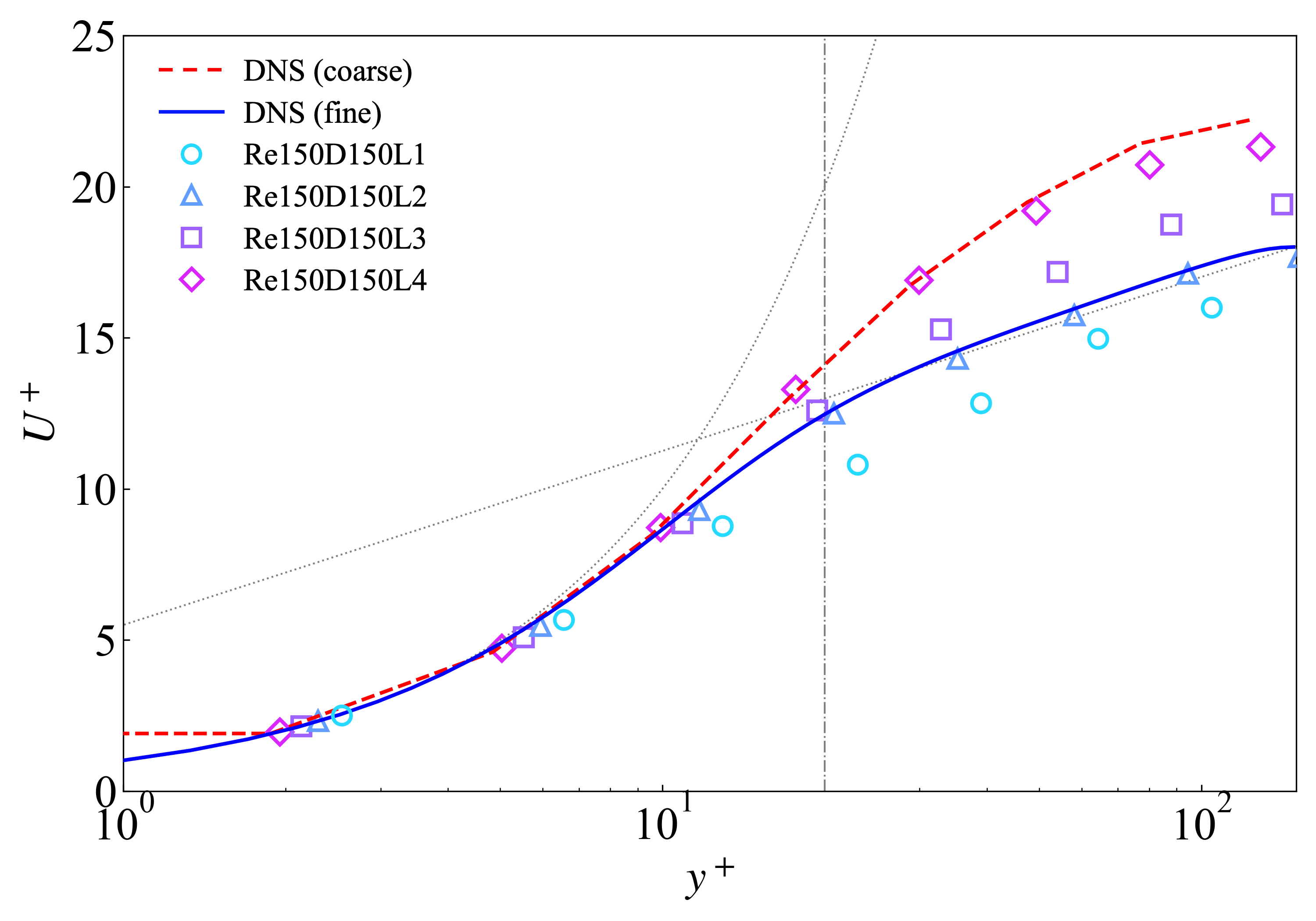}
    \centering
\end{subfigure}
\hfill
\begin{subfigure}{0.48\linewidth}
    \caption{}
    \includegraphics[width=\linewidth]{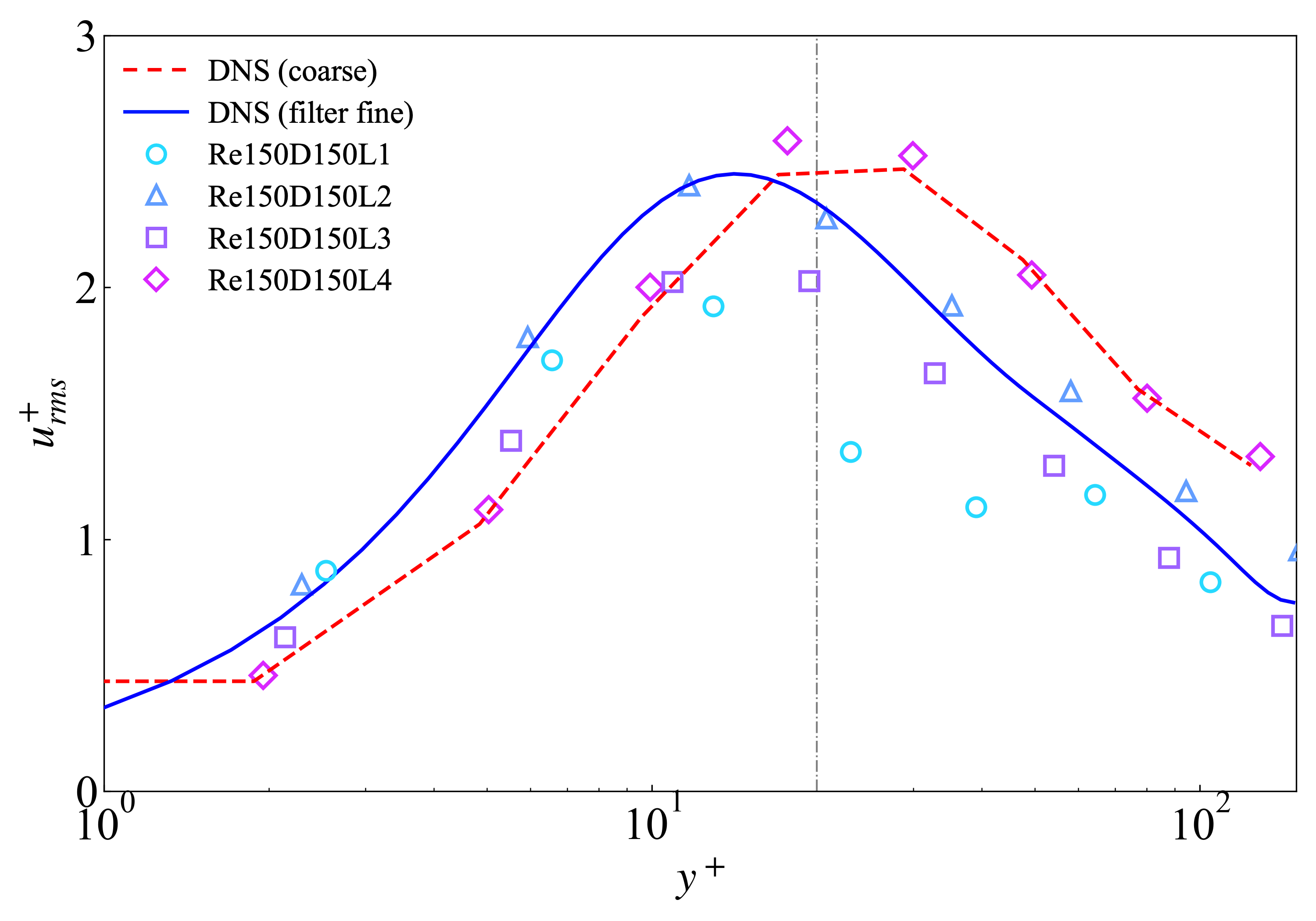}
    \centering
\end{subfigure}

\caption{Prediction results of the present model with different sizes of the discrimination region at $Re_\tau = 150$ for (a) mean velocity and (b) streamwise velocity fluctuation profiles for Cases Re150D150L1, Re150D150L2, Re150D150L3, and Re150D150L4. The vertical dashed-dotted line indicates the forcing location, i.e., $y^+_m = 20$.}
\label{fig15}
\end{figure*}

Figure~\ref{fig15} shows the prediction results of the mean velocity and streamwise velocity fluctuation profiles at $Re_\tau = 150$ obtained by the coarse DNS with the present forcing model trained with the different sizes of the discrimination region L1-L4. Consistent with the wall-friction prediction, the mean velocity and streamwise velocity fluctuation profiles for Cases Re150D150L1 and Re150D150L2 show good agreement with the fine DNS, whereas those for L3 and L4 exhibit significant deviations.

The above results indicate that a discrimination region of approximately $\lambda_x^+ \times \lambda_z^+ \approx 300 \times 150$ is sufficient to successfully distinguish between the fine and coarse DNS states, thereby allowing the applied body forcing to significantly improve the prediction of wall friction and turbulence statistics. Furthermore, the spectral analysis in \S\ref{subsec::spectra_analysis} revealed that the present model selectively injects energy into turbulent fluctuations with a spanwise wavelength of $\lambda_z^+ \approx 100$. This suggests that the spatial extent of the discrimination region must be comparable to or larger than this characteristic scale.

\begin{table}
\centering

\rotatebox{90}{%
\begin{minipage}{0.93\textheight}
\centering

\caption{Case setup and \textit{a posteriori} results for DNSs with the present inner-layer forcing model for different sizes of the discrimination region.}
\label{tab3}

\begin{adjustbox}{max width=\linewidth}
\begin{tabular}{lcccccccc}

\multirow{2}{*}{\textbf{Case}}
& \multicolumn{4}{c}{\textbf{Training condition}}
& \multicolumn{4}{c}{\textbf{\textit{A posteriori} test}} \\

& \makecell[l]{\boldmath$Re_\tau$\\\textbf{(training)}}
& \makecell[l]{\textbf{Size of the}\\\textbf{discrimination}\\\textbf{region }$\boldsymbol{l_x^+ \times l_z^+}$}
& \makecell[l]{\textbf{Number of grid points}\\\textbf{within the discrimination}\\\textbf{region }$\boldsymbol{n_x \times n_z}$}
& \makecell[l]{\textbf{Accuracy for}\\\textbf{validation dataset}}
& \makecell[l]{\boldmath$Re_\tau$\\\textbf{(target)}}
& \makecell[l]{\boldmath$Re_\tau$\\\textbf{(fine)}}
& \makecell[l]{\boldmath$Re_\tau$\\\textbf{(coarse)}}
& \makecell[l]{\boldmath$Re_\tau$\\\textbf{(coarse with}\\\textbf{the present model)}} \\

Re150D150Y20& 150 & $1200 \times 600$& $32 \times 32$ & 100\%   & 150 & 152.1 & 126.1 & 163.9 \\
Re150D150L1 & 150 & $600 \times 300$ & $16 \times 16$ & 100\%   & 150 & 152.1 & 126.1 & 165.8 \\
Re150D150L2 & 150 & $300 \times 150$ & $8 \times 8$   & 99.61\% & 150 & 152.1 & 126.1 & 153.5 \\
Re150D150L3 & 150 & $150 \times 75$  & $4 \times 4$   & 87.31\% & 150 & 152.1 & 126.1 & 129.2 \\
Re150D150L4 & 150 & $75 \times 37.5$ & $2 \times 2$   & 73.20\% & 150 & 152.1 & 126.1 & 126.7 \\

\end{tabular}
\end{adjustbox}

\vspace{2em}

\caption{Case setup and \textit{a posteriori} results for DNSs with the present inner-layer forcing model for a local discrimination region based on transfer learning.}
\label{tab4}

\begin{adjustbox}{max width=\linewidth}
\begin{tabular}{lccccccc}

\multirow{2}{*}{\textbf{Case}}
& \multicolumn{3}{c}{\textbf{Training condition}}
& \multicolumn{4}{c}{\textbf{\textit{A posteriori} test}} \\

& \makecell[l]{\boldmath$Re_\tau$\\\textbf{(training)}}
& \makecell[l]{\textbf{Size of the discrimination}\\\textbf{region }$\boldsymbol{l_x^+ \times l_z^+}$}
& \makecell[l]{\textbf{Number of grid points}\\\textbf{within the discrimination}\\\textbf{region }$\boldsymbol{n_x \times n_z}$}
& \makecell[l]{\boldmath$Re_\tau$\\\textbf{(target)}}
& \makecell[l]{\boldmath$Re_\tau$\\\textbf{(fine)}}
& \makecell[l]{\boldmath$Re_\tau$\\\textbf{(coarse)}}
& \makecell[l]{\boldmath$Re_\tau$\\\textbf{(coarse with}\\\textbf{the present model)}} \\

Re300D150Y20 & 150 & $1200 \times 600$& $32 \times 32$ & 300  & 296.2 & 243.0 & 273.4 \\
Re300D150L1  & 150 & $600 \times 300$ & $16 \times 16$ & 300  & 296.2 & 243.0 & 304.0 \\
Re300D150L2  & 150 & $300 \times 150$ & $8 \times 8$   & 300  & 296.2 & 243.0 & 294.5 \\
Re642D150Y20 & 150 & $1200 \times 600$& $32 \times 32$ & 642  & 627.7 & 535.3 & 579.6 \\
Re642D150L1  & 150 & $600 \times 300$ & $16 \times 16$ & 642  & 627.7 & 535.3 & 632.8 \\
Re642D150L2  & 150 & $300 \times 150$ & $8 \times 8$   & 642  & 627.7 & 535.3 & 616.5 \\
Re1000D150Y20& 150 & $1200 \times 600$& $32 \times 32$ & 1000 & 935.0 & 797.6 & 837.6 \\
Re1000D150L1 & 150 & $600 \times 300$ & $16 \times 16$ & 1000 & 935.0 & 797.6 & 917.6 \\
Re1000D150L2 & 150 & $300 \times 150$ & $8 \times 8$   & 1000 & 935.0 & 797.6 & 906.9 \\

\end{tabular}
\end{adjustbox}

\end{minipage}%
}

\end{table}

\subsection{Transfer learning with local discrimination region}
Finally, using the local discriminator trained at a low friction Reynolds number of $Re_\tau = 150$, we investigate its transferability for \textit{a posteriori} tests at higher Reynolds numbers. 
Here, we adopt the local discrimination regions of L1 and L2, since they were found to maintain high predictive performance even with these limited discrimination regions as shown in \S\ref{subsec::discrimination_size}. The case setup and the predicted values of $Re_\tau$ are summarized in Table~\ref{tab4}. It is evident that the present model based on the local discriminator achieves predictions comparable to those obtained by the full-plane discriminator, although a slight deterioration of the predictive performance is confirmed with the smaller discrimination region of L2.

\begin{figure*}[htbp]
  \centering

  \begin{subfigure}{\linewidth}
    \centering
    \caption{}
    \includegraphics[width=0.85\linewidth]{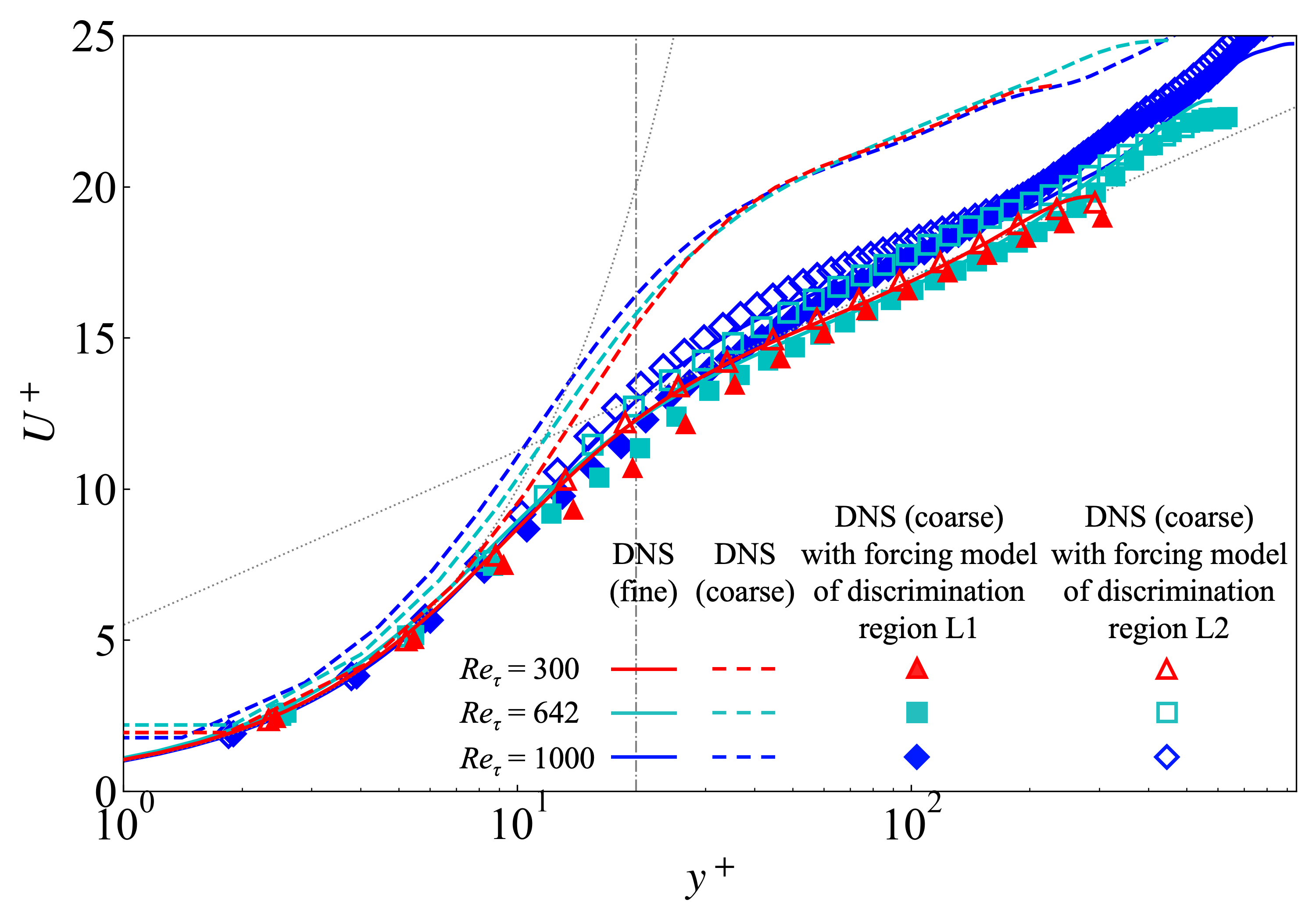}
  \end{subfigure}\par\medskip

  \begin{subfigure}{\linewidth}
    \centering
    \caption{}
    \includegraphics[width=0.85\linewidth]{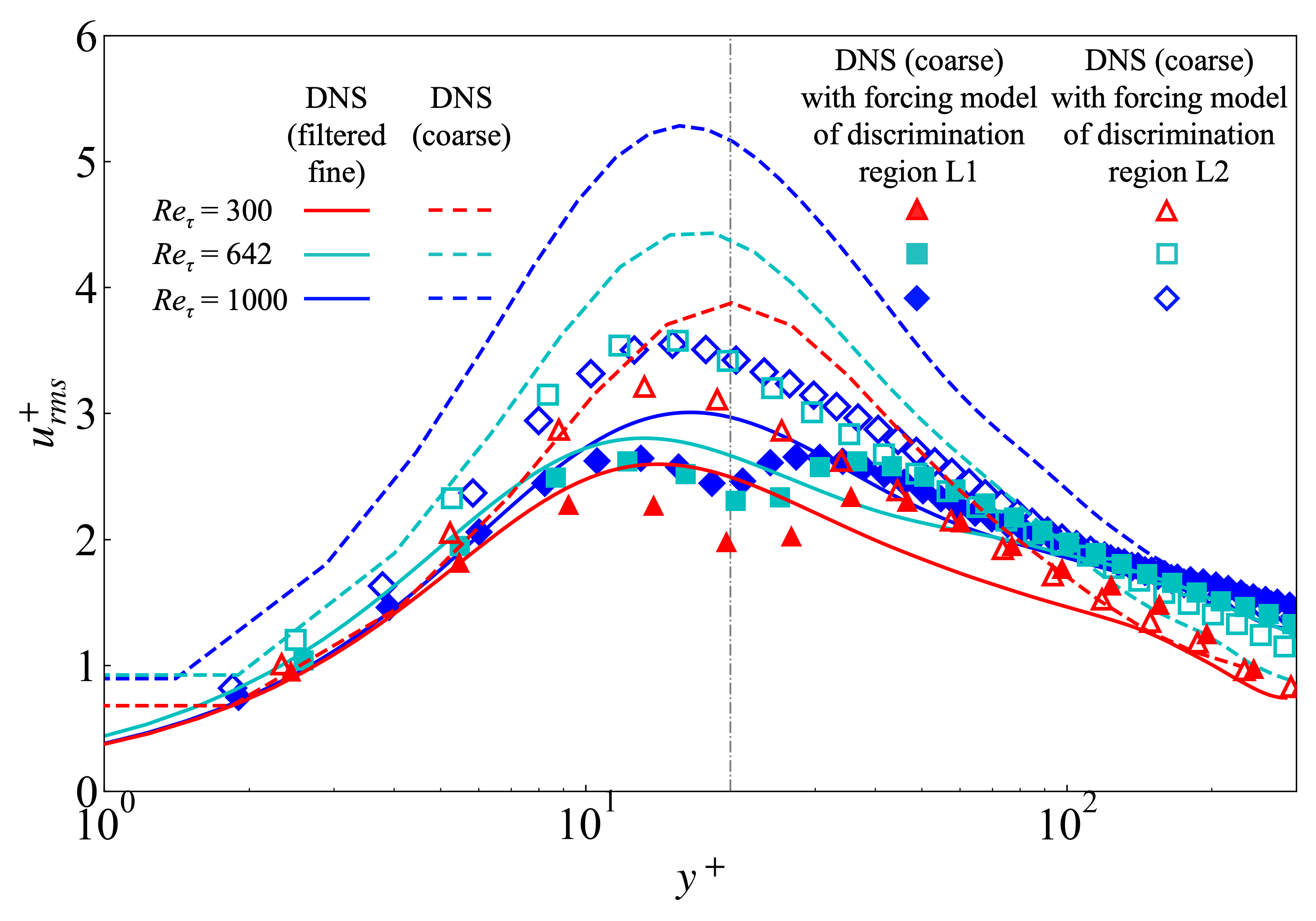}
  \end{subfigure}\par\medskip

  \caption{Prediction results of the present model based on transfer learning with the size of the discrimination region of $l_x^+ \times l_z^+ = 600 \times 300$ and $300 \times 150$ at different Reynolds numbers for (a) mean velocity and (b) streamwise velocity fluctuation profiles. The vertical dashed-dotted line indicates the forcing location, i.e., $y^+_m = 20$.}
  \label{fig16}
\end{figure*}

Figure~\ref{fig16} shows the profiles of the mean velocity and streamwise velocity fluctuation predicted by the present transfer learning, along with their comparison with the fine DNS data.
Overall, the predicted profiles agree well with those from the fine DNS, even with limited discrimination regions and the use of transfer learning. In particular, the significant overestimation of the peak value of $u^+_{rms}$ is successfully corrected with the present model.

Among the models based on two local discriminators, L2, which employs a smaller discrimination region, exhibits a slight degradation in predictive performance. Specifically, the overestimation of $u^+_{rms}$ tends to be more pronounced compared to that of L1, which adopts a larger local discrimination region. This is also consistent with the higher accuracy of L1 observed in the prediction of wall skin friction as shown in Table~\ref{tab4}.

The predicted $C_f$ from the coarse DNS with the present forcing model trained in local discrimination regions is also plotted in Fig.~\ref{fig10} (see squares for standard learning and diamonds for transfer learning). A significant improvement in prediction accuracy is confirmed when the local discrimination region is adopted: the average relative errors compared to the fine DNS results across different Reynolds numbers are 6.14\% and 3.55\% for standard learning and transfer learning, respectively. These values are substantially lower than the 29.53\% error observed in the coarse DNS without the model.

\section{Conclusion}\label{sec:conclusion}
High-fidelity simulations of wall-bounded turbulent flow remain challenging because resolving near-wall structures requires high computational cost. Most existing models are based on the assumption of equilibrium flow, which constrains their universality. Although ML techniques have been introduced to establish more universal models, high predictive accuracy in \textit{a priori} tests does not always guarantee similar performance in \textit{a posteriori} tests. In this study, we propose a modeling strategy for reproducing near-wall turbulence without sacrificing accuracy.

For this purpose, we first develop a deep neural network, namely, a discriminator, to distinguish instantaneous fluctuating velocity fields at a wall-parallel plane obtained by DNSs on fine and coarse grids. The developed discriminator accurately distinguishes the fine and coarse DNS results even for unseen flow fields. Then, in \textit{a posteriori} tests, the trained discriminator is utilized to correct the instantaneous flow fields obtained from the coarse DNS. Specifically, backward propagation is adopted to propagate the output of the discriminator to the input flow field, and the input is iteratively updated until it is indistinguishable from a fine DNS result. The updated flow field is used as the target, and an additional body forcing, namely an inner-layer forcing, is determined by the difference between the target and predicted flow fields from the coarse DNS. The forcing is imposed at each time step in the coarse DNS so that the resultant flow field approaches the target flow field.

The discriminator-based inner-layer forcing model is applied to fully developed channel flows under the bulk Reynolds number ranging from 4600 to 40000 (corresponding to $Re_\tau = 150-1000$). Even though the body force is applied to a single wall-parallel plane near each wall at a fixed distance from the wall and modifies only a normalized fluctuating velocity field, it markedly improves the prediction accuracy in the coarse DNSs. More specifically, the forcing location at $y^+_m = 20$ is found to be optimal. With this forcing location, the mean relative error in the predicted $C_f$, compared to the fine DNS, is reduced from 29.53\% for the unforced coarse DNS to 7.19\% with the forcing model when averaged over cases with different Reynolds numbers and discrimination-region sizes. The predicted mean velocity and velocity fluctuation profiles also exhibit excellent agreement with the fine DNS results.

We also confirmed that the inner-layer forcing model works at higher Reynolds numbers, although the prediction performance slightly degrades with increasing $Re_\tau$. This degradation may be attributed to the scale separation between inner and outer structures at high $Re_\tau$ and to the limitation of the single-plane forcing approach. Importantly, a discriminator trained at a low $Re_\tau$ is applicable to higher $Re_\tau$ and achieves good predictions via transfer learning. This indicates that the discriminator does not necessarily have to be trained under the same flow condition, suggesting the potential to significantly reduce the computational cost required for generating the training dataset.

We further explored the possibility of developing a local model in which the inner-layer forcing is determined based solely on local flow information. The local discrimination region of $l_x^+ \times l_z^+ = 300 \times 150$ still yields accurate predictions, while further reduction in the region size degrades the prediction accuracy. This suggests that the discrimination region should cover at least one characteristic near-wall coherent structure. This is also consistent with the fact that the model injects energy into velocity fluctuations at the length scale of near-wall streaks ($\lambda_z^+ \approx 100$).

The proposed inner-layer forcing model has several unique features and advantages over existing approaches. First, it applies forcing only to the fluctuating flow field at a single wall-parallel plane. This local modification then propagates throughout the entire computational domain and corrects the mean velocity profile and other velocity statistics. Most existing models aim to predict subgrid-scale stresses that appear in the filtered Navier-Stokes equations. In contrast, the present approach generates a well-resolved flow from an under-resolved one and uses it as a target velocity field. The artificial body force is then imposed so that the under-resolved flow field in the coarse DNS approaches the well-resolved one in the fine DNS. Since the target flow field is explicitly given in the present model, it has a significant advantage of high numerical stability in \textit{a posteriori} tests compared with existing approaches \citep{MaejimaKawai2025}. The fact that forcing on a single wall-parallel plane in the inner layer is sufficient to improve the prediction accuracy throughout the entire domain is not only promising for practical applications, but also provides fundamental insights into the physics of energy transfer in wall-bounded turbulence.

While this study focuses on forcing on a single wall-parallel plane, further developments could include multiplane forcing and even volumetric forcing. These extensions would be particularly interesting and promising in more complex flow fields, such as high-$Re_\tau$ flows where the scale separation becomes more significant. Extending and validating the model for spatially developing turbulent boundary layers, both without and with a pressure gradient, would also be important for practical applications. These extensions are left for future work.

\begin{bmhead}[Funding]
This work was supported by MEXT as "Program for Promoting Researches on the Supercomputer Fugaku" (Drastic acceleration of the industrial applications of HPC through AI and research and development of new computational methods for the next era; Grant Number JPMXP1020230321) and used computational resources of the supercomputer Fugaku provided by the RIKEN Center for Computational Science (Project IDs: hp230210, hp240221, hp250234). We also gratefully acknowledge the financial support by JSPS KAKENHI Grant Number JP26K21736. 
\end{bmhead}

\begin{bmhead}[Declaration of interests]
The authors report no conflict of interest.
\end{bmhead}

\begin{bmhead}[Author ORCIDs]
M. Liu, \url{https://orcid.org/0000-0001-6794-5023};
Y. Hasegawa, \url{https://orcid.org/0000-0002-1878-972X}
\end{bmhead}

\begin{appen}

\section{Influence of domain size under $Re_b = 24000$}\label{appA}
To investigate the influence of the size of the computational domain on the simulation results of turbulent channel flows, we increase the domain size for the channel flow under $Re_b = 24000$ and summarize the computational details in Table~\ref{tabA1}. Here, only the domain sizes in the streamwise and spanwise directions are increased, while the grid spacing is kept constant, and the other numerical setups remain the same as those described in \S\ref{subsec::DNS_settings}. The predicted profiles of mean velocity and RMS velocity fluctuations are plotted in Fig.~\ref{figA1}.

When the domain size is increased, the predicted wall shear stress exhibits better agreement with the reference value \citep{IwamotoSuzukiKasagi2002}. Also, the predicted mean velocity and RMS velocity fluctuation profiles are in good agreement with the database. This confirms that the slight discrepancy between the present fine DNS results and the reference value is attributed to the reduced computational domain.

\begin{table}
\centering
\begingroup

\caption{Computational setups and corresponding predictions at $Re_b=24000$ for the original and enlarged domains. Reference values are taken from \citet{IwamotoSuzukiKasagi2002}.}
\label{tabA1}

\setlength{\tabcolsep}{3pt}
\begin{adjustbox}{max width=\textwidth}
\begin{tabular}{lcccccc}
\boldmath{$Re_b$}
& \multicolumn{3}{c}{\textbf{24000}}
& \multicolumn{3}{c}{\textbf{24000}} \\

$L_x \times L_y \times L_z$
& \multicolumn{3}{c}{$1.87 \times 2 \times 0.93$}
& \multicolumn{3}{c}{$2.81 \times 2 \times 1.40$} \\
\midrule

& Coarse
& Fine
& \makecell{Coarse with\\the present\\model}
& Coarse
& Fine
& \makecell{Coarse with\\the present\\model} \\
\midrule

$N_x \times N_y \times N_z$
& $32 \times 65 \times 32$
& $128 \times 513 \times 128$
& $32 \times 65 \times 32$
& $48 \times 65 \times 48$
& $192 \times 513 \times 192$
& $48 \times 65 \times 48$ \\

$\Updelta x^+$
& 37.5 & 9.375 & 37.5
& 37.5 & 9.375 & 37.5 \\

$\Updelta y^+$
& 2.26--56.73 & 0.31--7.77 & 2.26--56.73
& 2.26--56.73 & 0.31--7.77 & 2.26--56.73 \\

$\Updelta z^+$
& 18.75 & 4.68 & 18.75
& 18.75 & 4.68 & 18.75 \\
\midrule

Reference $Re_\tau$
& \multicolumn{6}{c}{642} \\

Predicted $Re_\tau$
& 535.3
& 627.7
& 633.8
& 536.1
& 640.8
& 635.6 \\

Reference $C_f$
& \multicolumn{6}{c}{0.005598} \\

Predicted $C_f$
& 0.003897
& 0.005351
& 0.005479
& 0.003913
& 0.005579
& 0.005488 \\
\bottomrule
\end{tabular}
\end{adjustbox}
\endgroup
\end{table}

\begin{figure*}[htbp]
\centering
\begin{subfigure}{0.48\linewidth}
    \caption{}
    \includegraphics[width=\linewidth]{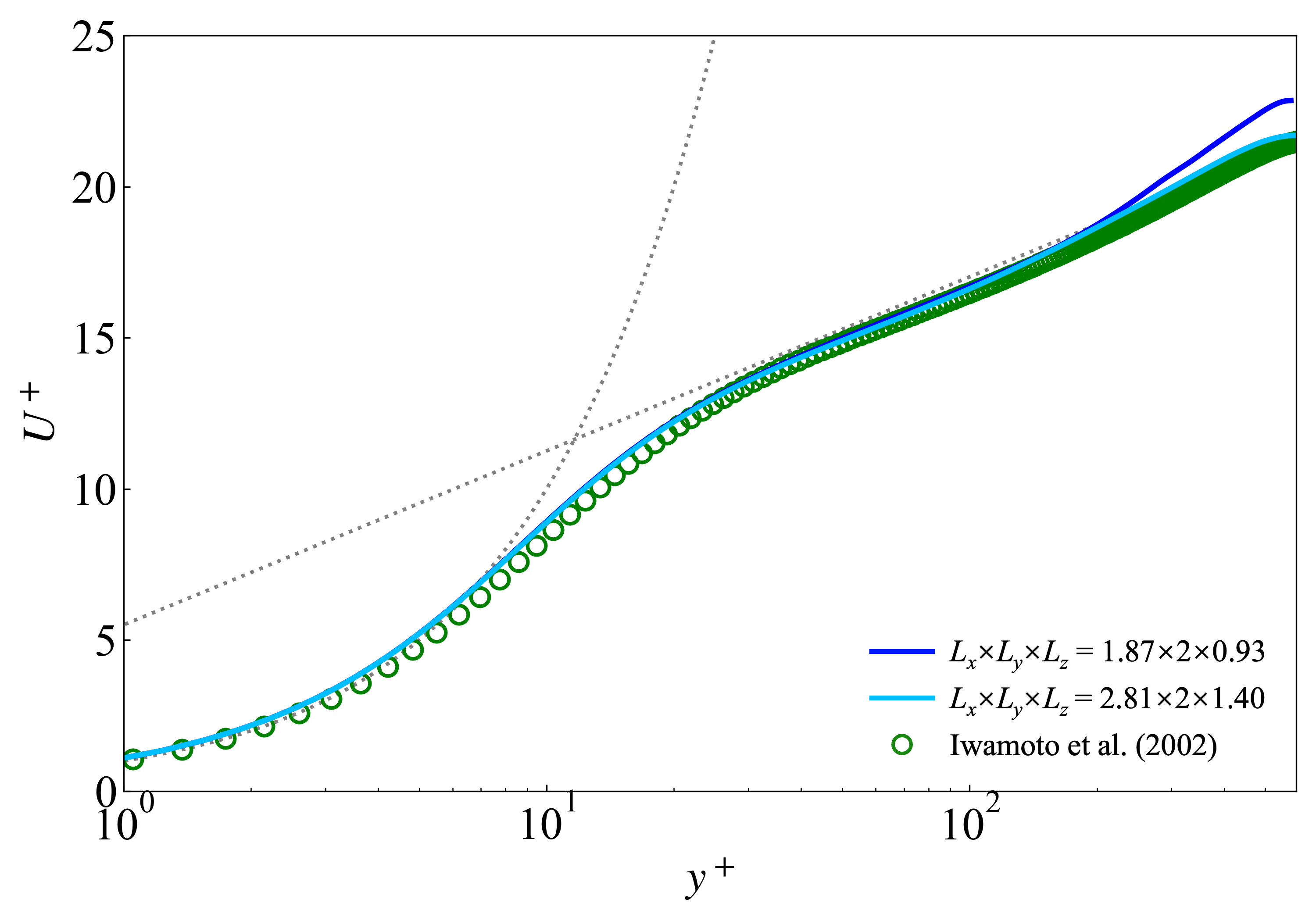}
    \centering
\end{subfigure}
\hfill
\begin{subfigure}{0.48\linewidth}
    \caption{}
    \includegraphics[width=\linewidth]{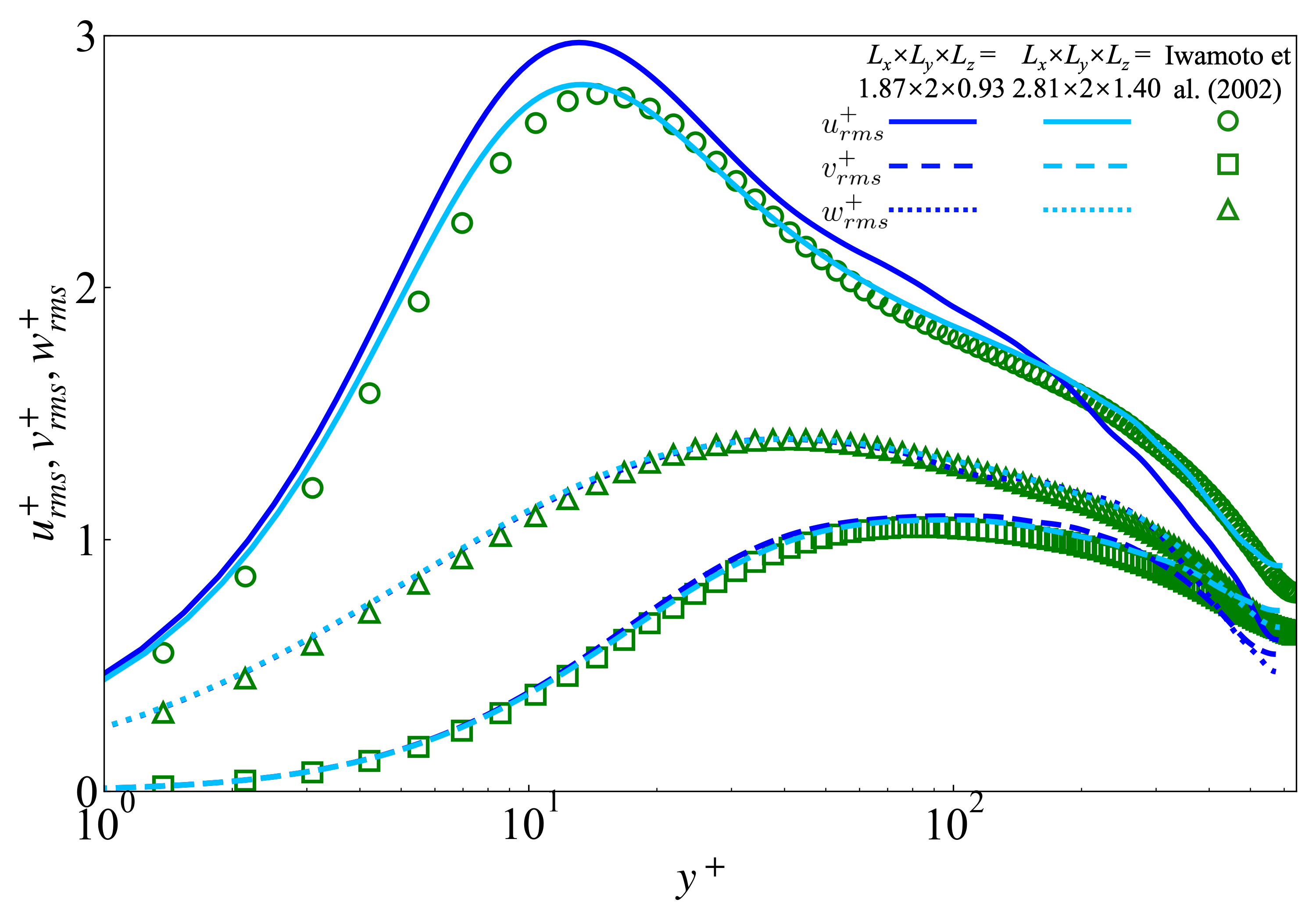}
    \centering
\end{subfigure}
\caption{Profiles of (a) mean velocity and (b) RMS velocity fluctuations for DNS of channel flows at $Re_\tau = 642$ with different domain sizes.}
  \label{figA1}
\end{figure*}

The present forcing model is then applied to the coarse DNS in the enlarged domain, with the discriminator retrained using the corresponding fine- and coarse-DNS data. Table~\ref{tabA1} summarizes the predicted friction quantities, while Fig.~\ref{figA2} compares the profiles of the mean velocity and the streamwise RMS velocity fluctuation in the two domains. The predicted $Re_\tau$ increases from $633.8$ in the original domain to $635.6$ in the enlarged domain, exhibiting better agreement with the reference. The mean velocity and streamwise RMS velocity fluctuation profiles also show improved agreement with the corresponding fine-DNS results in the enlarged domain, as shown in Fig.~\ref{figA2}. These results indicate that the enlarged domain, together with the correspondingly retrained discriminator, yields a modest improvement in wall-friction predictions at $Re_b=24000$.

\begin{figure*}[htbp]
\centering
\begin{subfigure}{0.48\linewidth}
    \caption{}
    \includegraphics[width=\linewidth]{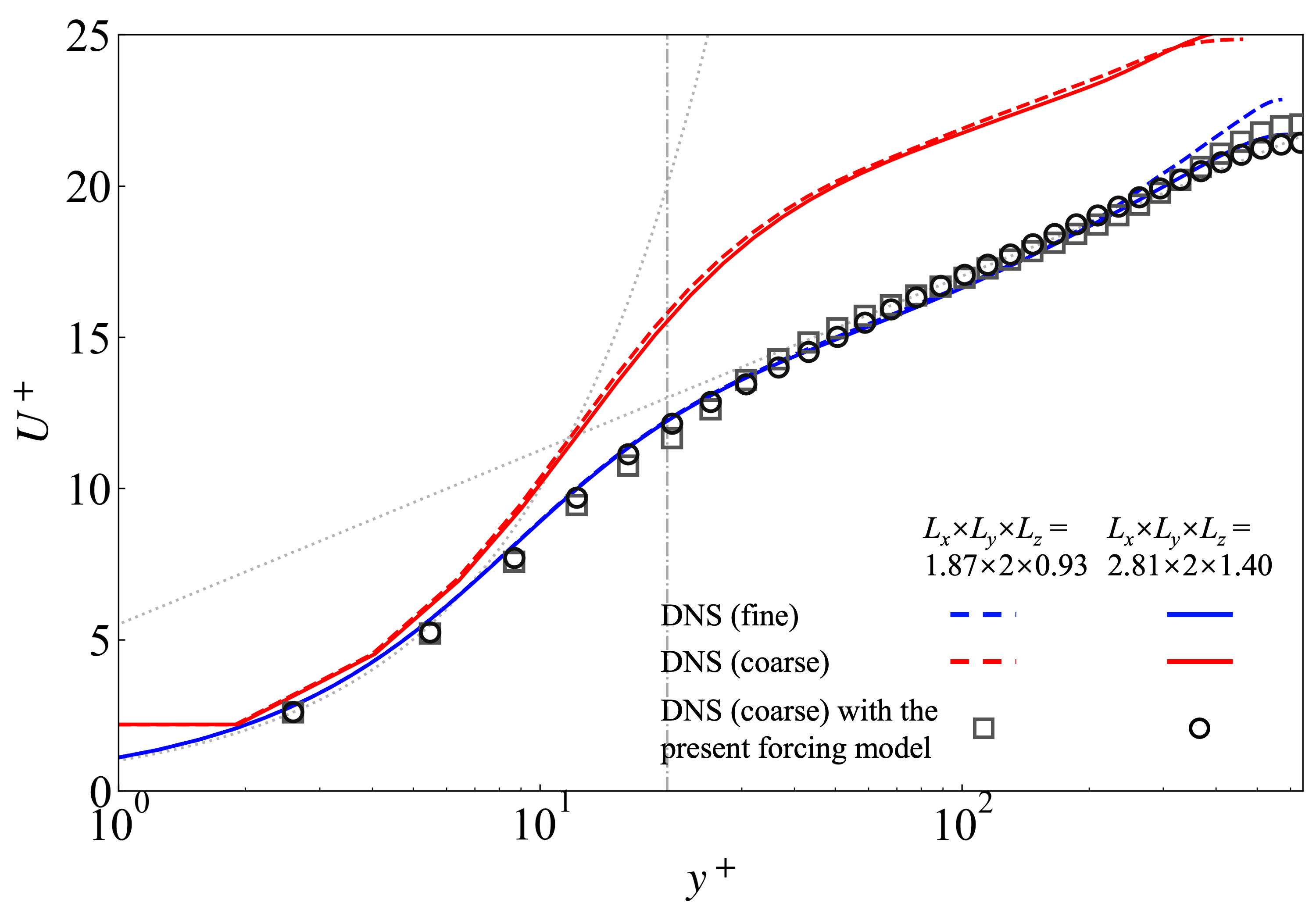}
    \centering
\end{subfigure}
\hfill
\begin{subfigure}{0.48\linewidth}
    \caption{}
    \includegraphics[width=\linewidth]{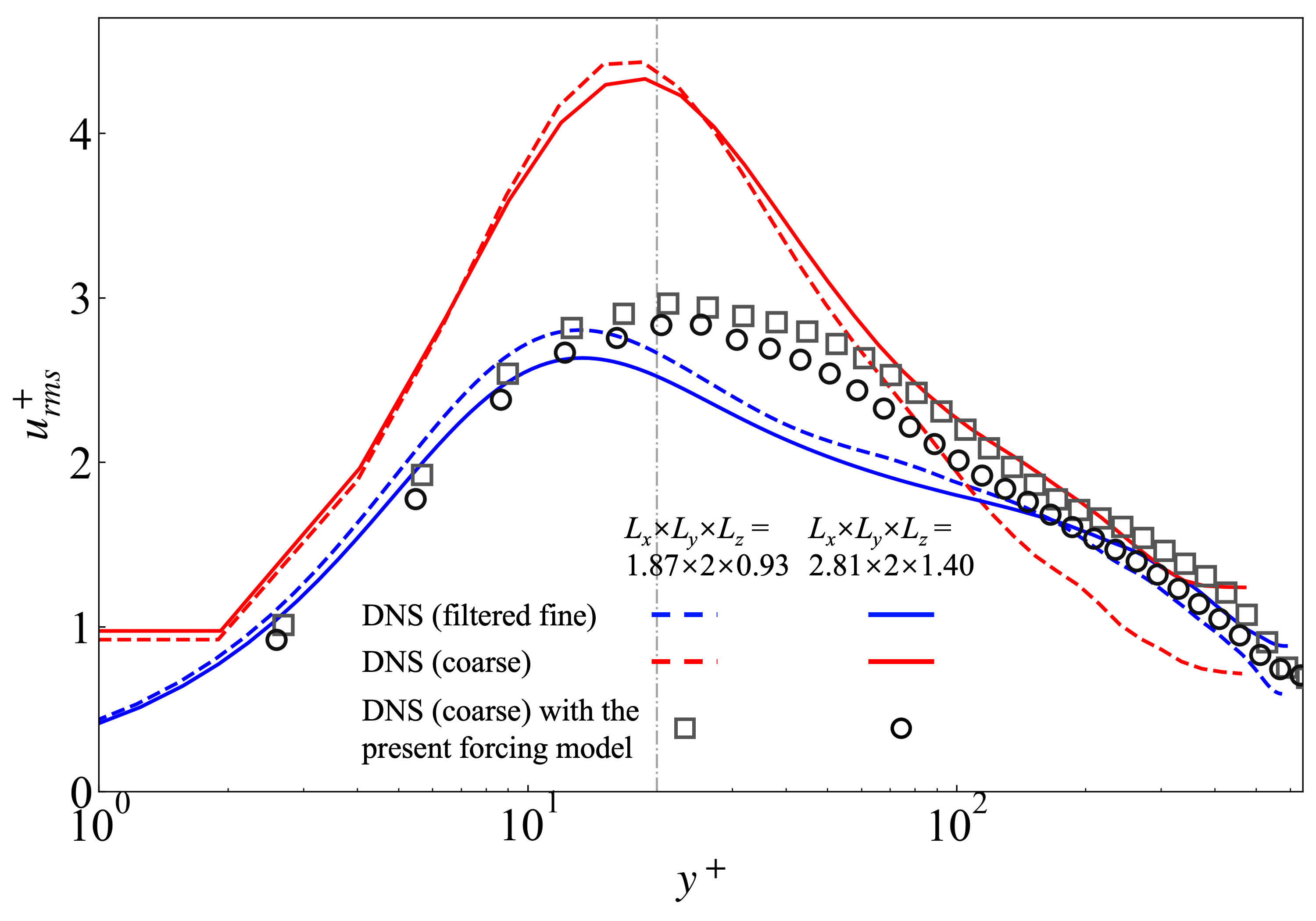}
    \centering
\end{subfigure}
\caption{Comparison of (a) mean velocity and (b) streamwise RMS velocity fluctuations between the original and enlarged domains at $Re_b=24000$, for fine DNS, unforced coarse DNS, and coarse DNS with the present forcing model.}
\label{figA2}
\end{figure*}

\section{Transferability of the present model to another solver}\label{appB}
To assess the robustness of the present inner-layer model when implemented in other solvers based on different spatiotemporal discretization schemes, 
the present model is implemented in the high-order compact finite-difference solver \texttt{Incompact3D} \citep{LaizetLamballais2009}. Specifically, the discriminator is trained on the datasets on the wall-parallel plane $y^+ = 20$ obtained from \texttt{OpenFOAM} as described in \S\ref{sec:full_plane}, and it is used to correct the instantaneous flow field obtained from an under-resolved simulation by \texttt{Incompact3D}. The channel-flow setup and predicted friction quantities are summarized in Table~\ref{tabA3}. The boundary conditions and constant-flow-rate condition are the same as those described in \S\ref{sec:dataset_generation}. A computational domain of $L_x \times L_y \times L_z = 8 \times 2 \times 4$ is used for the channel flow at $Re_b = 4600$. A sixth-order compact scheme is used for spatial discretization, and a third-order Runge--Kutta scheme is used for time integration with a time step of $\Updelta t^+ = 0.015$.
The predicted mean velocity and RMS velocity fluctuation profiles using the present forcing model by \texttt{Incompact3D} are plotted in Fig.~\ref{figA3}. As shown in Table~\ref{tabA3} and Fig.~\ref{figA3}, applying the body force at $y^+ = 20$ improves the coarse-grid predictions of wall friction, mean velocity and RMS velocity fluctuations. This validates the transferability of the present model among different solvers.

\begingroup
\makeatletter
\def\fps@table{ht}
\makeatother
\begin{table}
\centering
\begingroup
\caption{Computational setup and predicted friction quantities for the \texttt{Incompact3D} simulations.}
\label{tabA3}
\setlength{\tabcolsep}{3pt}
\begin{adjustbox}{max width=\textwidth}
\begin{tabular}{lccc}
\boldmath{$Re_b$} & \multicolumn{3}{c}{\textbf{4600}} \\
& Coarse & Fine & \makecell{Coarse with\\the present model} \\
\midrule
$N_x\times N_y\times N_z$
& $32\times17\times32$ & $128\times129\times128$ & $32\times17\times32$ \\
$\Updelta x^+$ & 37.5 & 9.375 & 37.5 \\
$\Updelta y^+$ & 4.22--69.65 & 0.52--10.49 & 4.22--69.65 \\
$\Updelta z^+$ & 18.75 & 4.6875 & 18.75 \\
\midrule
Reference $Re_\tau$ & \multicolumn{3}{c}{150} \\
Predicted $Re_\tau$ & 137.5791 & 152.0948 & 152.43 \\
Reference $C_f$ & \multicolumn{3}{c}{0.008578} \\
Predicted $C_f$ & 0.007156 & 0.008746 & 0.008784 \\
\bottomrule
\end{tabular}
\end{adjustbox}
\endgroup
\end{table}
\endgroup

\begin{figure*}[htbp]
\centering
\begin{subfigure}{0.48\linewidth}
    \caption{}
    \includegraphics[width=\linewidth]{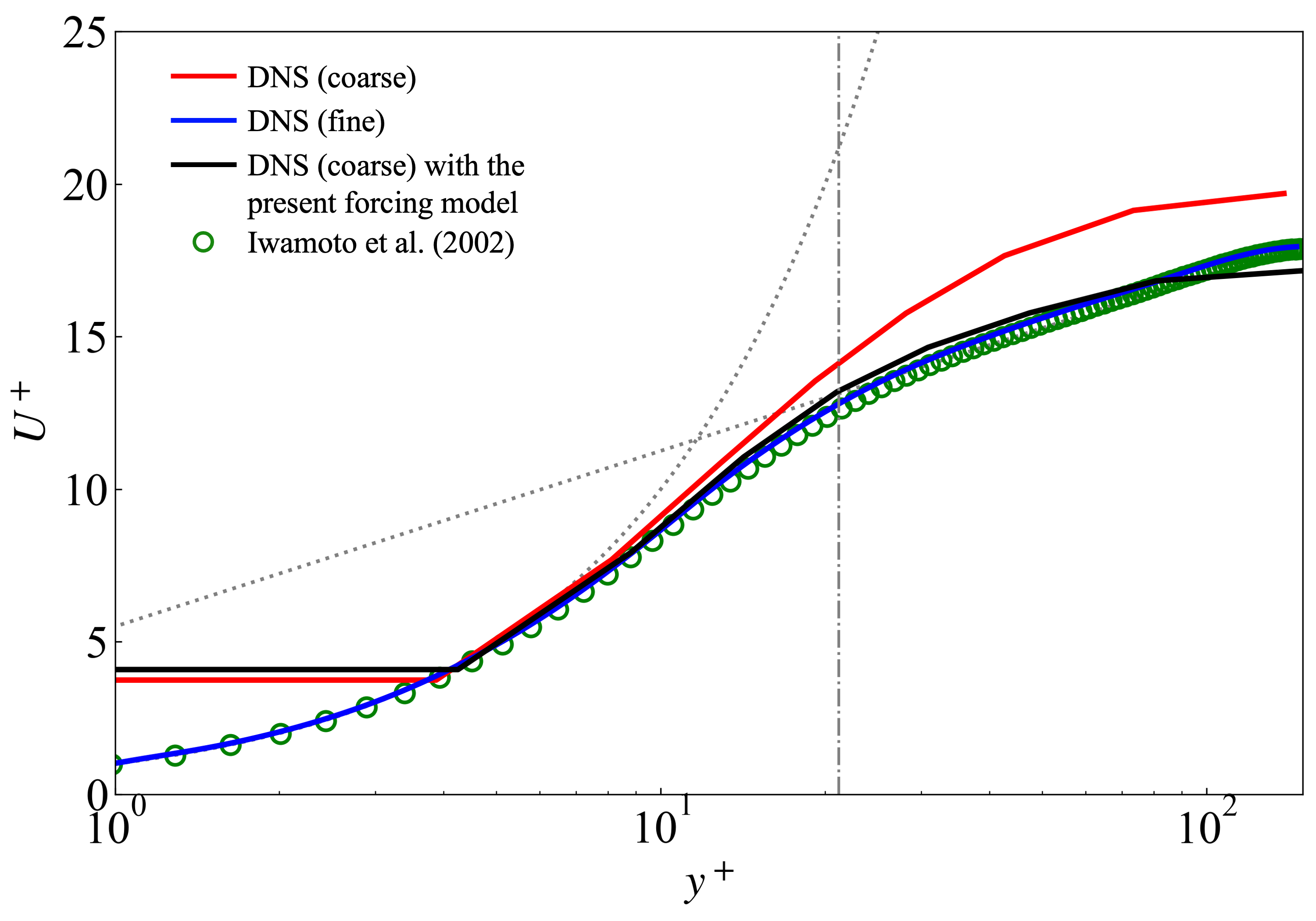}
    \centering
\end{subfigure}
\hfill
\begin{subfigure}{0.48\linewidth}
    \caption{}
    \includegraphics[width=\linewidth]{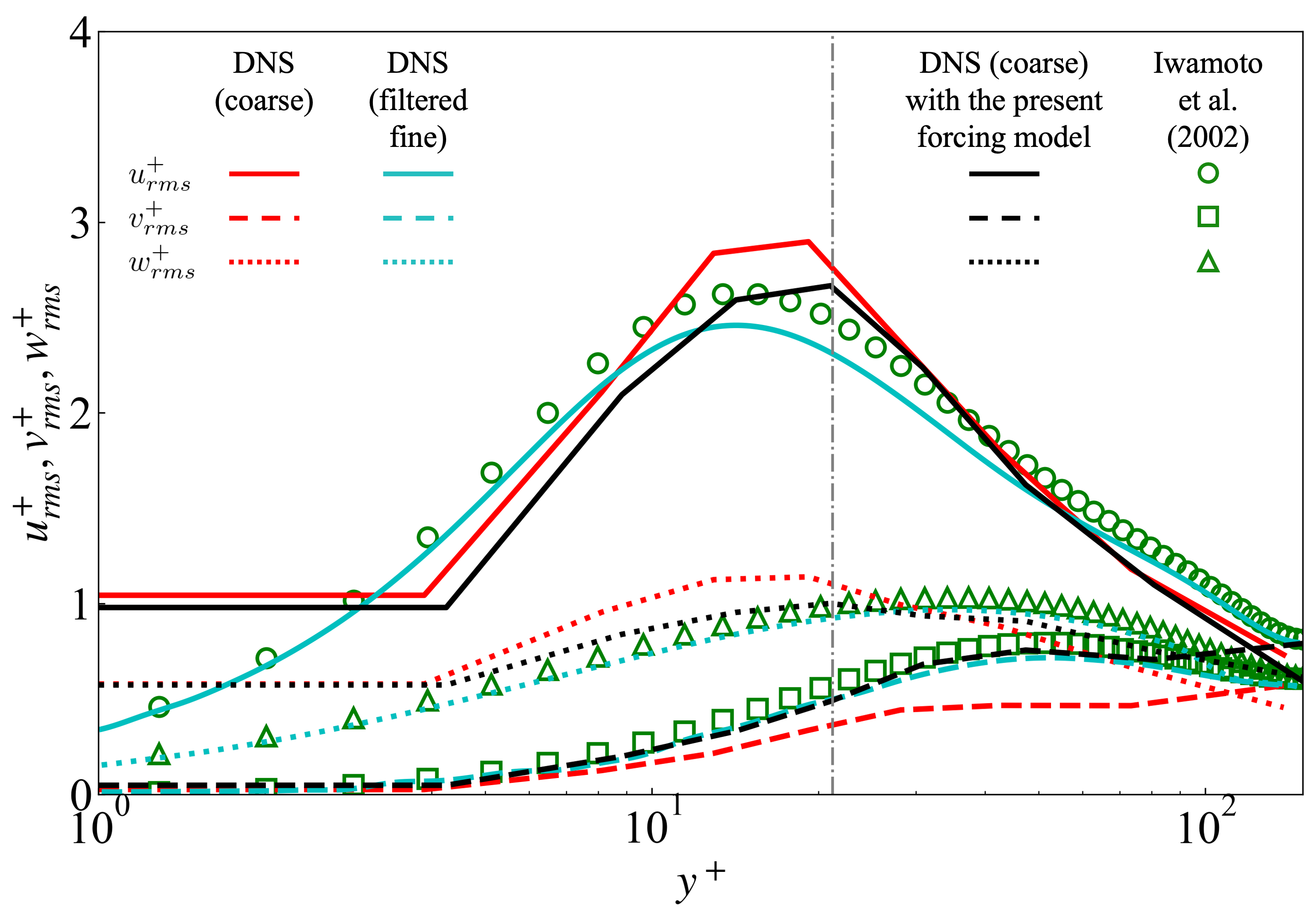}
    \centering
\end{subfigure}
\caption{Prediction results of the present inner-layer forcing model implemented in \texttt{Incompact3D} at $Re_b = 4600$ for (a) mean velocity and (b) RMS velocity fluctuation profiles. The vertical dashed-dotted line indicates the forcing location, i.e., $y_m^+ \simeq 20$.}
\label{figA3}
\end{figure*}

\section{LES with inner-layer forcing model under $Re_b = 40000$}\label{appC}
It is also straightforward to extend the present inner-layer forcing model to LESs. Therefore, the present forcing model is integrated into LES with the WALE SGS model on the coarse grid, and simulations of the channel flow under $Re_b = 40000$ are performed. Note that the other numerical configuration is the same as that described in \S\ref{subsec::DNS_settings}.

Table~\ref{tabA2} lists the case setup and the simulation results by the DNS and LES with the present forcing model, and Fig.~\ref{figA4} shows the predicted profiles of the mean velocity and the RMS velocity fluctuation. When the present forcing model is combined with the SGS model, the predicted wall shear stress and velocity profiles on the coarse grid agree better with the fine DNS results than those obtained from the coarse DNS without an SGS model. This validates that the present inner-layer forcing model can be incorporated into an existing SGS model so as to improve prediction accuracy on coarse grids at high Reynolds numbers.

\begin{table}
\centering
\caption{DNS and LES with the present forcing model under $Re_\tau = 1000$.}
\label{tabA2}
\begin{adjustbox}{max width=\textwidth}

\begin{tabular}{lcccccc}

\multirow{2}{*}{\textbf{Case}}
& \multicolumn{4}{c}{\textbf{Training condition}}
& \multicolumn{2}{c}{\textbf{Simulation}} \\

& $\boldsymbol{Re_b}$
& \makecell[l]{\boldmath$Re_\tau$\\\textbf{(fine)}}
& \makecell[l]{\boldmath$Re_\tau$\\\textbf{(coarse)}}
& \makecell[l]{\textbf{Discriminator} \\\textbf{plane} $\boldsymbol{y_m^+}$}
& \makecell[l]{\boldmath$Re_\tau$\\\textbf{(target)}}
& \makecell[l]{\boldmath$Re_\tau$ \textbf{coarse with} \\\textbf{the present model}} \\

\makecell[l]{DNS with forcing model}
& 40000
& 935.0
& 797.6
& 20
& 1000
& 848.2 \\

\makecell[l]{LES with forcing model}
& 40000
& 935.0
& 797.6
& 20
& 1000
& 901.2 \\

\end{tabular}
\end{adjustbox}

\end{table}

\begin{figure*}[htbp]
\centering
\begin{subfigure}{0.48\linewidth}
    \caption{}
    \includegraphics[width=\linewidth]{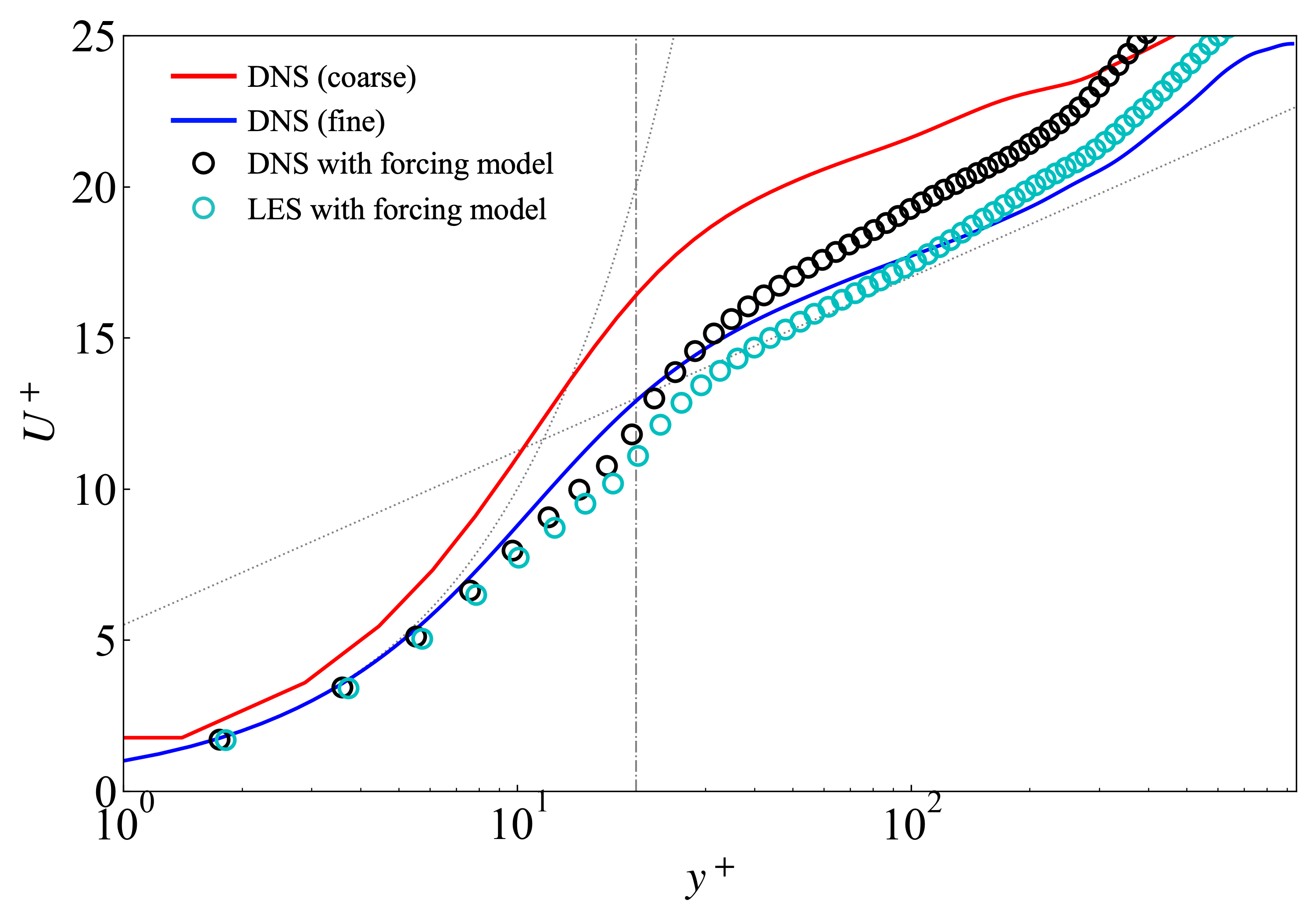}
    \centering
\end{subfigure}
\hfill
\begin{subfigure}{0.48\linewidth}
    \caption{}
    \includegraphics[width=\linewidth]{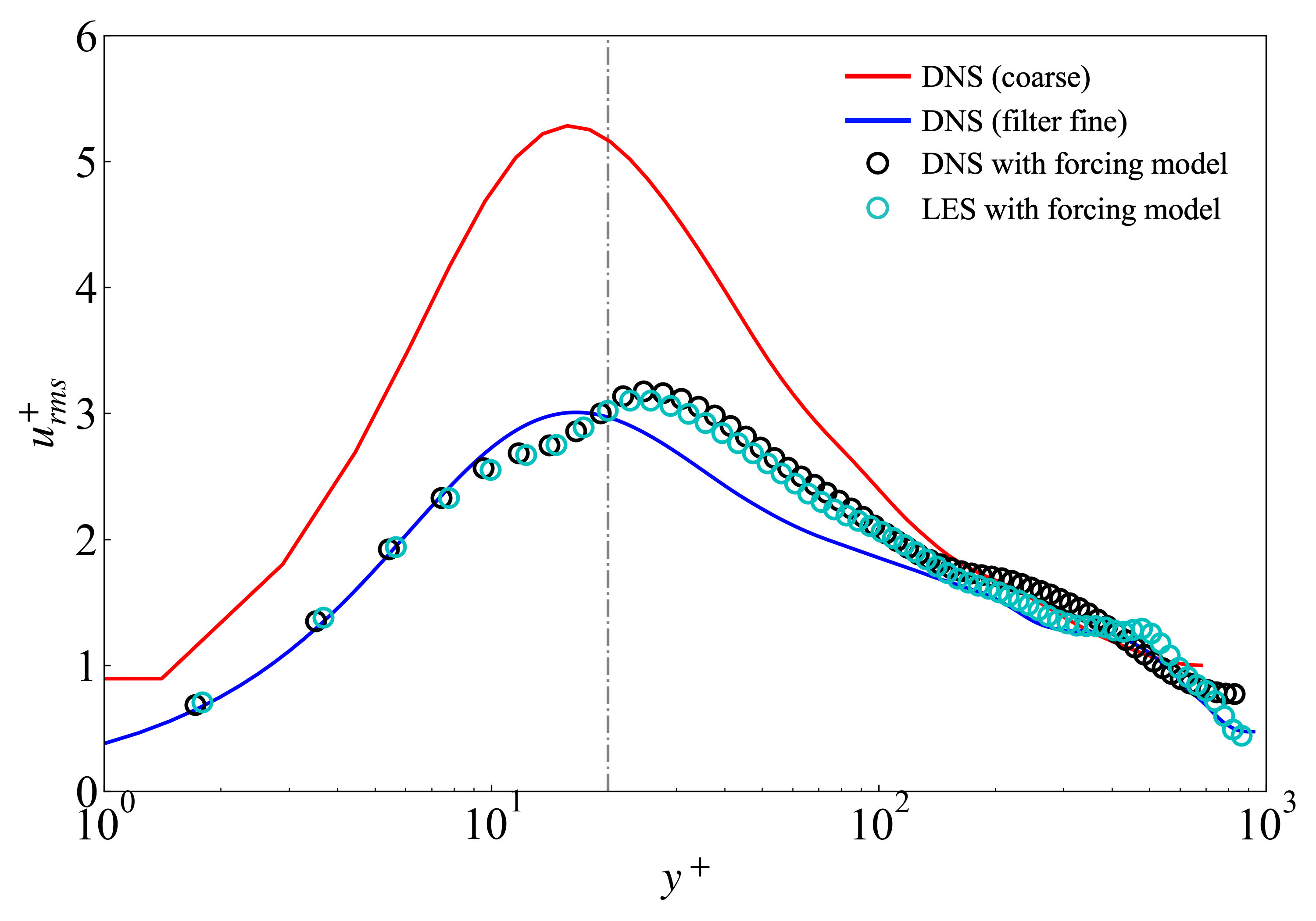}
    \centering
\end{subfigure}
\caption{Profiles of (a) mean velocity and (b) RMS velocity fluctuations for DNS and LES with the present inner-layer forcing model under $Re_b = 40000$.}
\label{figA4}
\end{figure*}

\end{appen}\clearpage

\bibliographystyle{jfm}
\bibliography{jfm}


\end{document}